\documentclass[12pt,letterpaper]{article}
\usepackage[utf8]{inputenc}

\usepackage{graphics}
\usepackage{graphicx}
\usepackage{amsthm}
\usepackage{amsmath}
\usepackage{amsfonts}
\usepackage{geometry}
\usepackage{float}
\usepackage{amssymb}
\DeclareGraphicsExtensions{.png,.pdf} %
\usepackage{mathtools}
\usepackage[dvipsnames]{xcolor}
\definecolor{yaleblue}{RGB}{15, 77, 146}

\usepackage{pgfplots}
\usepackage{caption}
\usepackage{subcaption}
\usepackage{enumitem}
\usepackage[multiple]{footmisc}
\usetikzlibrary{positioning}
\usetikzlibrary{patterns}
\usetikzlibrary{patterns.meta}

\pgfplotsset{compat=1.18}
\usepgfplotslibrary{groupplots}
\usepackage{pgfplotstable}

\usepackage{booktabs}

\usepackage{tikz}
\usetikzlibrary{arrows.meta,positioning}
\usepgfplotslibrary{colormaps}

\usepackage{xcolor}

\newtheorem{assumption}{Assumption}

\newtheorem{corollary}{Corollary}

\newtheorem{lemma}{Lemma}

\newtheorem{proposition}{Proposition}

\newcommand{\NN}{\mathcal N}

\newcommand {\be}{\begin{equation}}
\newcommand {\ee}{\end{equation}}

\newcommand{\dpmin}{\underline{\delta}_{\phi}}
\newcommand{\dpmax}{\overline{\delta}_{\phi}}

\newcommand{\dphi}{\delta_{\phi}}
\newcommand{\dR}{\delta_R}

\newcommand{\effE}{\tilde E}
\newcommand{\tech}{\tilde\phi}

\definecolor{cblue}{HTML}{2A78D6}
\definecolor{corange}{HTML}{EB6834}
\definecolor{cgreen}{HTML}{1BAF7A}
\definecolor{cyellow}{HTML}{EDA100}
\definecolor{caxis}{HTML}{52514E}
\definecolor{cgrid}{HTML}{E6E5E0}

\usepackage{natbib}

\usepackage[hidelinks]{hyperref}
\hypersetup{
    linkcolor=black,
    urlcolor=Mulberry,
    citecolor=black
}

\begin{document}

\title{A Model of Research Competition and AI}

\author{
Jingmin Huang\thanks{Renmin University. Email: \texttt{jingmin.huang@ruc.edu.cn}.}
\qquad
Chengqing Li\thanks{Tsinghua University. Email: \texttt{lcq22@mails.tsinghua.edu.cn}.}
\qquad
Jidong Zhou\thanks{Yale University. Email: \texttt{jidong.zhou@yale.edu}.}
}

\date{%
December 2026
}

\maketitle

\begin{abstract}

Artificial intelligence makes research cheaper to execute but does less for the generation of innovative ideas. We develop a model of research competition where researchers differ in their idea and execution abilities and compete for scientific recognition by choosing portfolios of routine and innovative projects. AI expands research output, but the resulting fiercer competition distorts project choices. As AI advances, it may initially stimulate innovative research but eventually tends to discourage it. AI weakly reduces each researcher’s share of innovative projects, yet the aggregate innovative share can rise if AI disproportionately expands the output of more innovation-oriented researchers. Intensified competition can leave researchers worse off despite their productivity gains, with those of intermediate idea ability being particularly vulnerable. We further show that AI and a quota policy that limits individual research output tend to be complements in promoting innovation. Our framework applies to other settings, such as competition in content creation.

\medskip

\noindent \textbf{Keywords}: artificial intelligence, research competition, innovation, project choice, congestion, content creation

\noindent \textbf{JEL classification}: D83, O31, O33

\end{abstract}

\newpage
\section{Introduction}

Artificial intelligence is reshaping scientific research. Tasks that once took considerable time can now be completed much faster, especially in fields where much of the research involves coding, writing, computation, data analysis, or mathematical derivations. This has fueled considerable optimism that AI will accelerate scientific progress. %
At the same time, there is a growing concern that, as AI makes it easier to exploit the low-hanging fruit in scientific research, the profession may be flooded with papers that make relatively small contributions to knowledge, diverting scarce scholarly attention from more substantial advances.

Although the impact of AI on scientific research is still unfolding, recent empirical studies provide some indication of this potential tension. For example, \cite{Kusumegietal-25} and \cite{FilimonovicEtAl2026} find that AI-assisted writing is associated with substantial increases in preprint and peer-reviewed publications. The former also shows that among AI-assisted papers, more complex writing is associated with worse peer-review outcomes, reversing the pattern among human-written papers.\footnote{\citet{FilimonovicEtAl2026} report a modest positive effect (about 1\%) of AI-assisted writing on publication quality, measured by journal placement. %
\citet{Hao2026} find that scientists who use AI publish about three times as many papers as those who do not, yet AI adoption is associated with a 4.63\% contraction in the collective range of research topics. Less formal evidence comes from arXiv, which reports that monthly submissions nearly doubled between September 2024 and September 2026. arXiv attributes part of this surge to advances in AI and notes a growing number of papers with limited scope and incremental contributions. See \url{https://blog.arxiv.org/2026/10/01/updated-rate-limit-policy/}.} \citet{Gartenberg2026} document a 42\% rise in submissions to \emph{Organization Science} since November 2022, with manuscripts containing substantial AI-generated text accounting for nearly all of the increase. Heavily AI-generated submissions have poorer writing quality and are also substantially less likely to receive favorable editorial decisions. The authors argue that AI, together with existing publication incentives, appears to be pushing the profession toward ``an equilibrium of more rather than better research.''

Whether the productivity gains from AI translate into more innovative research, or simply more research, depends on both the nature of these gains and the incentives researchers face. First, the impact of current AI technology appears to be uneven across different research tasks. While AI has become increasingly capable of helping researchers execute projects, its ability to identify promising research questions and develop novel insights seems more limited.\footnote{For instance, analyzing over 200,000 scientific research sessions on Claude and Claude Code, \citet{Anthropic-26} find that researchers use AI extensively for data analysis and writing but much less for idea generation, even though in an accompanying survey they rank idea and hypothesis generation as the most important task for scientific discovery. Further evidence comes from \citet{Li-26}, who compares 912 AI-generated economics papers from the Autonomous Policy Evaluation project with 41 human-written papers published in the \emph{American Economic Review} and \emph{American Economic Journal: Economic Policy}. AI-generated papers lag behind human-written papers in both idea and execution quality, but the gap in idea quality accounts for approximately 71\% of the overall quality difference.} Second, scientific research is inherently competitive. As researchers compete for recognition, publications, funding, and career opportunities, the reward from a research project depends not only on its own merit but also on the research produced by others. By improving researchers' productivity, AI may also intensify research competition. Both the asymmetric impact of AI across research tasks and the intensified competition can profoundly affect how researchers adjust both the amount and the type of research they undertake.%

In this paper, we develop a simple but flexible model of research competition to study how AI affects individual researchers' project choices and the aggregate research outcome. Researchers differ in two dimensions: their ability to generate good research ideas and their ability to execute research projects. The key premise is that AI disproportionately improves the latter. Each researcher chooses how many routine and innovative projects to undertake. Routine projects typically involve relatively minor variations or extensions of existing research and make only small contributions to knowledge,\footnote{Routine projects in our model encompass more than what the media calls ``AI slop.'' They include technically sound and well-executed research with modest contributions to knowledge. While poor AI-generated papers may be easy to identify, a subtler concern is the proliferation of mediocre research.%
} whereas innovative projects make substantial advances over existing research or introduce important new research questions, conceptual frameworks, or methodologies. Innovative projects are more valuable but require additional input in idea generation, while both types of projects require execution input. %
To capture competition for scientific recognition, we assume that the reward from a project increases with its own quality but decreases with aggregate research output.

This framework allows us to address a number of questions concerning AI that are currently being debated in the research community.\footnote{See, e.g., \cite{Munger_26}, \cite{HochbergThrall-26}, and a series of recent articles in \emph{Nature}: \cite{nature_editorial_2026}, \citet{Huangetal2026}, \cite{Tao2026}, and \cite{Zhang2026}.} How will AI shape the direction of scientific research? Will it encourage researchers to pursue more ambitious projects or simply more projects? Can AI make researchers more productive individually yet leave them worse off collectively? Which types of researchers are more likely to gain or lose from AI? What happens if the production of research accelerates faster than our ability to evaluate it? What policies might help mitigate the adverse effects of AI-assisted research competition?

In Section \ref{sec: equ}, we characterize individual researchers' optimal project choices and establish the existence and uniqueness of the research competition equilibrium. Researchers with low idea ability specialize in routine projects, those with high idea ability but limited execution ability specialize in innovative projects, and the remaining researchers choose a mix of both types of projects. Interestingly, researchers with better execution ability are less likely to specialize in innovative research, as they have more execution capacity beyond what is needed to implement their good ideas. %

In Section 4, we examine how AI affects research outcomes and researcher welfare. Our analysis identifies three main economic forces. The first is a \emph{direct effect}. Holding competition fixed, as AI reduces execution costs, it expands every researcher's output, but also shifts mixed researchers' project portfolios toward routine research---an individual reallocation effect. The second is a \emph{congestion effect}. By increasing aggregate research output, AI intensifies competition and reduces both types of research rewards. When fiercer competition erodes the net reward advantage of innovative projects, more researchers specialize in routine projects and fewer in innovative projects. The third is a \emph{distributional effect}, which concerns how productivity gains from AI are distributed across researchers. Disproportionate gains for researchers with strong execution abilities, who tend to be more routine-oriented, reinforce the shift toward routine research, whereas disproportionate gains for those with strong idea abilities or weak initial execution abilities, who tend to be more innovation-oriented, can favor innovative research.\footnote{\cite{NoyZhang-23} and \cite{Brynjolfssonetal-25} find that initially lower-performing workers gain more from AI assistance in professional writing and customer support, respectively. In scientific research, the emerging evidence on which researchers experience greater productivity gains from AI is more nuanced. \cite{FilimonovicEtAl2026} find larger productivity gains associated with AI-assisted writing among early-career researchers, while \cite{JiangWang-26} find that more intensive AI use widens the productivity gap between junior and senior economists but narrows that between those with and without research assistants.}

AI tends to increase total research output, but its impact on innovative output is ambiguous. The direct productivity effect stimulates innovative research among researchers specializing in innovation, whereas the congestion effect discourages innovative research. Depending on the magnitude and distribution of productivity gains, AI may initially stimulate innovative research but eventually tends to eliminate it. In terms of research composition, the first two forces reinforce each other in weakly reducing every researcher's share of innovative projects. Yet the impact on aggregate innovative share (and hence average project quality) also depends on the distributional effect. We derive simple sufficient conditions under which AI reduces the aggregate innovative share, but also provide examples in which it increases when AI disproportionately benefits more innovation-oriented researchers.

As for researcher welfare, the direct benefit of AI can be outweighed by the decline in research rewards due to congestion, leaving researchers worse off. Among researchers with the same execution ability, those with intermediate idea abilities are particularly vulnerable to AI-induced competition. Intuitively, compared with researchers with low idea abilities who specialize in routine projects, mixed researchers undertake more innovative projects and are thus more exposed to congestion, as intensified competition erodes the reward advantage of innovative projects. Compared with researchers with sufficiently high idea abilities who specialize in innovative projects, they exert less execution effort and hence benefit less from execution cost reductions.

Section \ref{sec: policy} discusses policy interventions aimed at promoting innovative research. We mainly focus on a simple quota policy that limits the number of projects each researcher can undertake.%
\footnote{For example, in response to a recent surge in submissions, arXiv introduced a monthly submission quota on October 1, 2026. Each submitter is now limited to two submissions per calendar month. %
} A well-designed quota can stimulate innovative research by curbing routine output and alleviating congestion. We show that AI and a quota policy can be complements in promoting innovation. While sufficiently advanced AI tends to discourage innovative research in the absence of regulation, it increases innovative output under an optimally chosen quota.

Section \ref{sec: endogeneity extensions} extends the baseline model in a few directions, each introducing an extra endogenous response to AI. %
First, when execution effort per project is endogenous, AI induces innovators to invest more in their projects. As a result, average project quality can increase even when the innovative-project share declines. Second, when AI use is endogenous, researchers with stronger idea abilities tend to use more AI, strengthening the distributional effect in favor of innovation-oriented researchers. Third, when entry into the research profession is costly, AI can facilitate the entry of individuals with strong idea abilities but limited execution abilities, thereby improving the composition of the research profession. %
Fourth, when a larger volume of research overloads the evaluation system and makes evaluation less precise, multiple equilibria can arise and AI may push the market into a unique equilibrium where innovation collapses.

In Section \ref{sec: discussion} we discuss the robustness of our insights to a more general utility and cost structure. There we also discuss two additional questions: Will researchers have less need for coauthors in the age of AI? Could AI eventually undermine its own development when advances in AI themselves depend on scientific research output? We conclude in Section \ref{sec: conclusion}.

Our model has broader implications in two respects. First, although motivated by AI, it can also speak to earlier technological advances, such as the development of editing and computational software, which also improved researchers' execution abilities. The economic forces in our model may thus have been at work, to varying degrees, long before the advent of AI. What distinguishes AI is the breadth and potential magnitude of its productivity gains. As our analysis suggests, modest and substantial improvements in execution ability can have qualitatively different effects on innovative research.

Second, our framework applies more broadly to settings that share three features: production requires two inputs, one is relatively scarce while the other becomes increasingly abundant, for instance as a result of technological progress; producers choose portfolios of products of varying quality, with higher-quality products requiring more of the scarce input; and products of different quality compete for a common pool of rewards rather than in entirely separate markets. Besides research competition, another natural application is content creation markets, such as those for books, music, videos, and digital art. There creators choose between relatively formulaic and more original content and compete for audience attention. By substantially reducing execution costs, AI can lead to a proliferation of content, thereby intensifying competition and reshaping incentives to invest in original ideas.\footnote{For example, using Amazon book data, \cite{ReimersWaldfogel-26} document a near tripling of new releases between 2022 and late 2025, with declining average quality but improving quality among the top 1,000 monthly releases. \cite{GoldbergLam-26} provide evidence that allowing generative AI images on a stock-image platform increased total production by 136\%, overall quality by 9\% and non-GenAI quality by 2\%. %
There is also evidence that non-GenAI production responds to GenAI by differentiating into niches. %
}

\paragraph{Related literature.} Our paper relates to several strands of literature.

\emph{Research competition.} Competition has long been recognized as an important feature of scientific research (e.g., \citealp{Merton1957}, %
\citealp{Stephan1996}, and \citealp {Franck1999}). In the literature on research competition, our paper is most related to those works that distinguish between idea discovery and subsequent development. \citet{BobtcheffBolteMariotti-17} study a race for scientific priority in which each researcher privately discovers a breakthrough idea and then chooses how long to develop it before disclosure. When breakthroughs occur more frequently, researchers face a greater risk of being scooped while developing their ideas and thus disclose them sooner, compromising the quality of the resulting research. \citet{HillStein2025Race} show why such pressure is particularly strong for high-potential projects: these projects attract more competitors, giving researchers stronger incentives to publish quickly at the expense of execution quality. In these two papers, idea generation is exogenous and each researcher works on only one project.

\cite{Ellison2002} studies how competition for journal space shapes researchers' allocation of effort between a paper's main contribution, which is more idea-driven, and other aspects such as generality, robustness, and exposition, which are often improved during revisions. He discusses possible reasons why researchers may increasingly devote effort to the latter, trying to explain the growing length of academic articles and the slowdown of the publication process. %
Although these existing models could also be adapted to study the impact of AI or any technological advances that improve execution efficiency, they do not consider researcher heterogeneity and project portfolio choices that are central to the questions we study.

In a contest model with rank-based prizes, \citet{QiuYuXu-26} study how AI affects performance-based screening, a totally different question from ours. Agents differ in one-dimensional ability and, similar to \cite{Ellison2002}, they choose both creative effort and mechanistic effort. The productivity of the former rises with ability while that of the latter rises with AI. Strong AI crowds out creative effort, making performance uninformative about ability. While the two-dimensional effort choice in these two papers resembles our project portfolio choice, AI in our model improves execution ability that is required for both types of projects. %

\emph{AI, knowledge, and growth.} There is also a very recent literature on how AI shapes R\&D, knowledge production, and economic growth. For example, \citet{Jones-2025} develops a task-based model of how AI accelerates research progress. It shares the feature of heterogeneity in AI's effectiveness across research tasks. (See also \cite{AgrawalMcHaleOettl-26} for a similar assumption.) %
Building on the spatial approach of knowledge discovery developed in \citet{carnehl_schneider_2025}, \citet{Gans-26} studies how AI's ability to interpolate between existing knowledge points affects the direction of research and long-run growth. In particular, highly capable AI promotes exploratory research, which can lower knowledge density and slow down economic growth. \cite{Bazzichietal-26} study how AI affects the direction of innovation in a Schumpeterian growth model. In their model, AI disproportionately facilitates the recombination of distant ideas which leads to more radical innovation. However, as in \cite{carnehl_schneider_2025}, more radical innovations open up more opportunities for subsequent innovations and thus face a greater threat of displacement. This effect can eventually induce firms to shift toward incremental innovations. Their paper shares our insight that AI-induced competition can discourage innovative research, but the underlying mechanism is rather different.%

There are other channels through which AI may have adverse effects on knowledge. \citet{Ide-26} studies the impact of AI on the intergenerational transmission of tacit knowledge, which young workers acquire by working alongside experienced experts. By automating entry-level tasks, AI can reduce experts' demand for young workers and hinder the diffusion of tacit knowledge. In \cite{Acemogluetal2026}, good decisions require both shared general knowledge and context-specific knowledge. Human learning effort jointly generates a private signal that improves individual decision-making and a public signal that contributes to collective knowledge. More accurate AI recommendations erode individual learning incentives and thus weaken the accumulation of general knowledge, potentially tipping society into a knowledge-collapse steady state. %
In \cite{FudenbergLevine-26}, junior researchers can delegate research projects to AI, which increases the probability of success but impedes learning by doing and human capital accumulation. Moreover, by exacerbating researchers’ self-control problem, the availability of AI can also induce them to forgo long-term projects with higher expected returns in favor of short-term projects with more immediate rewards. Our paper complements these studies by identifying a distinct channel through which AI can adversely affect knowledge production, driven by research competition and uneven impacts of AI on research tasks.

\emph{Content creation.} As noted earlier, our model also applies to content creation markets where creators compete for audience attention. There is a recent literature on how AI affects content creation markets; see, e.g., \cite{Yaoetal-24}, \cite{GoldbergLam-26}, \cite{Jungbaueretal-26}, %
and \cite{ZouShiWu-26}. However, the models in those papers are very different from ours; in particular they do not distinguish tasks between idea generation and execution and do not consider portfolio choices. However, the broad idea of congestion is present in some of the papers. For example, in \cite{ZouShiWu-26}, there are two types of content creators with different qualities, and AI improves the content quality of the low-type creators. With consumer search frictions, this can crowd out high-type creators' production, potentially leading to a welfare loss.

\section{Model}

There is a unit mass of researchers, each characterized by a type $(a,b)\in[\underline{a},\bar a]\times [\underline{b},\bar b]\subset \mathbb R_+^2$, with joint distribution $F(a,b)$. The parameter $a$ captures a researcher's ability to discover innovative ideas and formulate good research questions, while $b$ captures her ability to execute research projects. These abilities determine the costs of developing innovative ideas and implementing research projects.

Researchers can undertake two types of projects. A routine project has quality normalized to one and requires one unit of execution input. An innovative project has quality $q>1$ and requires $e>0$ units of execution input.\footnote{We allow for the possibility of $e<1$. An innovative project built around a good idea sometimes requires less effort to implement than a routine one.} These input requirements can be interpreted as the minimum effort needed to turn an idea into a complete and readable paper. (In a later extension, we allow researchers to choose their execution effort levels, which also affect project quality.) A type-$(a,b)$ researcher chooses the number of routine projects $n_L(a,b)\geq 0$ and the number of innovative projects $n_H(a,b)\geq 0$. We write $n\equiv n_L+n_H$ for her total number of projects.\footnote{We implicitly assume that researchers can recognize which research ideas are more innovative or ambitious, although they may be uncertain whether these projects will ultimately yield innovative outcomes. In the presence of such uncertainty, and assuming risk-neutral researchers, project quality and rewards in our model can be interpreted as expected values.}

\smallskip

\textbf{Research costs.} We assume that routine ideas are freely available.\footnote{This assumption is made largely for convenience, as it ensures that every researcher is active in equilibrium. If finding routine ideas were also costly, researchers with sufficiently low abilities would exit. We consider endogenous entry in Section \ref{sec: entry}.} Innovative ideas, in contrast, are costly to find. A type-$a$ researcher who undertakes $n_H$ innovative projects incurs an idea-search cost $S(n_H;a)$ that is strictly increasing and convex in $n_H$, with $S(0;a)=0$ %
and $S_n(0;a)>0$. The latter implies that even the first innovative idea has a strictly positive marginal cost, so some researchers may optimally undertake no innovative projects. Greater idea ability lowers both the total and the marginal cost of searching for good ideas: $S_a(n_H;a)<0$ for all $n_H>0$ and $S_{na}(n_H;a)<0$ for all $n_H\ge 0$.

Let $m\equiv n_L+e n_H$ denote the total execution effort of a researcher who undertakes $n_L$ routine projects and $n_H$ innovative projects. A type-$b$ researcher then incurs an execution cost $E(m;b)$ that is strictly increasing and convex in $m$, with $E(0;b)=E_m(0;b)=0$. %
Greater execution ability lowers both the total and the marginal cost of execution: $E_b(m;b)< 0$ and $E_{mb}(m;b)< 0$ for all $m>0$.

For technical convenience, we also maintain the standard coercivity conditions: $\lim_{n_H\to\infty}S_n(n_H;a)=\infty$ and $\lim_{m\to\infty}E_m(m;b)=\infty$, which ensure that optimal project choices are finite. A leading example which satisfies all of the above conditions, and which we often use later, is the quadratic specification:
\begin{equation}\label{quadratic cost}
    S(n_H;a)=\frac{n_H+n_H^2/2}{a}, \qquad E(m;b)=\frac{m^2}{2b}.
\end{equation}

\smallskip

\noindent \emph{Remarks.} (i) Note that a researcher's execution ability $b$ can be interpreted broadly. Beyond intrinsic execution ability, it also captures the resources and circumstances that determine a researcher’s capacity to carry out projects. For instance, $b$ may be high for a researcher who can fund a large team of research assistants, and low for one whose time is crowded out by other duties.%

(ii) The idea-search cost also admits an alternative interpretation. Researchers may have ready access to preliminary research ideas but must invest intellectual effort to develop some of them into more innovative and promising projects. Such investments increase the likelihood of producing more valuable research outcomes, and the cost of developing $n_H$ innovative projects is captured by $S(n_H;a)$.\footnote{This interpretation is natural in fields such as mathematics, where many important open problems are publicly known, so the research questions themselves are freely available. What is scarce is the original idea needed to make progress on them, and $S(n_H;a)$ captures the cost of generating such ideas. Idea ability $a$ can thus include both formulating good research questions and developing novel approaches to existing ones. As AI is solving the known mathematical problems quickly, formulating new questions may become increasingly important in mathematics.  %
}

\smallskip

\textbf{Research rewards.} We assume that the rewards from research are the private benefits researchers obtain through scientific recognition, including attention, citations, and career advancement.\footnote{Intrinsic motivation, such as intellectual curiosity or the satisfaction of working on challenging problems, may also influence researchers’ project choices. This can be incorporated into our model by interpreting \(S(n_H;a)\) as the cost of idea generation net of such satisfaction.}  Let
\begin{equation}\label{def: Q}
    Q= \int [n_L(a,b)+q n_H(a,b)]\,dF
\end{equation}
be the \emph{quality-adjusted} aggregate research output in the market. We assume that, given $Q$, the reward for a routine project is $r_L(1,Q)>0$ and the reward for an innovative project is $r_H(q,Q)>r_L(1,Q)$. The reward functions are assumed to increase with project quality but decrease with $Q$. The latter captures competition for scientific attention: as more and better research is produced, it becomes harder for individual projects to stand out and attract recognition. For instance, suppose there is a fixed amount of scientific attention which is normalized to $1$, and it is allocated in proportion to project quality. Then the rewards are $r_L(1,Q)=1/Q$ and $r_H(q,Q)=q/Q$, which is the continuum Tullock contest specification.\footnote{As usual, the Tullock specification admits a discrete-choice foundation. Consider a finite-market counterpart of our model. Suppose reader $j$ derives utility $u_{ij}=\ln v_i+\varepsilon_{ij}$ from reading paper $i$, where $v_i\in\{1,q\}$ captures the paper's quality and $\varepsilon_{ij}$ captures its idiosyncratic relevance to the reader's own research. If a paper's reward is its probability of being read, the Tullock reward functions follow immediately under standard i.i.d. Gumbel preference shocks.\label{fn Tullock}}

Since project qualities are fixed in our baseline model, for convenience define
\[
R_L(Q)\equiv r_L(1,Q),\qquad
R_H(Q)\equiv r_H(q,Q),
\]
which are both decreasing functions. Let
\begin{equation}\label{def: Delta}
\Delta(Q)\equiv R_H(Q)-e R_L(Q)>0
\end{equation}
denote the net reward advantage of an innovative project relative to the routine output that can be produced with the same amount of execution effort. It is assumed to be positive, which ensures that all researchers would pursue only innovative research if there were no idea-search costs. The presence of idea-search costs counteracts this advantage, generating a meaningful trade-off between routine and innovative research.

For some of our results, we also need $\Delta'(Q)< 0$. That is, a fiercer research competition reduces the net reward advantage of innovative projects. For instance, this is the case when the rewards take a multiplicative form:
\begin{equation}\label{multiplicative reward}
  R_L(Q)=R(Q),\qquad
R_H(Q)=q R(Q),
\end{equation}
where $R'(Q)<0$. Since $\Delta(Q)=(q-e)R(Q)>0$ implies $q>e$, we must have $\Delta'(Q)=(q-e)R'(Q)< 0$. The Tullock contest is a special case of this multiplicative formulation.

\smallskip
\noindent \emph{Remarks.} (i) We regard $\Delta'(Q)<0$ as a plausible assumption. Although innovative research might be better insulated from competition than routine research, its rewards can be more sensitive to competition because the stakes of losing are often higher.\footnote{For example, \citet{HillStein-25-JPE} compare teams that independently work on similar projects in structural biology. Scooped projects are 2.6 percent less likely to be published, but are nearly 20 percent less likely to be published in a top-10 journal.%
} More formally, $\Delta'(Q)<0$ is equivalent to $\frac{\eta_{R_H}}{\eta_{R_L}} > \frac{e R_L}{R_H}$, where $\eta_{R_i}\equiv -\frac{QR_i'(Q)}{R_i(Q)}$ %
is the elasticity of $R_i$ with respect to competition. Since $\Delta(Q)>0$, the right-hand side is less than one. Thus the condition holds when innovative rewards are at least as sensitive to competition as routine rewards, but it can also hold when they are less sensitive.  %

(ii) The assumption that research rewards depend only on \(Q\) is a simplification. For the Tullock specification, it can also be derived from a publication model in the spirit of \cite{Ellison2002}. Suppose the evaluation process is noisy, with each paper of quality \(v\in\{1,q\}\) receiving an evaluation score \(\ln v+\varepsilon\), where \(\varepsilon\) is an idiosyncratic evaluation error. Suppose that there are \(\sigma\) publication slots, and papers scoring above a cutoff \(k\) are published, where \(k\) adjusts to fill all available slots. If \(\varepsilon\) follows a standard exponential distribution and publication slots are sufficiently scarce (\(\sigma\leq Q/q\)), then \(k\geq\ln q\) and the publication probability of a paper of quality \(v\) is \(ve^{-k}\). The market-clearing condition \(Qe^{-k}=\sigma\) then yields the Tullock rewards \(R_L=\sigma/Q\) and \(R_H=\sigma q/Q\).

More generally, we could allow rewards to depend separately on the total numbers of routine and innovative projects, $N_L$ and $N_H$, through reward functions $R_L(N_L,N_H)$ and $R_H(N_L,N_H)$. To capture research competition, both functions should decrease in each argument. Our analysis and main results can be extended to this more general setting under certain conditions.\footnote{Some specifications, however, may be less intuitively appealing. For example, if rewards depended only on the total number of projects $N_L+N_H$, replacing routine projects with innovative ones would leave individual project rewards unchanged. This would fail to capture how the quality of competing research affects scientific recognition.} One simple specification, which is also relevant for the discussion in (i), is to retain the Tullock reward $R_L=1/(N_L+qN_H)$ while assuming $R_H=q/(\lambda N_L+qN_H)$, where $\lambda\in[0,1]$ captures the extent to which routine projects impose competitive pressure on innovative projects. Our baseline model corresponds to $\lambda=1$, whereas $\lambda=0$ represents the polar case in which innovative projects are completely insulated from competition from routine projects. Our main aggregate results remain qualitatively unchanged whenever $\lambda>0$. (The details are available upon request.)

\smallskip
\textbf{Research competition equilibrium.} A type-$(a,b)$ researcher who chooses the research profile $(n_L,n_H)$ receives the expected payoff
\begin{equation}\label{baseline: pi}
    \pi(n_L,n_H;a,b,Q)\equiv n_LR_L(Q)+ n_HR_H(Q)-S(n_H;a)-E(n_L+e n_H;b)\,.
\end{equation}
Each researcher forms rational expectations about $Q$. Given each of them is small relative to the research community, they take $Q$ as given when choosing their own research profiles to maximize $\pi(n_L,n_H;a,b,Q)$. We have assumed that rewards and costs are separable across project types and research tasks in the payoff function. This separability simplifies our analysis. We will discuss the case with more general reward and cost structures in Section \ref{sec: general reward and cost}.

An equilibrium of research competition is $\{Q^*,n_L(a,b;Q),n_H(a,b;Q)\}$ such that:

(i) For every \((a,b,Q)\),
    \[
    \bigl(n_L(a,b;Q),\,n_H(a,b;Q)\bigr) \in \operatorname*{arg\,max}_{n_L,\,n_H\ge 0}\; \pi(n_L,n_H;a,b,Q).
    \]

(ii) The quality-adjusted aggregate output is consistent with individual choices:
    \[
    Q^*=\int\left[n_L(a,b;Q^*)+qn_H(a,b;Q^*)\right]\,dF.
    \]

\smallskip

\textbf{AI and research ability.} We take the view that AI improves researchers' productivity, but the gains are concentrated disproportionately in execution. AI can substantially reduce the time spent on tasks such as coding, computation, data processing, literature synthesis, and drafting. By contrast, identifying important research questions, recognizing promising directions, and exercising scientific judgment are likely to remain more dependent on researchers' own abilities. Accordingly, we model AI as improving execution ability $b$, while leaving idea ability $a$ unchanged.

More specifically, let $\phi(b;a)>b$ denote the post-AI execution ability of a researcher with pre-AI abilities $(a,b)$. As a result, for each $a$, the conditional distribution of execution ability shifts upward in the sense of first-order stochastic dominance (FOSD).\footnote{Alternatively, we could assume directly that AI induces an FOSD improvement in the distribution of $b$ conditional on each $a$. Our results on equilibrium existence and uniqueness continue to hold under this more general formulation. However, an FOSD shift at the distribution level allows some individual researchers' execution ability to decline, which seems less plausible in our setting.} We assume that $\phi(b;a)$ is continuous. %
We sometimes parameterize post-AI execution ability as $\phi(b;a,\tau)$, where $\tau\ge 0$ indexes the level of AI technology, and assume that $\phi(b;a,0)=b$ and $\phi_\tau(b;a,\tau)>0$.

\medskip
\noindent\emph{Remark.} Our model can readily accommodate the possibility that AI also helps researchers develop ideas. One approach is to allow AI to improve $a$ directly. Unsurprisingly, if AI improves $a$ substantially more than $b$ (a scenario that seems unlikely given current AI capabilities), many of our results would be reversed. %
An alternative approach is to make an improvement of $b$ have an indirect effect on the cost of idea search. In Section \ref{sec: general reward and cost}, we consider a convex cost function $C\big(S(n_H;a)+E(n_L+e n_H;b)\big)$ to capture the possibility that idea search and project execution compete for a researcher's limited time. Holding execution effort fixed, AI which improves $b$ only frees up time for idea search and thereby reduces its marginal cost. However, we show that, under a relatively mild condition, improved execution ability induces researchers to expand execution sufficiently that the net indirect effect of AI on idea search is negative. This only reinforces our main insights.

\section{Equilibrium Analysis}\label{sec: equ}
We first study an individual researcher's portfolio choice problem, and then investigate the existence and uniqueness of the research competition equilibrium. The analysis focuses on the pre-AI market with the baseline abilities $(a,b)$.

\subsection{Individual choice}
Recall $m\equiv n_L+e n_H$ is a researcher's total execution effort. Using $n_L=m-e n_H$, we can rewrite an individual researcher's problem as
\begin{equation}
\max_{m,n_H\geq0}~mR_L(Q)+n_H\Delta(Q)-S(n_H;a)-E(m;b)
\quad\text{subject to}\quad
m\geq e n_H.
\label{eq:noeffort_transformed}
\end{equation}
The objective function is strictly concave in $(m,n_H)$ and the constraint set is
convex, so this optimization problem has a unique solution.

For convenience, we introduce a few pieces of notation. Let $\hat m(b,Q)>0$ and $\hat n_H(a,Q)>0$ respectively solve
\begin{equation}
R_L(Q)=E_m(\hat m;b) \quad \text{and} \quad \Delta(Q)=S_n(\hat n_H;a).
\label{eq:mbar nbar}
\end{equation}
(Note that, given $S_n(0;a)>0$, the second equation has a strictly positive solution only if $\Delta(Q)>S_n(0;a)$.) They are the optimal solution whenever the problem \eqref{eq:noeffort_transformed} admits an interior solution with $n_H>0$ and $m>e n_H$ (so $n_L>0$).

Let $a_R(Q)$ solve
\begin{equation}\label{aR}
S_n(0;a_R)=\Delta(Q)
\end{equation}
if this equation has an interior solution; similarly, let $a_I(b,Q)$ solve
\begin{equation}\label{aI}
    S_n\left(\frac{\hat m(b,Q)}{e};a_I\right)=\Delta(Q)
\end{equation}
if this equation has an interior solution.\footnote{When a corner solution applies, define
\[
a_R(Q)=
\begin{cases}
\bar a, & \text{if } S_n(0;\bar a)\ge \Delta(Q),\\
\underline a, & \text{if } S_n(0;\underline a)\le \Delta(Q),
\end{cases}
\quad \text{and} \quad
a_I(b,Q)=
\begin{cases}
\bar a, & \text{if } S_n\left(\hat m(b,Q)/e;\bar a\right)\ge \Delta(Q),\\
\underline a, & \text{if } S_n\left(\hat m(b,Q)/e;\underline a\right)\le \Delta(Q).
\end{cases}
\]
}
As we will see, $a_R$ and $a_I$ will serve as the boundaries separating researchers according to their project portfolio choices. In what follows, for notational simplicity, we do not explicitly deal with the case when $a_R$ or $a_I$ is a corner solution. %
Notice that, given $S_{nn}>0$ and $S_{na}<0$, we have $S_n\left(\hat m/e;a_R\right)>S_n(0;a_R)=\Delta(Q)$, so $a_R(Q)<a_I(b,Q)$. Also, from \eqref{aI} we derive
\[
\frac{\partial a_I}{\partial b}
=
-\frac{S_{nn}}{e S_{na}}\hat m_b
>0
\]
as $\hat m_b>0$ from the definition of $\hat m$, so $a_I(b,Q)$ increases in $b$.

The following lemma characterizes an individual researcher's optimal project choice. (All the omitted proofs are relegated to the appendix.)
\begin{lemma}\label{lemma: individual choice}
For a given $Q$, the optimal project choice of an individual researcher with abilities $(a,b)$ is characterized by three regions.

\begin{enumerate}
\item \textbf{Routine-only region}: If $a\le a_R(Q)$, the researcher undertakes routine projects only, with $n_H=0$ and $n_L=\hat m(b,Q)$.

\item \textbf{Mixed region}: If $a_R(Q)<a<a_I(b,Q)$, the researcher undertakes both routine and innovative projects, with $n_H=\hat n_H(a,Q)$ and $n_L=\hat m(b,Q)-e\hat n_H(a,Q)>0$.

\item \textbf{Innovative-only region}: If $a\ge a_I(b,Q)$, the researcher undertakes innovative projects only, with $n_L=0$ and $n_H=n_I(a,b,Q)>0$ as the unique solution to
\begin{equation}
R_H(Q)
=
S_n(n_H;a)+e E_m(e n_H;b).
\label{eq:innovative_foc_general}
\end{equation}

\end{enumerate}
\end{lemma}

\begin{figure}[h]
        \centering
        \begin{tikzpicture}[x=1cm,y=1cm,>=Stealth]
            \def\xmax{6}
            \def\ymax{6}

            \draw[thick] (0,0) rectangle (\xmax,\ymax);

            \node[below] at ({\xmax/2},-0.2) {$a$};
            \node[left]  at (-0.20,{\ymax/2}) {$b$};

            \draw[thick]
            plot[smooth] coordinates {(2.4,0)  (2.4,6)};

            \draw[thick]
            plot[smooth] coordinates {(3,0)  (3.7,2.7)
                                      (4.6,3.9) (6,5.4)};

            \node[align=center] at (1.1,4) {\small routine-only\\[-0.15em]$\mathcal R$};
            \node[align=center] at (4,4.75) {\small mixed\\[-0.15em]$\mathcal M$};
            \node[align=center] at (4.7,1.25) {\small innovative-only\\[-0.15em]$\mathcal I$};

            \node[rotate=0,fill=white,inner sep=1pt] at (2.4,3.23)
                {\small $a=a_R(Q)$};
            \node[rotate=52,fill=white,inner sep=1pt] at (4.15,3.23)
                {\small $a=a_I(b,Q)$};

        \end{tikzpicture}
        \caption{Individual project-choice regions for a fixed aggregate quality $Q$.}
        \label{fig:general-optimal-project-choice}
\end{figure}
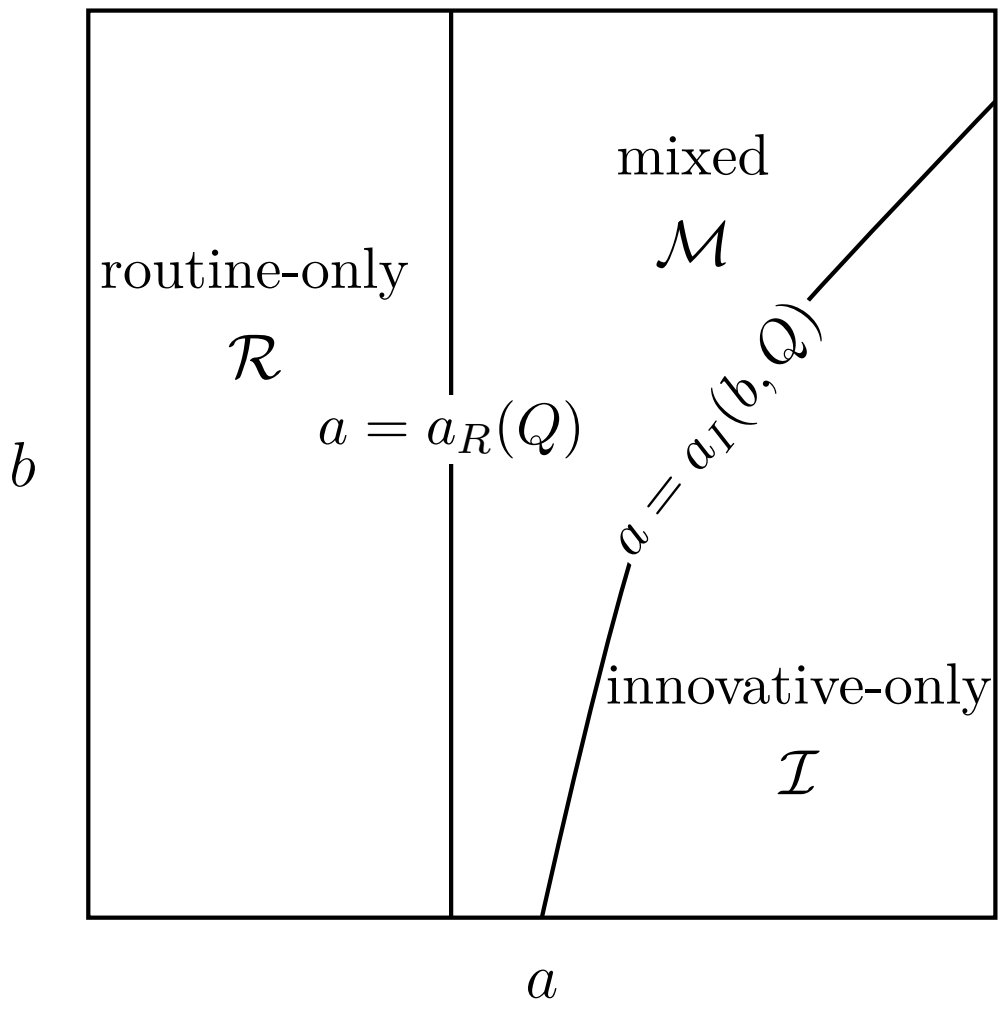

Figure \ref{fig:general-optimal-project-choice} illustrates researchers' optimal project choices. Researchers with low idea ability specialize in routine projects. For them, $\Delta(Q)\le S_n(0;a)$, so it too costly to find even the first innovative idea. Those with high idea ability but limited execution ability specialize in innovative projects: for these researchers, taking on routine projects would use scarce execution capacity and drive up the marginal cost of implementing innovative projects too quickly. The remaining researchers with more balanced abilities work on both types of projects.

From the definitions of $\hat m$, $\hat n_H$, and $n_I$ in \eqref{eq:mbar nbar} and \eqref{eq:innovative_foc_general}, it is straightforward to obtain the following results on how $a$, $b$, and $Q$ affect a researcher's project portfolio.
\begin{corollary}\label{coro:individual comp}
    The optimal individual project choice has the following properties:
    \begin{enumerate}
        \item In the routine-only region, $n_L=\hat m(b,Q)$ increases in $b$ and decreases in $Q$.
        \item In the mixed region, $n_H=\hat n_H(a,Q)$ increases in $a$, and decreases in $Q$ if and only if $\Delta'(Q)<0$, while $n_L=\hat m(b,Q)-e \hat n_H(a,Q)$ increases in $b$, decreases in $a$, and may move in either direction with $Q$.
        \item In the innovative-only region, $n_H=n_I(a,b,Q)$ increases in both $a$ and $b$ and decreases in $Q$.
        \item %
        A researcher's share of innovative projects, $n_H/n$, is weakly increasing in $a$ and weakly decreasing in $b$, with both relationships strict in the mixed region.
    \end{enumerate}
\end{corollary}

Fix $b$. As idea ability $a$ rises, the researcher's choice remains unchanged until $a$ reaches $a_R(Q)$. Upon entering the mixed region, she undertakes more innovative projects and fewer routine projects, since finding innovative ideas becomes less costly.\footnote{Whether her total number of projects rises or falls depends on whether $e>1$. Specifically, $n_L+n_H=\hat m+(1-e)\hat n_H$, where $\hat m$ is independent of $a$ and $\hat n_H$ is increasing in $a$; hence the total number decreases in $a$ if and only if $e>1$.} As $a$ increases further, she eventually enters the innovative-only region, where the number of innovative projects $n_H$ continues to increase with $a$.

Now fix $a$ high enough that the researcher is in the innovative-only region when $b$ is low. When $b$ is low, limited execution capacity keeps innovative output small, so the marginal cost of discovering additional innovative ideas is also low, making it optimal to focus exclusively on innovative projects. As $b$ improves, she undertakes more innovative projects, which raises the marginal cost of discovering further innovative ideas. Eventually, she begins to pursue routine projects as well and enters the mixed region. Once there, her innovative output remains constant, and further improvements in $b$ are absorbed entirely by additional routine projects, leading to a reallocation of her research portfolio toward routine projects.\footnote{The independence of $n_H$ from $b$ in the mixed region is driven by our additive reward and cost structure. %
This property fails if we consider more general reward or cost functions. We discuss this more general case in Section \ref{sec: general reward and cost}. There we show that the main insights of the paper remain unchanged under a mild condition.}

An increase in $Q$ intensifies competition and reduces the rewards from both types of projects, leading researchers who specialize in either type to reduce their output. For mixed researchers, the effect on innovative output depends on how the net reward advantage of innovative projects, $\Delta(Q)$, varies with $Q$: they undertake fewer innovative projects if $\Delta'(Q)<0$ and more if $\Delta'(Q)>0$. The effect on routine output is ambiguous: a lower reward discourages routine production, but in the case of $\Delta'(Q)<0$ the reduction in innovative projects frees up execution capacity for routine projects.

\smallskip

\textbf{The multiplicative-quadratic (MQ) case.} When the reward functions take the multiplicative form in \eqref{multiplicative reward} and the cost functions take the quadratic form in \eqref{quadratic cost}, the individual problem is analytically solvable:
\[
a_R(Q)=\frac{1}{(q-e)R(Q)}, \quad a_I(b,Q)%
=a_R(Q)+\frac{b}{e (q-e)},
\]
and
\[
\hat m(b,Q)=bR(Q), \quad \hat n_H(a,Q)=a(q-e)R(Q)-1, \quad n_I(a,b,Q)=\frac{qR(Q)-1/a}{1/a+e^2/b}.
\]
The observations in Corollary \ref{coro:individual comp} can be easily verified in this example. In the mixed region, $n_L=\hat m-e \hat n_H$ decreases in $Q$ if and only if $b/a>e (q-e)$, and the individual innovative share $n_H/n$ decreases in $Q$.

\subsection{Market equilibrium}

In the equilibrium, the quality-adjusted aggregate research output $Q^*$ should satisfy
\begin{equation}
Q^*=\int
\left[
n_L(a,b;Q^*)+q n_H(a,b;Q^*)
\right]dF(a,b),
\label{eq:noeffort_equilibrium}
\end{equation}
where $n_L$ and $n_H$ are characterized in Lemma \ref{lemma: individual choice}. We assume that the integral on the right-hand side is well defined.\footnote{Given the coercivity conditions, this is the case, for example, when $\bar a,\bar b<\infty$. In that case, for any $Q>0$, both $n_L$ and $n_H$ are uniformly bounded across researchers, so the integral is finite.} %

\begin{proposition}\label{prop: equ existence}
Suppose that there exists $\varepsilon\in (0,1)$ (which can be arbitrarily small) such that
\begin{equation}\label{equ cond}
    (q-e)\Delta'(Q)\le (1-\varepsilon)\,\inf_{n_H,a}S_{nn}(n_H;a)
\end{equation}
for all $Q$. %
Then the research competition game has a unique equilibrium where $Q^*$ solves \eqref{eq:noeffort_equilibrium} and each researcher's optimal project choice is characterized by Lemma \ref{lemma: individual choice}.
\end{proposition}

As discussed above, a higher $Q$ intensifies competition and reduces output in the two specialized regions. This is a force for the right-hand side of \eqref{eq:noeffort_equilibrium} to decrease in $Q$. The mixed region, however, is more complicated, as routine and innovative output may respond to a higher $Q$ in opposite directions. In the proof, we show that condition \eqref{equ cond} ensures that even in this region, individual research quality has a slope of strictly less than one in $Q$. Then the equilibrium existence and uniqueness follow. Note that in the multiplicative-quadratic case, as noted earlier, the assumption $\Delta(Q)>0$ implies $q>e$ and hence $\Delta'(Q)=(q-e)R'(Q)<0$, so condition \eqref{equ cond} holds automatically.

From now on, unless otherwise stated we maintain the assumptions in Proposition \ref{prop: equ existence}. When AI improves execution ability, this affects individual production both directly and indirectly through their effect on equilibrium $Q^*$. %

\section{The Impact of AI}\label{sec: impact}

In this section, we study the impact of AI by comparing the pre-AI equilibrium with researcher abilities $(a,b)$ to the post-AI equilibrium with abilities $(a,\phi(b;a)>b)$. We begin with a simple result on $Q$, which measures the intensity of research competition.
\begin{proposition}\label{MQ Q}
   When AI improves execution ability, the equilibrium quality-adjusted aggregate research output $Q^*$ increases.
\end{proposition}

This result follows directly from Corollary \ref{coro:individual comp}. For any given $Q$, $n_L$ increases in $b$ in both the routine-only and mixed regions, and $n_H$ is independent of $b$ in the mixed region and increases in $b$ in the innovative-only region. Thus, AI shifts the right-hand side of \eqref{eq:noeffort_equilibrium} upward at every $Q$, implying an increase in the equilibrium $Q^*$ under the uniqueness condition in Proposition \ref{prop: equ existence}.%

\subsection{The case of homogeneous researchers}\label{sec: homogeneous}

To build intuition, let us first consider the simple case of homogeneous researchers with the same abilities $(a,b)$. Suppose initially all researchers specialize in innovative projects. We examine how research outcomes evolve as AI continuously improves their execution ability $b$. Suppose $\Delta'(Q)<0$. This simple case is useful in illustrating the interaction between the direct productivity effect and the congestion effect before introducing the distributional effect.

When researchers specialize in innovative projects, we have $n_H=Q^*/q$ in equilibrium, so it follows immediately from Proposition~\ref{MQ Q} that AI increases innovative output. As execution ability improves, however, researchers eventually enter the mixed region. In this region, as we have known, holding $Q$ fixed, $n_H$ is independent of $b$, i.e., AI has no direct effect on innovative output. However, since AI increases $Q^*$, the congestion effect then unambiguously reduces innovative output. Meanwhile, both routine output $n_L=Q^*-qn_H$ and total output $n=Q^*-(q-1)n_H$ increase. If $\lim_{Q\to\infty}\Delta(Q)<S_n(0;a)$, sufficiently advanced AI eventually induces researchers to specialize in routine projects.\footnote{Here we assume that $\lim_{b\to\infty}E_m(m;b)=0$, ensuring that $Q^*\to\infty$ as $b\to\infty$.}

Therefore, as AI improves, innovative output first increases and then decreases, reaching its maximum precisely when researchers start undertaking routine projects. In contrast, total research output increases throughout, while the innovative share $n_H/n$ weakly decreases.

\medskip

In the following, we turn to the general case of heterogeneous researchers. Researcher heterogeneity enriches the picture in two respects. First, when some researchers specialize in innovation while others take on both types of projects, the aggregate impact of AI on innovative output becomes less straightforward. Second, AI may disproportionately expand the output of certain types of researchers, thereby affecting the composition of aggregate research output. As we show below, the aggregate innovative share can even increase when every individual researcher's innovative share weakly decreases.

To obtain sharper results, in the remainder of Section \ref{sec: impact} we focus on the more tractable \emph{multiplicative-quadratic (MQ)} case. (In Appendix \ref{sec: beyond MQ}, we discuss how these results extend to the general case.) Recall that in the MQ case, $\Delta'(Q)<0$.

\subsection{Specialization and research output}

We first examine how AI affects individual and aggregate research output. %
Let
\[
N_L\equiv \int n_L(a,b;Q^*)\,dF, \qquad N_H\equiv \int n_H(a,b;Q^*)\,dF, \qquad N\equiv N_L+N_H
\]
denote the total number of routine projects, innovative projects, and projects of both types, respectively.

We need to introduce some additional notation. Let $Q_0$ and $Q_1>Q_0$ be the pre-AI and post-AI equilibrium aggregate research qualities, respectively. Define
\begin{equation}\label{eq: log ratios}
 \dphi(a,b)\equiv \log \frac{\phi(b;a)}{b}> 0,\qquad
 \dR\equiv -\log \frac{R(Q_1)}{R(Q_0)}>0.
\end{equation}
Here $\dphi(a,b)$ measures the proportional execution-ability gain from AI---a proxy for the direct effect, whereas $\dR$ captures the congestion effect on rewards. %
(Note that $\dphi$ is a primitive while $\dR$ depends on equilibrium $Q$'s.)
Let
\begin{equation}\label{eta_R}
    \eta_R\equiv -\frac{QR'(Q)}{R(Q)}
\end{equation}
be the reward elasticity with respect to $Q$.

\begin{proposition}\label{MQ project choice}
Suppose AI raises execution ability from $b$ to $\phi(b;a)$.
\begin{enumerate}
\item %
More researchers specialize in routine projects, and fewer researchers specialize in innovative projects. For researchers who remain in the same region:
\vspace{-5pt}
\begin{enumerate}
    \item A routine-only researcher undertakes more projects if $\dphi>\dR$.
    \item Every mixed researcher undertakes fewer innovative projects, more routine projects if $\dphi>\dR$, and more projects in total if, in addition, $e>1$.
    \item An innovative-only researcher undertakes more projects if $(e/q)\dphi>\dR$.
\end{enumerate}

\item %
Both $N_L$ and $N$ increase if
\begin{equation}\label{eq:MQ-balanced-AI}
 \frac{\dpmin}{\dpmax} >
 \frac{\bar\eta_R}{1+\bar\eta_R},
\end{equation}
where $\dpmin\equiv\inf_{a,b}\dphi(a,b)$, $\dpmax\equiv\sup_{a,b}\dphi(a,b)$, and $\bar\eta_R\equiv\sup_Q \eta_R(Q)$.

\item The effect on $N_H$ is generally ambiguous. In particular,
\begin{enumerate}
    \item If $\lim_{Q\to 0}\Delta(Q)>1/\underline a$,
    then there exists $\hat\phi_L>0$ such that $N_H$ increases
    if $\phi(b;a)<\hat\phi_L$ for all $(a,b)$.

    \item If $\lim_{Q\to\infty}\Delta(Q)<1/\bar a$,
    then there exists $\hat\phi_H>0$ such that $N_H=0$
    if $\phi(b;a)>\hat\phi_H$ for all $(a,b)$.
\end{enumerate}

\end{enumerate}
\end{proposition}

The result concerning specialization follows from how AI shifts the specialization boundaries. Since $\Delta'(Q)<0$ in the MQ case, the congestion effect reduces the relative reward from innovation, shifting both the routine-only boundary $a_R(Q)$ and the innovative-only boundary $a_I(b,Q)$ to the right. Together with the fact that AI leaves the distribution of $a$ unchanged while shifting the distribution of $b$ upward, these shifts imply that more researchers specialize in routine projects and fewer specialize in innovative projects.

For individual project choice, the impact of AI hinges on the balance between the direct effect, measured by $\delta_{\phi}$ for routine projects and $e \delta_{\phi}$ for innovative projects, and the congestion effect, measured by $\delta_R$ for routine projects and $q \delta_R $ for innovative projects. Note that the required conditions are not fully primitive as $\delta_R$ depends on how equilibrium $Q^*$ responds to AI. However, in the proof we establish an upper bound:
\begin{equation}\label{delta_R bound}
    \dR\le \frac{\bar \eta_R}{1+\bar \eta_R}\dpmax.
\end{equation}
With this bound, it is immediate to see that condition \eqref{eq:MQ-balanced-AI} guarantees $\dphi>\dR$, so all researchers in the routine-only and mixed regions take on more routine projects and then $N_L$ increases. On the other hand, the market equilibrium condition \eqref{eq:noeffort_equilibrium} implies that
\begin{equation}\label{eq:Q and Ns}
    Q^*=N_L+qN_H=(1-q)N_L+qN.
\end{equation}
Since $q>1$ and AI increases $Q^*$ and $N_L$, it follows that $N$ must also increase, regardless of whether $N_H$ increases or not.

A simple example is when $\phi(b;a)=b(1+\tau)$, i.e., when AI scales up everybody's execution ability by the same proportion. Then $\delta_{\phi}=\log(1+\tau)$ is a constant across researchers, so \eqref{eq:MQ-balanced-AI} holds automatically and both $N_L$ and $N$ increase. This example is depicted in Figure \ref{fig:AI_numerical_comparison}(a) below.

The impact of AI on innovative output is less clear-cut than in the homogeneous case. AI induces innovative-only researchers to undertake more innovative projects if the congestion effect is sufficiently weak, but induces mixed researchers to undertake fewer. The aggregate effect is therefore generally ambiguous. Under the conditions in part 3(a), execution abilities are sufficiently low both before and after AI that researchers produce relatively few projects. The marginal cost of generating innovative ideas thus remains low, and all researchers specialize in innovation. Consequently, the increase in $Q$ under AI translates entirely into higher innovative output. In contrast, under the conditions in part 3(b), execution abilities after AI are sufficiently high that researchers produce a large number of projects. Under the assumed reward condition, the resulting congestion erodes the net reward advantage of innovative projects to such an extent that innovative research disappears altogether. Thus, when initial execution abilities are sufficiently low, modest productivity gains from AI stimulate innovation, while continued improvements can hinder and eventually eliminate it.

\subsection{Research composition}
We now examine how AI affects the composition of research projects, measured by the innovative share $N_H/N$, which also determines average project quality $Q/N$.

For a fixed $Q$, we already know from Corollary \ref{coro:individual comp} that the individual innovative-project share $s$ weakly decreases when execution ability improves. As shown in the proposition below, this remains true after taking into account the endogenous congestion effect. This is referred to as the ``individual composition effect," a consequence of both the individual reallocation effect and the congestion effect.

However, even if AI reduces every researcher's innovative share $s$, it need not reduce the aggregate innovative share $N_H/N$. To see that,  notice that $N_H=\mathbb E[n_H]=\mathbb E[ns]=\operatorname{Cov}(n,s)+N\mathbb E[s]$, so
\[
\frac{N_H}{N}=\mathbb E[s]+\frac{\operatorname{Cov}(n,s)}{N},
\]
where expectations are with respect to $F(a,b)$. Although the first term must decrease due to the individual composition effect, the second term may increase, which stems from the distributional effect and is referred to as the ``reweighting effect" in this discussion. In particular, if AI disproportionately expands the output of more innovation-oriented researchers, the covariance may become more positive or less negative, potentially offsetting the effect from the first term.

This offsetting can arise in two ways. First, AI may particularly benefit researchers with high $a$, who tend to be more innovation oriented. Second, researchers with low $b$, who on average tend to be more innovation oriented, may benefit disproportionately from AI and substantially expand their output while remaining relatively innovation-oriented. In either case, AI increases the output weight on those more innovation-oriented researchers, so that the reweighting effect can dominate the individual composition effect. The two conditions in the proposition below are designed to control these two possibilities, so that the reweighting effect does not outweigh the individual composition effect.

When the baseline abilities $a$ and $b$ are independent, let us define two \emph{size-biased} distributions of the execution ability before and after AI:
\begin{equation}\label{eq:G}
 G_0(z)=\frac{\displaystyle\int_{b\le z}b\,dF_b(b)}
                  {\displaystyle\int b\,dF_b(b)},\qquad
 G_1(z\mid a)=
 \frac{\displaystyle\int_{\phi(b;a)\le z}\phi(b;a)\,dF_b(b)}
      {\displaystyle\int\phi(b;a)\,dF_b(b)}.
\end{equation}
Here $G_0$ is the pre-AI distribution of execution ability weighted by $b$, and $G_1(\cdot\mid a)$ is the post-AI distribution of execution ability weighted by $\phi(b;a)$, conditional on idea ability $a$. Note that $a$ and $\phi(b;a)$ can be correlated even when $a$ and $b$ are independent.

\begin{proposition}\label{MQ composition}
Suppose that AI increases execution ability from $b$ to $\phi(b;a)$.
\begin{enumerate}
    \item For every researcher, the share of innovative projects $s\equiv n_H/n$ weakly decreases.
    \item Suppose the baseline abilities $a$ and $b$ are independent. If
    \begin{equation}\label{phi cond}
        \int \phi(b;a)dF_b(b) \,\, \text{is weakly decreasing in $a$}
    \end{equation}
    and
    \begin{equation}\label{G cond}
        G_1(z\mid a) \le G_0(z) \quad \text{for every $z$ and $a$},
    \end{equation}
then the aggregate innovative share $N_H/N$ also weakly decreases and so does the average project quality $Q^*/N$.
\end{enumerate}
\end{proposition}

The first condition in result 2 simply ensures that researchers with stronger idea abilities, who are more innovation-oriented, are not particularly favored by AI. The second condition can be understood as follows. AI improves everyone's execution ability, so the distribution of execution ability necessarily shifts upward in ordinary FOSD. However, once we weight researchers by their execution abilities as a proxy for research output, this upward shift is no longer guaranteed. As noted above, AI may disproportionately benefit researchers with initially weak execution abilities, increasing their relative weight in research production. Size-biased distributions account for this reweighting effect, and condition \eqref{G cond} requires that the upward shift in the distribution survive such reweighting. This rules out the second possibility of offsetting discussed above.
Together, these conditions guarantee that the reweighting effect does not overturn the individual composition effect.\footnote{Note that whenever AI decreases $N_H/N$, it must increase $N$ and $N_L$. To see the former, notice $Q=N[1+(q-1)\frac{N_H}{N}]$, so given $Q$ increases and $q>1$, $N$ must increase. The latter simply follows from $N_L=(1-\frac{N_H}{N})N$.}

The following corollary reports two cases of $\phi(b;a)$ in which both conditions \eqref{phi cond} and \eqref{G cond} are satisfied.
\begin{corollary}\label{coro: composition}
Suppose that the baseline abilities $a$ and $b$ are independent. AI weakly reduces $N_H/N$ if $\phi(b;a)$ is weakly decreasing in $a$ and either of the following conditions holds: $\phi(b;a)/b$ is weakly increasing in $b$, or $\phi(b;a)\ge\bar b$ for all $(a,b)$.

\end{corollary}

The role of the condition that $\phi(b;a)$ is weakly decreasing in $a$ has been explained before. In the first case, stronger researchers with higher initial $b$ receive proportionally greater improvements, reinforcing the tendency toward routine research. In the second case, AI raises everyone's execution ability to at least the highest pre-AI level. Such a substantial improvement ensures that, for any given idea ability $a$, every researcher's post-AI innovative share is no greater than the lowest pre-AI share. Consequently, the aggregate innovative share decreases, even though, in contrast to the first case, initially \emph{weaker} executors may benefit proportionally more from AI. Thus, the corollary highlights that what matters is not only who benefits more from AI, but also how much their execution abilities improve.

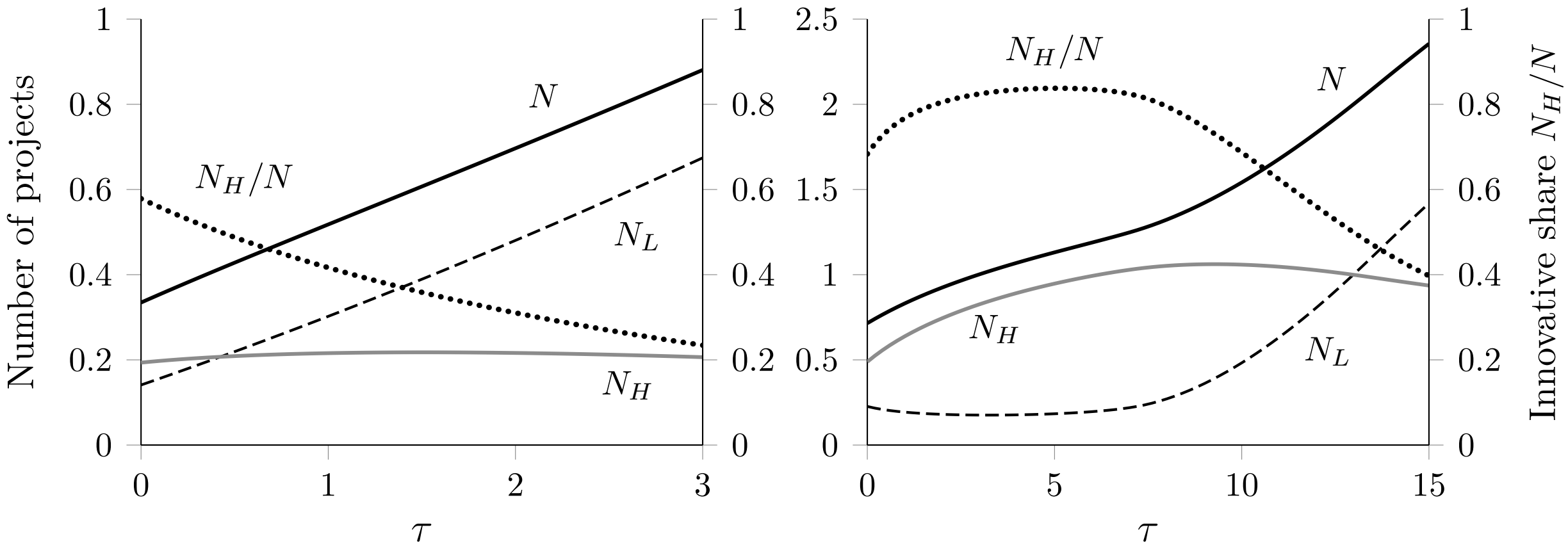
\begin{figure}[h]
\centering
\begin{tikzpicture}
\pgfplotsset{
  fig2base/.style={scale only axis, width=5.8cm, height=4.4cm, xmin=0, ymin=0,
    tick align=outside, tick label style={font=\footnotesize}, every axis plot/.append style={line join=round}},
  totalN/.style={black, line width=1.1pt},
  routineN/.style={black, line width=0.8pt, dash pattern=on 4pt off 1.8pt},
  innovN/.style={black!45, line width=1.1pt},
  shareN/.style={black, line width=1.6pt, line cap=round, dash pattern=on 0pt off 2.8pt},
}
\begin{scope}[xshift=0cm]
\begin{axis}[fig2base, xmax=3, ymax=1,
  xtick={0,1,2,3}, ytick={0,0.2,...,1},
  axis y line*=left, axis x line*=bottom,
  xlabel={$\tau$}, ylabel={\small Number of projects},
  name=axa]
\addplot[routineN] table[x=tau, y=NL] {fig2_panel_a.dat};
\addplot[innovN]   table[x=tau, y=NH] {fig2_panel_a.dat};
\addplot[totalN]   table[x=tau, y=N]  {fig2_panel_a.dat};
\node at (axis cs:2.15,0.82) {\footnotesize $N$};
\node at (axis cs:2.65,0.49) {\footnotesize $N_L$};
\node at (axis cs:2.6,0.14) {\footnotesize $N_H$};
\end{axis}
\begin{axis}[fig2base, xmax=3, ymax=1,
  axis y line*=right, axis x line=none, ytick={0,0.2,...,1},
  ]
\addplot[shareN] table[x=tau, y=share] {fig2_panel_a.dat};
\node[above] at (axis cs:0.55,0.55) {\footnotesize $N_H/N$};
\end{axis}
\node[below=3pt] at (axa.outer south) {(a) $\phi(b)=b(1+\tau)$};
\end{scope}
\begin{scope}[xshift=7.5cm]
\begin{axis}[fig2base, xmax=15, ymax=2.5,
  xtick={0,5,10,15}, ytick={0,0.5,...,2.5},
  axis y line*=left, axis x line*=bottom,
  xlabel={$\tau$},
  name=axb]
\addplot[routineN] table[x=tau, y=NL] {fig2_panel_b.dat};
\addplot[innovN]   table[x=tau, y=NH] {fig2_panel_b.dat};
\addplot[totalN]   table[x=tau, y=N]  {fig2_panel_b.dat};
\node at (axis cs:12.4,2.15) {\footnotesize $N$};
\node at (axis cs:12.3,0.55) {\footnotesize $N_L$};
\node at (axis cs:3.4,0.68) {\footnotesize $N_H$};
\end{axis}
\begin{axis}[fig2base, xmax=15, ymax=1,
  axis y line*=right, axis x line=none, ytick={0,0.2,...,1},
  ylabel={\small Innovative share \footnotesize$N_H/N$},]
\addplot[shareN] table[x=tau, y=share] {fig2_panel_b.dat};
\node[above] at (axis cs:5.0,0.85) {\footnotesize $N_H/N$};
\end{axis}
\node[below=3pt] at (axb.outer south) {(b) $\phi(b)=b+\tau$};
\end{scope}
\end{tikzpicture}
\vspace{-2em}
\caption{The impact of AI on aggregate research output and composition.}
\vspace{5pt}
\begin{minipage}{0.95\textwidth}
\footnotesize
In both panels, $e=2$, and rewards follow the Tullock specification $R(Q)=1/Q$. In Panel (a), $q=6$, $a$ and $b$ are uniform on $[0,1]$, and AI scales execution ability proportionally from $b$ to $(1+\tau)b$. In Panel (b), $q=4$, $a$ is uniform on $[4,6]$ and $b>0$ has a CDF $1-(1+b)^{-3/2}$, and AI increases execution ability additively from $b$ to $b+\tau$.
\end{minipage}
\label{fig:AI_numerical_comparison}
\end{figure}

Figure \ref{fig:AI_numerical_comparison} reports two parameterized examples. In the example in the left panel, $\phi(b;a,\tau)=b(1+\tau)$ belongs to the first case in Corollary \ref{coro: composition}, so $N_H/N$ decreases in $\tau$. In this example, as explained before both $N_L$ and $N$ increase in $\tau$, while $N_H$ increases in $\tau$ first and then decreases. %
In the example in the right panel, $\phi(b;a,\tau)=b+\tau$ does not belong to either case in Corollary \ref{coro: composition}. In this example, a relatively small AI improvement increases $N_H/N$, and it also increases $N_H$ but decreases $N_L$. There are two key features in this counterexample. First, $\phi/b$ decreases in $b$, so proportionally lower-$b$ researchers benefit more from AI. Since lower-$b$ researchers are more likely to be in the innovative-only region, this generates a positive reweighting effect. Second, the distribution of $b$ is highly skewed toward zero, so there is substantial mass of researchers with low execution ability. For a relatively small AI improvement, many of these researchers remain in the innovative-only region, which strengthens the reweighting effect. In both examples $N_H$ is non-monotonic in $\tau$.%

\smallskip
\noindent \emph{Remark.} Our results in Proposition \ref{MQ composition} and Corollary \ref{coro: composition} can be extended to the case when $a$ and $b$ are negatively correlated in a properly defined sense.\footnote{More precisely, define the size-biased conditional distributions $G_0(z\mid a)$ as in \eqref{eq:G}, replacing $F_b(b)$ with $F_b(b\mid a)$. We say that $a$ and $b$ are negatively correlated if $G_0(z \mid a_1) \leq G_0(z \mid a_2)$ for every $z$ and $a_2>a_1$. The full details are available upon request.} Intuitively, if AI disproportionately improves the execution ability of high-$b$ researchers, negative correlation implies that it also tends to benefit researchers with lower $a$. This creates an additional force toward a lower share of innovative projects. Positive correlation, by contrast, introduces competing forces, making the overall effect of AI more ambiguous.%

\subsection{Researcher welfare}

We now examine how AI affects researcher welfare. AI has two opposing effects: it helps reduce execution costs, but the resulting increase in aggregate research output intensifies competition and reduces research rewards. It is not surprising that some researchers may be harmed by AI due to the congestion effect. We are more interested in identifying which types of researchers are most likely to be harmed.%

Recall $\dphi$ and $\dR$ defined in \eqref{eq: log ratios}, and define
\begin{equation}\label{eq:Gamma_definition}
 \Gamma(x)\equiv
 \log\!\left(1-\frac{e}{q}+\frac{e}{q}e^{x/2}\right)
\end{equation}
for $x>0$. The concavity of the log function and $q>e$ imply $\frac{e }{q}\frac{x}{2}<\Gamma(x)<\frac{x}{2}$.

\begin{proposition}\label{prop:MQ-welfare-general}
Suppose AI raises execution ability from $b$ to $\phi(b;a)$.
\begin{enumerate}%
\item Every researcher weakly benefits if $\dR\leq\Gamma(\dpmin)$ and weakly suffers if $\dR\geq \frac{1}{2}\dpmax$.

\item Suppose $\phi(b;a)=\phi(b)$. Fix $b>0$ with $\phi(b)>b$. Then:
\vspace{-5pt}
\begin{enumerate}
    \item If $\dR\leq\Gamma(\dphi(b))$, every researcher with this $b$
weakly benefits from AI.
    \item If $\Gamma(\dphi(b))<\dR<\frac12\dphi(b)$, researchers with intermediate idea abilities suffer from AI, while those with sufficiently low or high idea abilities benefit, provided the relevant types are in the support.
    \item If $\dR\geq\frac{1}{2}\dphi(b)$, every researcher with this $b$ weakly suffers from AI.
\end{enumerate}

\end{enumerate}
\end{proposition}

Result 1 reports sufficient conditions for all researchers to benefit or suffer under AI. Using \eqref{delta_R bound}, a primitive condition for all researchers to benefit is
\[
\frac{\Gamma(\dpmin)}{\dpmax}\ge \frac{\bar \eta_R}{1+\bar \eta_R}.
\]
Given $\dR$ is common across researchers, result 2 helps us rank the welfare impact of AI across researchers if the AI improvement is the same for researchers with identical $b$. Notice that $\Gamma(\dphi(b))$ is increasing in $\dphi$ so in $\phi(b)/b$. Therefore, if $\phi(b)/b$ increases with $b$, low-$b$ groups are more vulnerable; if $\phi(b)/b$ decreases with $b$, high-$b$ groups are more vulnerable. In either case, for intermediate-$b$ groups, they are vulnerable when their idea abilities are intermediate.

If we consider a marginal AI improvement, some sharper results are available. When AI technology is parameterized as $\phi(b;a,\tau)$, let
\begin{equation}\label{epsilon_phi}
    \varepsilon_{\phi}(a,b)\equiv \frac{\tau \phi_{\tau}(b;a,\tau)}{\phi(b;a,\tau)}
\end{equation}
be the elasticity of execution ability with respect to AI technology, which is the counterpart of $\dphi$. Let
\begin{equation}\label{epsilon_R}
    \varepsilon_R=\eta_R\,\frac{\tau Q'(\tau)}{Q(\tau)}
\end{equation}
be the elasticity of equilibrium reward $R(Q(\tau))$ with respect to AI technology, which is the counterpart of $\dR$.\footnote{More precisely, for a marginal AI improvement, $\dphi\approx \varepsilon_{\phi} d\tau/\tau$, and $\dR \approx\varepsilon_Rd\tau/\tau$.} Notice also that $\Gamma(x)\approx (e/2q)x$ when $x\approx 0$.

\begin{corollary} \label{coro: marginal}
Suppose AI technology is parameterized as $\phi(b;a,\tau)$ and consider %
a marginal increase of $\tau$. Then results in Proposition \ref{prop:MQ-welfare-general} hold with $\dphi$, $\dR$, and $\Gamma(\dphi)$ replaced by $\varepsilon_\phi$, $\varepsilon_R$, and $(e/2q)\varepsilon_\phi$, respectively.
In particular, if $\phi(b;a,\tau)=\phi(b;\tau)$, among the researchers with the same $b$, those at the mixed and innovative-only boundary are most likely to be harmed by AI.
\end{corollary}

Let \(\pi(a,b;\tau)\) be a researcher's equilibrium payoff. In the proof, we show that $d\pi/d\tau<0$ if and only if
\[
\varepsilon_R>\varepsilon_\phi(a,b)\chi(a,b),
\quad \text{where} \quad
\chi(a,b)\equiv\frac{m^2/(2\phi)}{R(Q)(n_L+qn_H)}.
\]
Intuitively, this requires the congestion effect $\varepsilon_R$ to be sufficiently stronger than the direct effect $\varepsilon_{\phi}$. When $\phi(b;a,\tau)=\phi(b;\tau)$, $\varepsilon_\phi$ is independent of $a$, so the sign of $d\pi/d\tau$ among researchers with the same $b$ is fully determined by $\chi(a,b)$. %
In the proof, we show that $\chi(a,b)$ reaches its minimum at the mixed and innovative-only boundary, and so researchers on that boundary are the most vulnerable.

The intuition is as follows. In the MQ case, intensified competition erodes the net reward advantage of innovative projects, making researchers who undertake more innovative projects more likely to be harmed by AI. On the other hand, by reducing execution costs, AI benefits researchers who devote more effort to execution to a greater extent. Holding $b$ fixed, as $a$ increases, innovative output is initially zero in the routine-only region and then increases in the other two regions, whereas execution effort $m$ remains constant throughout the routine-only and mixed regions and increases only in the innovative-only region. In the MQ case, the interplay between these two forces makes researchers on the mixed/innovative-only boundary the most vulnerable to AI.

Figure \ref{fig: individual impact of AI} below illustrates $d\pi/d\tau$ in a Tullock example. In this example, for a fixed $b$, the researchers at the mixed/innovative-only boundary are not only the most vulnerable but also suffer the most. However, in general, relative vulnerability and the magnitude of absolute welfare losses are different.

\begin{figure}[h]
    \centering
    \includegraphics[width=0.75\textwidth]{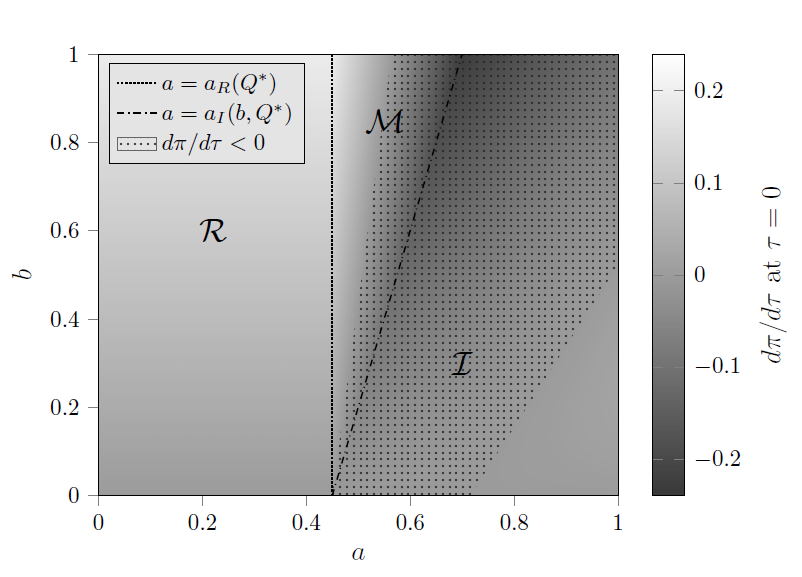}
    \caption{Individual welfare effects of AI.}
     \label{fig: individual impact of AI}
     \vspace{5pt}
\begin{minipage}{0.95\textwidth}
\footnotesize
A Tullock-quadratic example with $\phi=b(1+\tau)$, $q=4$, $e=2$, and independent
uniform $a,b\in[0,1]$. Researchers in the dotted area are harmed by AI, while those outside benefit.
\end{minipage}
\end{figure}

\smallskip

\noindent \emph{Remark.} Researcher heterogeneity is both realistic and important for our analysis. Researchers with different abilities choose different research portfolios and also respond differently to AI. As discussed in Section~\ref{sec: homogeneous}, with homogeneous researchers, the innovative share $N_H/N$, can never increase, as the reweighting effect is absent. In that case, it is also no longer meaningful to examine who gains and who loses from AI. Other issues we discuss later, such as endogenous AI use, endogenous entry, and the impact of AI on research collaboration, will become less interesting as well. %

\section{Policy Interventions}\label{sec: policy}

To discuss policy implications, we need to specify a social welfare function. A general specification could be $V(N_L, N_H)$ minus the research cost, where $V(\cdot)$ represents the social value of research output. To make enough progress, however, we adopt a simpler objective, motivated by the following considerations. First, in many cases the social value of research output is much greater than researchers' effort costs, making it reasonable to abstract from the cost component. Second, routine projects may generate much lower social value than innovative projects. In such cases, we may also abstract from the contribution of $N_L$. This also helps highlight the potential market failure caused by AI: an expansion of routine research intensifies competition for rewards and crowds out socially valuable innovation.  %

For these reasons, we adopt a deliberately stark objective in which the social planner aims to maximize $N_H$. %
It would then be ideal to provide no rewards for routine projects while appropriately rewarding innovative projects. A less ideal policy would be to let routine and innovative projects compete in separate pools, so that $R_L$ depends only on $N_L$ and $R_H$ only on $N_H$. This would eliminate the congestion effect across project types, in which case AI increases both $N_L$ and $N_H$. However, such a policy requires a perfect screening mechanism to distinguish the two types of projects, which is unlikely to be feasible in practice. %

In what follows, we consider a simple \emph{quota} policy $n_L+n_H\leq\bar n$ imposed on all researchers. It restricts the number of projects a researcher can undertake (e.g., the number of papers a researcher can submit every year). We argue that AI and a well-designed quota can be \emph{complements} in promoting innovation: without a quota, as shown before sufficiently advanced AI tends to eliminate innovative research; with an appropriately chosen quota, however, AI instead tends to boost innovative research.%

\subsection{The case of homogeneous researchers}
It is helpful to first revisit the homogeneous case studied in Section~\ref{sec: homogeneous}. Let us focus on the case of $q>e\geq 1$ and $\Delta'(Q)<0$.\footnote{The case of $e<1$ is substantially more complicated and admits no simple characterization of the optimal quota even in this homogeneous case.} Recall that, in the absence of a quota, as AI improves execution ability $b$, innovative output first increases and then decreases, reaching its maximum at some $b^*$ at which researchers start undertaking routine projects. %

When $b\leq b^*$, researchers specialize in innovative projects and their output $n_H(b)$ increases in $b$, in which case of course there is no need to introduce a quota. When $b>b^*$, a quota becomes desirable to restrict the production of routine projects. Define $n_H^*\equiv n_H(b^*)$. One candidate quota policy is $\bar n=n_H^*$. Given this quota and $e\ge 1$, researchers keep producing $n_H=n_H^*$ innovative projects as AI advances, %
eliminating the downward trend in the absence of quota.

It turns out that when $e>1$ we can find a better quota policy than $\bar n=n_H^*$. Consider a quota $\bar n$, and suppose researchers devote the entire quota to innovative projects. For this to be optimal, researchers must have no incentives to replace an innovative project with a routine one. This requires
\[
S_n(\bar n;a)+(e-1)E_m(e\bar n;b)\le R_H(q\bar n)-R_L(q\bar n),
\]
where the left-hand side captures the marginal cost savings from such a substitution and the right-hand side captures the corresponding reward loss. (Recall that when \(b=b^*\), this condition holds with equality at \(\bar n=n_H^*\).) Since the former increases in $\bar n$ given $e\ge 1$ and the latter decreases in $\bar n$ (which is implied by $\Delta'(Q)<0$ and $e\ge 1$), there is a unique quota $\bar n^*$ that solves
\begin{equation}\label{eq: optimal quota homogeneous}
S_n(\bar n^*;a)+(e-1)E_m(e\bar n^*;b)
=R_H(q\bar n^*)-R_L(q\bar n^*).
\end{equation}
This actually defines the optimal quota. To see that, consider any quota under which researchers undertake $n_H$ innovative projects. The same substitution argument implies
\[
\begin{aligned}
S_n(n_H;a)+(e-1)E_m(en_H;b)
&\leq S_n(n_H;a)+(e-1)E_m(m;b)\\
&\leq R_H(Q)-R_L(Q)\\
&\leq R_H(qn_H)-R_L(qn_H),
\end{aligned}
\]
where the first and last inequalities follow from \(m\geq en_H\) and \(Q\geq qn_H\), respectively. Together with \eqref{eq: optimal quota homogeneous}, this implies \(n_H\leq\bar n^*\).

\begin{figure}[H]
    \centering
    \begin{tikzpicture}
\pgfmathsetmacro{\bstar}{2.5*((sqrt(5.5)-1)/2)^2}
\begin{axis}[
    width=8cm, height=6cm,
    axis lines*=left, axis line style={gray},
    tick style={gray}, tick align=outside,
    tick label style={font=\small},
    xmin=0, xmax=6, ymin=0, ymax=0.9,
    xtick={0,1,2,3,4,5,6}, ytick={0,0.2,0.4,0.6,0.8},
    xlabel={$b$}, ylabel={Innovative output},
    samples=100, no markers, clip=false
]
\draw[gray,densely dotted]
    (axis cs:\bstar,0) -- (axis cs:\bstar,0.672604);
\addplot[black,line width=1.1pt,domain=0:sqrt(\bstar)]
    ({x^2},{6*x/(x+sqrt(13*x^2+56.25))});
\addplot[black,line width=1.1pt,domain=\bstar:6]
    {3/(1+sqrt(7+5.625/x))};
\addplot[black,dashed,line width=1.1pt,domain=\bstar:5.0625]
    {2.25/(sqrt(x+1.828125)-0.375)-1};
\addplot[black,dashed,line width=1.1pt] coordinates {(5.0625,0) (6,0)};
\node[above,font=\small] at (axis cs:4,0.77) {Optimal quota};
\node[above right,font=\small] at (axis cs:2.8,0.275) {No quota};
\end{axis}
\end{tikzpicture}
    \caption{The impact of AI on innovative output with homogeneous researchers.}
\label{fig: optimal quota homogeneous}

\begin{minipage}{0.95\textwidth}
\footnotesize
A Tullock-quadratic example with homogeneous researchers,
where $q=2$, $e=1.25$, and $a=3$.%
\end{minipage}

\end{figure}
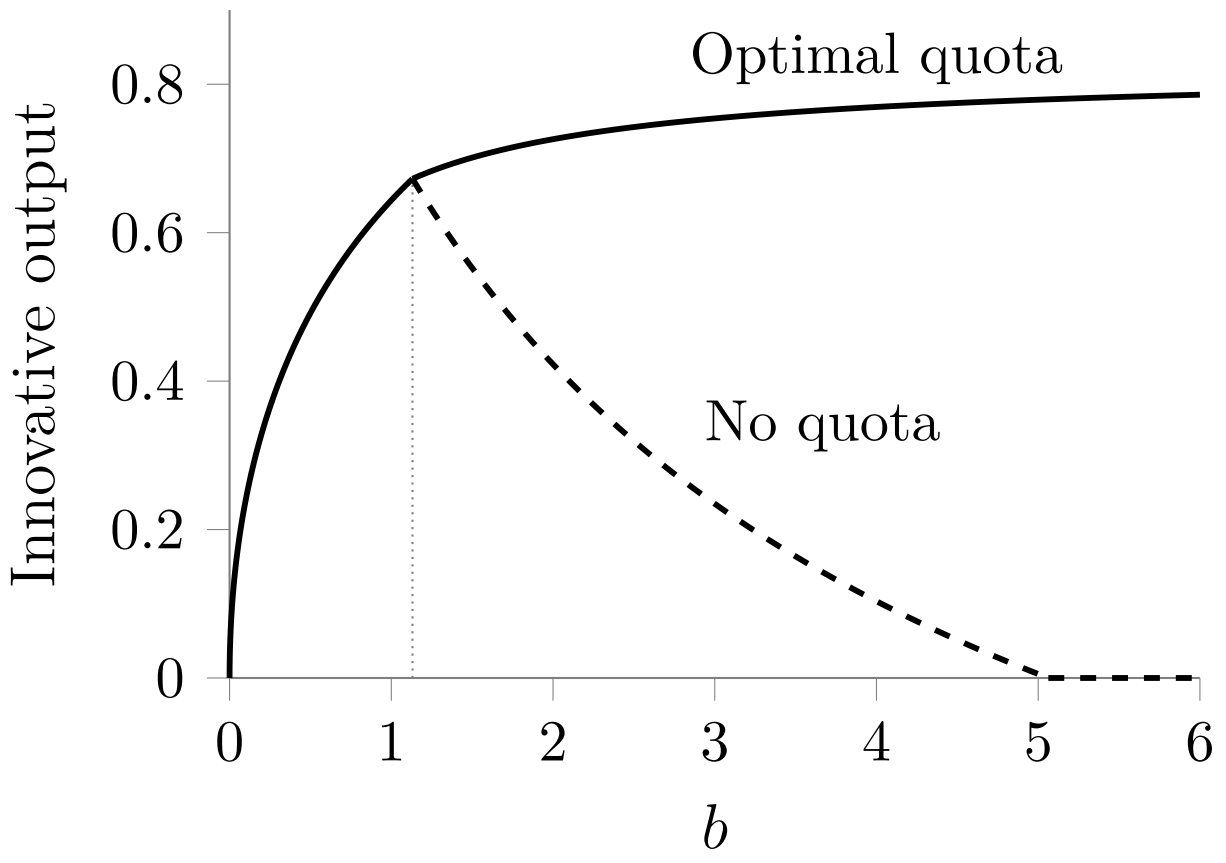

It is clear from \eqref{eq: optimal quota homogeneous} that whenever $e>1$, $\bar n^*>n_H^*$ and it increases in $b>b^*$. That is, under the optimal quota innovative output increases as AI advances. Figure~\ref{fig: optimal quota homogeneous} illustrates this result and contrasts it with the unregulated outcome.

\subsection{The general case}
Return to the general case with heterogeneous researchers. Researcher heterogeneity introduces an additional complexity in the design of a common quota: a quota sufficiently restrictive to discourage routine research among some researchers may unduly constrain innovative research among others. This makes it hard to fully characterize the optimal quota. Nevertheless, we show below that the complementarity between AI and quota policy continues to hold when AI is sufficiently advanced.

Consider the MQ case with the parameterized execution ability $\phi(b;a,\tau)$. Let $N_H(\bar n,\tau)$ denote equilibrium innovative output under quota $\bar n$ and at AI level $\tau$, and let $N_H^*(\tau) \equiv \sup_{\bar n>0}N_H(\bar n,\tau)$ be innovative output under the optimal quota.

\begin{proposition}\label{prop.quota}
    Suppose AI improves execution ability to $\phi(b;a,\tau)$, $q>e\geq 1$, %
    and $\bar a(q-1)\lim_{Q\to 0}R(Q)>1$. An optimal quota exists and $N_H^*(\tau)>0$ for every $\tau\geq0$. Moreover,
    \begin{enumerate}
        \item At any $\tau$ such that $\sup_{a,b}~ \phi(b;a,\tau) \geq \bar{a} e (q-e)$, $N^*_H(\tau)>N_H(\infty,\tau)$.

        \item At any $\tau$ such that $\inf_{a,b}~ \phi(b;a,\tau) \geq \bar{a} e (q-1)$, $N_H^*(\tau)$ is weakly increasing in $\tau$ and the increase is strict if $e>1$. If, in addition, the average pre-AI execution ability $\mathbb E[b]$ is sufficiently low, then $N_H^*(\tau)>N_H^*(0)$.

    \end{enumerate}
\end{proposition}

The condition $\bar a(q-1)\lim_{Q\to 0}R(Q)>1$ is mild and ensures that it is desirable for some researchers to undertake innovative projects when congestion is sufficiently low. %
By keeping congestion sufficiently low, a quota can sustain positive innovation even when AI is arbitrarily advanced. It can therefore prevent the collapse of innovation identified in part~3(b) of Proposition \ref{MQ project choice}.

Result 1 provides a sufficient condition for an optimal quota to strictly increase aggregate innovation relative to the unregulated outcome. The condition requires some researchers to have sufficiently high execution ability, which as shown in the proof ensures that the number of projects those researchers undertake individually exceeds the maximum number of innovative projects undertaken by any individual researcher. A quota set between these two levels then forces researchers with high execution ability to cut back on routine projects without forcing anyone to reduce their innovative output. Such a quota increases aggregate innovation in equilibrium,\footnote{If the quota mitigates congestion, it of course increases aggregate innovation. If, instead, it increases $Q$ and exacerbates congestion, then it lowers rewards and thus reduces aggregate execution effort. The accounting identity $Q=\int m\,dF+(q-e)N_H$ and $q>e$ then imply a higher $N_H$.} and an optimal quota achieves at least as much.%

The intuition for result 2 is that, when AI is sufficiently advanced, it is optimal to set a quota that is binding for all researchers. Further improvements in AI then no longer induce researchers to undertake more projects but instead affect their choice of project composition. When innovative projects require more execution input than routine projects, AI reduces the additional execution cost of replacing a routine project with an innovative one, thereby encouraging innovative research. (This incentive is strict when $e>1$.) Although the resulting increase in $Q$ intensifies competition, this congestion effect only dampens, rather than overturns, the positive effect on innovation. %
Moreover, if researchers' initial execution abilities are sufficiently limited, even the best pre-AI quota can induce only a small amount of innovative research, which can be surpassed under sufficiently advanced AI.

\begin{figure}
    \centering
    \begin{tikzpicture}[
  x=1.02cm,y=7.45cm,
  quota axis/.style={draw=black!58,line width=.4pt},
  quota optimal/.style={black,line width=1pt,line join=round},
  quota free/.style={black,line width=.9pt,dash pattern=on 3pt off 2.5pt},
  quota label/.style={font=\small,inner sep=1pt},
  quota tick/.style={font=\footnotesize,inner sep=2pt}]
  \node[rotate=90] at (-1.08,.30) {Innovative output};
 \foreach \dx/\paneltitle in {
      0/{(a) Persistent complementarity},
      7.12/{(b) Eventual complementarity}}{
    \begin{scope}[shift={(\dx,0)}]
      \draw[quota axis] (0,.60) -- (0,0) -- (6,0);
      \foreach \t in {0,...,6}
        \draw[quota axis] (\t,0) -- ++(0,-4pt) node[below,quota tick,black] {$\t$};
      \foreach \h in {0,0.2,0.4,0.6}
        \draw[quota axis] (0,\h) -- ++(-4pt,0) node[left,quota tick,black] {$\h$};
      \node at (3,-.116) {$\tau$};
      \node at (3,-.207) {\paneltitle};
    \end{scope}
  }
  \begin{scope}[shift={(0,0)}]
    \draw[quota free] (0,.2268)
      .. controls (.168,.3451) and (.4592,.3469) .. (.56,.3469)
      .. controls (.936,.3469) and (1.3684,.246) .. (1.5,.2201)
      .. controls (1.92,.1375) and (2.43,.0902) .. (3,.0592)
      .. controls (3.66,.0233) and (4.56,.0012) .. (6,.00005);
    \draw[quota optimal] (0,.2272)
      .. controls (.0532,.2652) and (.1176,.2887) .. (.14,.2967)
      .. controls (.2264,.3277) and (.3704,.3615) .. (.5,.383)
      .. controls (.77,.4278) and (1.19,.4669) .. (2,.4971)
      .. controls (2.8,.5269) and (4,.5486) .. (6,.5636);
    \node[quota label] at (4.00,.592) {Optimal quota};
    \node[quota label] at (3.34,.146) {No quota};
  \end{scope}
  \begin{scope}[shift={(7.12,0)}]
    \draw[gray,densely dotted,thin] (.537,0) -- (.537,.4082);
    \draw[quota free] (0,.5155)
      .. controls (.0672,.49) and (.1152,.4561) .. (.24,.4036)
      .. controls (.3008,.378) and (.544,.275) .. (1,.197)
      .. controls (1.24,.1559) and (1.66,.0942) .. (2.5,.0527)
      .. controls (3.4,.0083) and (4.54,0) .. (5.5,0) -- (6,0);
    \draw[quota optimal] (0,.5422)
      .. controls (.0864,.5215) and (.1296,.4959) .. (.24,.464)
      .. controls (.3885,.4211) and (.5073,.4105) .. (.537,.4082)
      .. controls (.6526,.4215) and (.8837,.4539) .. (1.5,.4836)
      .. controls (1.8,.498) and (2.25,.5148) .. (3,.5298)
      .. controls (3.54,.5406) and (4.44,.5544) .. (6,.5655);
    \node[quota label] at (4.00,.592) {Optimal quota};
    \node[quota label] at (3.34,.112) {No quota};
  \end{scope}
\end{tikzpicture}
    \caption{The impact of AI on innovative output with heterogeneous researchers.}
\label{fig:quota-heterogeneous}
\vspace{5pt}
\begin{minipage}{0.95\linewidth}
\footnotesize
In both Tullock--quadratic examples, $q=1.5$, $e=1.25$, and $\phi(b;\tau)=b+\tau$.
Let $a\sim U[0,10]$ and $\varepsilon\sim U[0,0.25]$ be independent,
and let $b=\beta(a/10)^3+\varepsilon$. Idea and execution abilities are independent in
Panel~(a) with $\beta=0$ and positively correlated in Panel~(b) with $\beta=2.5$.
\end{minipage}
\end{figure}
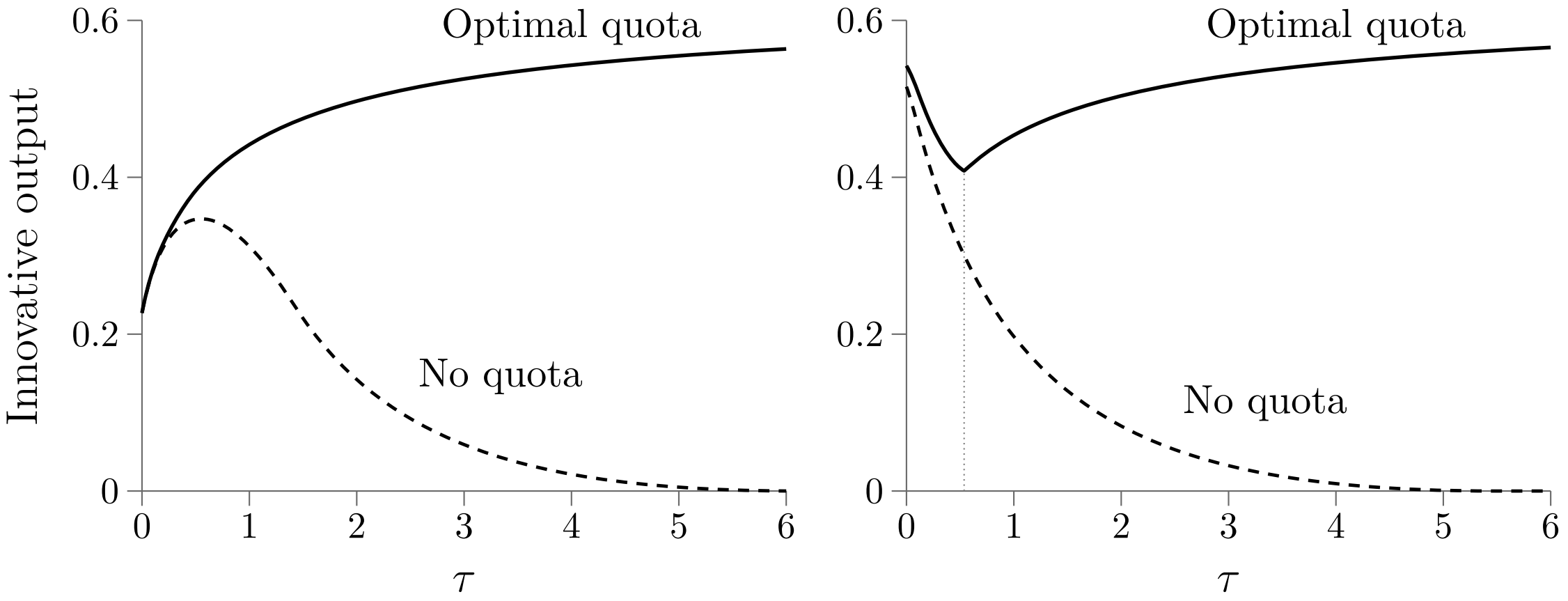

Figure~\ref{fig:quota-heterogeneous} illustrates the impact of AI on innovative output with and without an optimal quota in two Tullock–quadratic examples. Panel (a) is qualitatively similar to the homogeneous case in Section 5.1. Without regulation, innovative output first increases and then decreases in AI capability, whereas under the optimal quota it increases throughout. Panel (b), however, shows that even under the optimal quota, innovative output can initially decrease as AI improves. Thus, result 2 of Proposition 6 need not extend to small $\tau$. Intuitively, when AI is not sufficiently advanced, the optimal quota may not bind for all researchers, and the expansion of routine output among unconstrained researchers may crowd out innovative research even under the optimal quota.\footnote{More precisely, in this example, idea and execution abilities are positively correlated, so researchers with low execution abilities also tend to have weak idea abilities. These researchers are more likely to specialize in routine research and less likely to be constrained by the quota. When AI is relatively mild, the expansion of routine output among these unconstrained researchers can crowd out innovation by other researchers.} As AI advances further, it becomes optimal to impose a substantially tighter quota that eventually binds for all researchers,\footnote{In panel (b), as $\tau$ increases from 0.53 to 0.54, the fraction of researchers constrained by the optimal quota jumps from 41\% to 93\%. That explains the sharp turning point.} at which point the complementarity between AI and quota policy identified in the homogeneous case reemerges.

Another important difference from the homogeneous case is that, even when the optimal quota binds for all researchers (which happens when $\tau$ exceeds about 0.57 in panel (a) and about 0.6 in panel (b)), many researchers continue to undertake routine projects. (If a quota were sufficiently restrictive to induce these researchers to specialize in innovative projects, it would unduly constrain innovative output among researchers with stronger idea abilities.) For example, at $\tau=6$, approximately 58\% of researchers in both panels still undertake routine projects, which account for approximately 43\% of aggregate research output.

\section{Endogeneity: Forces for and Against Innovation}\label{sec: endogeneity extensions}

We now return to the baseline model without regulation and explore four additional channels through which AI may promote or discourage innovation by endogenizing execution effort per project, AI use, entry into the research profession, and the precision of research evaluation. %

\subsection{Endogenous research effort}\label{sec: endogenous effort}

So far, we have assumed that each type of research project has a fixed quality and requires a fixed amount of execution input. In practice, however, project quality often also depends on how much effort a researcher devotes to its implementation. In this extension, we allow researchers to choose their execution effort for innovative projects.%

Slightly abusing notation, suppose now that apart from the number of projects $n_L$ and $n_H$, a researcher also chooses an execution effort level $e$ for each of her innovative project if she undertakes any. (We continue to normalize both the execution input and quality of routine projects to one.\footnote{This normalization is innocuous in the MQ specification considered below. Suppose a routine project has quality \(q_L(e_L)\) when a researcher devotes execution effort \(e_L\) to it. One can readily check that a researcher, if she undertakes routine research, will choose \(e_L\) to maximize \(q_L(e_L)/e_L\), independently of her abilities and the intensity of competition $Q$. Provided that this ratio admits a unique positive maximizer, we can normalize both the optimal effort and the resulting quality.}) Let $q(e)$ denote the resulting quality of an innovative project. We assume that $q(0)=0$, $q'>0$, $q''<0$, and $q'(e)\to 0$ as $e\to\infty$. To capture the quality advantage of innovative projects over routine projects, we further assume that $q(1)>1$, so that when a researcher exerts the same effort level of $1$, an innovative project generates higher quality than a routine project.

We focus on the MQ case. The expected payoff of a type-$(a,b)$ researcher who chooses $(n_L, n_H, e)$ is therefore
\begin{equation*}
    \pi(n_L,n_H,e;a,b) \equiv [n_L+q(e) n_H] R(Q) - S(n_H;a) - E(n_L+e n_H;b)\,,
\end{equation*}
where $Q = \int [n_L+q(e) n_H]dF$.

\paragraph{Individual choice and market equilibrium.} By changing variable, $m \equiv n_L+e n_H$, the researcher solves
\begin{equation*}
    \max_{m,n_H,e\geq 0}~
    mR(Q)+(q(e)-e)n_H R(Q) -  S(n_H;a) - E(m;b)
    \quad\text{subject to}\quad
    m\geq e n_H.
\end{equation*}
We first ignore the constraints and let
\[
    e^* \equiv \operatorname*{arg\,max}_{e\geq0}~ q(e)-e.
\]
The objective is zero at $e=0$ and strictly positive at $e=1$, so this problem has a unique solution $e^*>0$. We assume the quality return does not diminish too fast so that $q(e^*)>1$, which means the quality of the innovative project is higher than the routine project at the unconstrained optimum.

Define $\gamma \equiv q(e^*)-e^*>0$, then $\gamma R(Q)$ is the counterpart of the net reward advantage of innovative projects $\Delta(Q)=(q-e)R(Q)$ in the baseline model. Also define $A(e)\equiv q(e)-eq'(e)$. It measures the quality rent associated with an innovative idea.
In this endogenous effort model, the individual problem continues to generate the same three regions as in the baseline model. The corresponding boundaries are
\[
    a_R(Q)\equiv \frac{1}{\gamma R(Q)},
    \qquad
    a_I(b,Q)\equiv
     a_R(Q)+\frac{b}{\gamma e^* },
\]
for any $Q>0$. The optimal individual choices have the following characterization.

\begin{lemma}\label{lem:effort-MQ-choice}
In the MQ case with endogenous effort choice, for a given $Q$ the optimal choice of a type-$(a,b)$ researcher is characterized as follows:
\begin{enumerate}
    \item \textbf{Routine-only region:} If $a\le a_R(Q)$, then $n_H=0$ and $n_L=bR(Q)$.

    \item \textbf{Mixed region:} If $a_R(Q)<a<a_I(b,Q)$, then $e=e^*$, $n_H=a \gamma R(Q)-1$, and $n_L=bR(Q)-e^*n_H>0$.

    \item \textbf{Innovative-only region:} If $a\ge a_I(b,Q)$, then $n_L=0$ and $(e,n_H)$ is the unique solution to
    \begin{equation}\label{eq:effort-I-FOC}
        R(Q)q'(e)=\frac{en_H}{b},
        \qquad
        R(Q)A(e)=\frac{1+n_H}{a}.
    \end{equation}
    Moreover, $e\le e^*$, with equality at the mixed-innovative boundary. In the interior of the innovative-only region,
    \[
        \frac{\partial n_H}{\partial a}>0,
        \quad
        \frac{\partial e}{\partial a}<0,
        \quad
        \frac{\partial n_H}{\partial b}>0,
        \quad
        \frac{\partial e}{\partial b}>0,
        \quad
        \frac{\partial n_H}{\partial Q}<0,
        \quad
        \frac{\partial e}{\partial Q} >0.
    \]
\end{enumerate}
\end{lemma}

The first two regions closely parallel the baseline. The only difference is that now the endogenous effort and quality for each innovative project in the mixed region are $e^*$ and $q(e^*)$, which remain independent of both abilities. %
Endogenous effort matters most in the innovative-only region. Better idea ability increases the number of innovative projects but \emph{lowers} effort per project so their quality. Intuitively, when idea-rich researchers have more projects to work on, they spread execution capacity and invest less in each one. In contrast, better execution ability raises both project quantity and quality. On the other hand, as competition intensifies, decreasing reward makes innovative-only researchers undertake fewer projects but devote \emph{more} effort to each project.

Notice also that the innovative projects in the innovative-only region have \emph{lower} qualities than those in the mixed region. Moreover, they may even have lower qualities than a routine project which has a normalized quality of one. In particular, researchers with sufficiently high $a$ may produce innovative projects with quality $q(e)<1$.\footnote{To make this precise, let $\underline e\equiv q^{-1}(1) < e^*$. Then the researcher's optimal $e(a,b) < \underline e$ if and only if
\[
 a >
 \frac{1+bR(Q)\frac{q'(\underline e)}{\underline e}}{R(Q)\left[1-\underline eq'(\underline e)\right]}
 >
 a_I(b,Q).
\]
Hence, whenever the relevant cutoff lies in the type space, sufficiently idea-rich researchers optimally choose $e<\underline e$ and produce projects with quality $q(e)<1$. Note, however, that even when $q(e)<1$, an innovative project generates more quality per unit of execution input than a routine project, that is, $q(e)/e>1$.} This captures the scenario that a researcher with abundant ideas but relatively low execution ability may work on many good ideas but with compromised implementation quality.

Given the characterization of individual choices, equilibrium existence and uniqueness can be established by the same logic from the baseline case.

\paragraph{The impact of AI.} As in Proposition \ref{MQ project choice}, the routine-only region expands and the innovative-only region contracts under AI. For researchers who remain routine-only or mixed, the effects of AI parallel those in the baseline model. Since routine-only researchers undertake no innovative projects, while mixed researchers always choose effort $e^*$, the baseline comparative statics and conditions involving $\delta_{\phi}$ and $\delta_R$ continue to apply, with exogenous effort $e$ replaced by $e^*$. The details are relegated to Appendix \ref{appsec: endogenous effort}.

The key difference arises in the innovative-only region, where researchers can adjust effort per project in addition to the number of projects. Lemma \ref{lem:effort-MQ-choice} shows that optimal effort in this region increases in both execution ability $b$ and aggregate quality $Q$. Since AI raises both, researchers who remain innovative-only increase effort per project. The effect on their project numbers, however, remains ambiguous. Congestion reduces the reward $R(Q)$, while higher effort raises the quality rent $A(e)$, partially offsetting the reward decline. The first-order condition \eqref{eq:effort-I-FOC} implies that the number of innovative projects increases if
\[
    \delta_A\equiv\log\frac{A(e_1)}{A(e_0)}>\delta_R,
\]
where $e_0$ and $e_1$ denote pre- and post-AI effort levels, respectively.

Similarly, the total number of routine projects increases if condition \eqref{eq:MQ-balanced-AI} in the baseline holds. The effect on both $N_H$ and $N$ is generally ambiguous since researchers may use improved execution technology to raise the quality of existing projects rather than to undertake more innovative projects. However, similar to Proposition \ref{MQ project choice}, sufficiently large improvements in AI eliminate innovative research entirely. Endogenous effort cannot prevent this outcome since the competition will eventually erodes the finite maximum net quality advantage $\gamma\equiv\max_e\{q(e)-e\}$ of innovative projects.

Under the same condition as in Proposition \ref{MQ composition}, the individual and aggregate innovative-project share decreases. However, with endogenous quality, the change of the average quality may not have the same direction. In particular, the change in average quality can be decomposed as
\begin{equation*}
    \frac{Q_1}{N_1} - \frac{Q_0}{N_0} = (\bar{q}_{H,0}-1)\left(\frac{N_{H,1}}{N_1}-\frac{N_{H,0}}{N_0}\right) + \frac{N_{H,1}}{N_1} (\bar{q}_{H,1}-\bar{q}_{H,0})
\end{equation*}
where $\bar{q}_{H,j} \equiv \int q(e_j) n_{H,j} dF/ N_{H,j}$ is the average quality of the innovative projects. In the baseline, the quality of the innovative project is exogenously fixed at $q>1$. Hence, the decrease of innovative-project share leads to a decrease in average quality. Here, the second term can be positive, because researchers can use improved execution technology to raise the effort and thus the quality of innovative projects. Table \ref{tab:endogenous average quality} provides a numerical example for such opposite changes.

\begin{table}[h]
\centering
\begingroup
\small
\setlength{\tabcolsep}{9pt}
\renewcommand{\arraystretch}{1.12}
\begin{tabular}{lrr}
\toprule
 & Before AI & After AI\\
\midrule
Innovative share $N_H/N$ & $0.91$ & $0.67$\\
Mean innovative quality $\bar{q}_H$ & $3.86$ & $5.37$\\
Average quality $Q/N$ & $3.59$ & $3.94$\\
\bottomrule
\end{tabular}
\endgroup

\caption{The impact of AI with endogenous research effort.}
\label{tab:endogenous average quality}
\vspace{5pt}
\begin{minipage}{0.95\textwidth}
\footnotesize
A Tullock-quadratic example with $q(e)=4\sqrt{e}$ and $R(Q)=1/Q$.
$(a,b)$ uniform on $[0,4]\times[0,2]$, and AI raises execution
ability from $b$ to $4b$.
\end{minipage}
\end{table}

\subsection{Endogenous AI use}

We have so far treated AI-driven improvements in execution ability as exogenous. Considering researchers' endogenous AI use may help discipline the properties of $\phi(b;a)$. Suppose now that each researcher chooses how much AI to use to improve their execution ability. If a researcher with intrinsic execution ability $b$ spends, say, $t$ tokens, she attains an improved ability $\tech(b,t)$ and incurs a cost $c(t)$. Assume $\tech(b,0)=b$, $\tech_t>0$, and $c$ is increasing and convex, with $c(0)=0$ and $c'(0)=0$.

Taking $Q$ as given, a researcher of type $(a,b)$ solves
\begin{equation}\label{eq:token_problem}
 \max_{m\geq e n_H,\;t}
 ~mR_L(Q)+n_H\Delta(Q)-S(n_H;a)
   -E(m;\tech(b,t))-c(t).
\end{equation}
We then obtain the following result which holds in the general case.\footnote{Let $\effE(m;b)\equiv\min_{t\geq0}
 \bigl\{E(m;\tech(b,t))+c(t)\bigr\}$ be the effective execution cost function. If it satisfies the conditions required in the baseline model, equilibrium existence and uniqueness with endogenous AI use follow under the same sufficient condition as in Proposition \ref{prop: equ existence}. This is true, for example, in the MQ case with sufficiently diminishing returns to AI use.}
\begin{proposition}\label{prop: endo AI use}
Suppose the optimization problem \eqref{eq:token_problem} has a unique solution. The optimal AI usage, denoted by $t^*(a,b;Q)$, is independent of $a$ in the routine-only and mixed regions, but %
increases with $a$ in the innovative-only region.
\end{proposition}

Since $E_{mb}<0$, when a researcher needs to make a higher execution effort $m$, her AI usage is more beneficial in reducing her execution costs. From Corollary \ref{coro:individual comp}, we know that, for a given $b$, the optimal execution effort $m$ is independent of $a$ in the routine-only and mixed regions but increasing in $a$ in the innovative-only region. The result then follows immediately.

Let $\phi(b;a)=\tilde{\phi}(b,t^*(a,b,Q^*))$ be the effective execution ability under optimal AI investment, where $Q^*$ is the equilibrium research quality under endogenous AI use. Proposition \ref{prop: endo AI use} implies that it is weakly increasing in $a$. This works against condition \eqref{phi cond} in Proposition \ref{MQ composition}. (The exception is when the innovative-only region disappears in the post-AI equilibrium, in which case $\phi(b;a)$ is independent of $a$.) Endogenous AI use therefore tends to strengthen the reweighting effect in favor of researchers with stronger idea abilities, introducing a new force that makes the overall impact of AI on research composition more favorable.

It is less clear how $t^*(a,b;Q)$ and $\phi(b;a)/b$ vary with $b$, as their responses depend on the AI technology $\tilde{\phi}$. In the MQ case, however, we can make progress under two specifications of $\tilde{\phi}$. Consider first the additive technology $\tilde\phi(b,t)=b+h(t)$, where $h(t)$ is increasing and concave with $h(0)=0$. In this case the intrinsic execution ability and AI technology are substitutes. We can show that optimal AI usage $t^*(a,b)$ is independent of $b$ in the routine-only and mixed regions, and decreasing in the innovative-only region. Therefore, $\phi(b;a)/b=1+h(t^*)/b$ must be decreasing in $b$, a force tending to strengthen the reweighting effect.

Consider then the multiplicative technology $\phi(b,t)=b\,h(t)$, where $h(t)$ is increasing and concave with $h(0)=1$. In this case the intrinsic execution ability and AI usage %
are complements. We can show that both $t^*(a,b)$ and $\phi(b;a)/b$ are increasing in $b$ when $q\le 2e$, which is a force to weaken the reweighting effect. For $q>2e$, both relationships can be non-monotone. The complementarity here does not ensure greater AI usage by researchers with higher $b$, because the quadratic cost function itself has diminishing returns to improvements in execution ability.

Finally, how does the cost of AI use affect innovative output $N_H$? Suppose the cost of using AI is \(\kappa c(t)\). If all researchers initially specialize in innovative research, a small reduction in \(\kappa\) must promotes innovation. However, a sufficiently low $\kappa$ can eliminate innovation entirely, despite the tendency of researchers with stronger idea abilities to make greater use of AI. To see this, suppose that AI can improve execution ability without bound and consider the MQ specification with \(\lim_{Q\to\infty}R(Q)=0\). For any given \(Q\), as \(\kappa\) approaches zero, researchers can profitably undertake arbitrarily many routine projects. Equilibrium aggregate quality $Q$ must therefore diverge, eventually driving $\Delta(Q)$ below $S_n(0;\bar a)$, the marginal cost of developing the first innovative idea for the most idea-rich researcher.

Therefore, the favorable distributional effect of endogenous AI use is itself self-limiting. Once the innovative-only region disappears, optimal AI use becomes independent of idea ability. Further reductions in AI costs then discourage innovation through intensified competition, without inducing idea-rich researchers to make disproportionately greater use of AI.

\subsection{Endogenous researcher entry}\label{sec: entry}

Our analysis has so far focused on the intensive margin: how AI changes the research portfolio choices of a fixed population of researchers. If becoming a researcher incurs a fixed entry cost, AI can also affect the extensive margin by changing who enters the research profession.

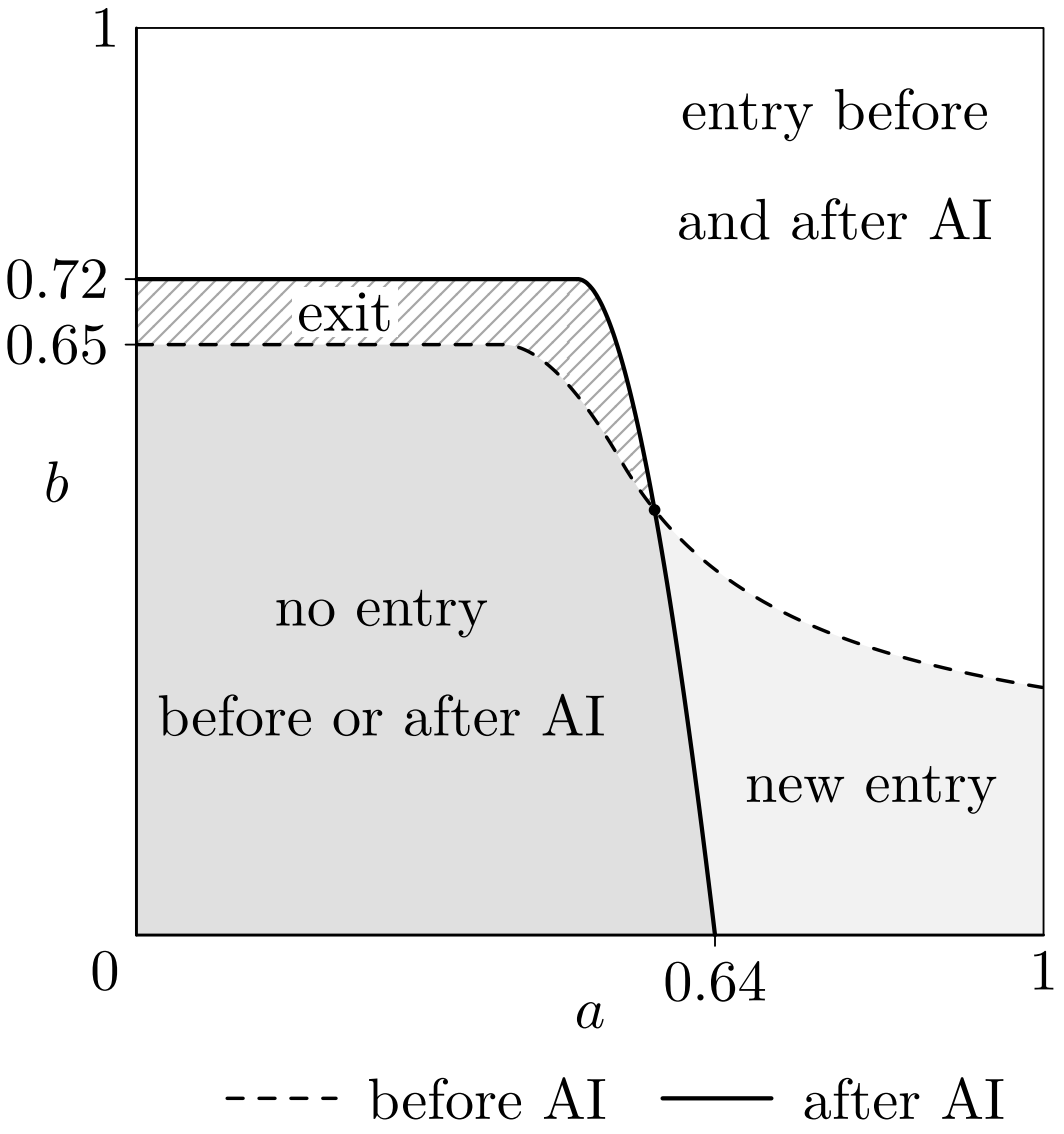
\begin{figure}[h]
\centering
\begingroup
\def\Qbefore{0.8067968070637246}
\def\Qafter{0.9719190633589416}
\def\ARbefore{0.4033984035318623}
\def\ARafter{0.4859595316794708}
\def\ACbefore{0.5341309196374410}
\def\Across{0.5712189580088591}
\def\Bcross{0.4686190245481702}
\def\Azero{0.6378194137617548}
\def\BbeforeZero{0.6509210878882208}
\def\BafterZero{0.7231333286026115}
\begin{tikzpicture}[x=6cm,y=6cm,font=\small,
  line cap=round,line join=round,>=Stealth,
  declare function={
    preM(\x)=\Qbefore^2-(2*\x-\Qbefore)^2/\x;
    preI(\x)=4*\x^2/((4*\x/\Qbefore-1)^2-\x);
    postM(\x)=(\Qafter^2-(2*\x-\Qafter)^2/\x-0.8)/0.2;
  }]
  \path[fill=black!12] (0,0) -- (0,\BbeforeZero)
    -- (\ARbefore,\BbeforeZero)
    -- plot[domain=\ARbefore:\ACbefore,samples=60] (\x,{preM(\x)})
    -- plot[domain=\ACbefore:\Across,samples=40] (\x,{preI(\x)})
    -- plot[domain=\Across:\Azero,samples=60] (\x,{max(0,postM(\x))})
    -- (\Azero,0) -- cycle;
  \path[pattern=north east lines,pattern color=black!35]
    (0,\BbeforeZero) -- (\ARbefore,\BbeforeZero)
    -- plot[domain=\ARbefore:\ACbefore,samples=60] (\x,{preM(\x)})
    -- plot[domain=\ACbefore:\Across,samples=40] (\x,{preI(\x)})
    -- plot[domain=\Across:\ARafter,samples=70] (\x,{postM(\x)})
    -- (0,\BafterZero) -- cycle;
  \path[fill=black!5] (\Across,\Bcross)
    -- plot[domain=\Across:\Azero,samples=60] (\x,{max(0,postM(\x))})
    -- (\Azero,0) -- (1,0) -- (1,{preI(1)})
    -- plot[domain=1:\Across,samples=140] (\x,{preI(\x)}) -- cycle;
  \draw[line width=0.35pt] (0,1) -- (1,1) -- (1,0);
  \draw[dashed,line width=0.65pt] (0,\BbeforeZero) -- (\ARbefore,\BbeforeZero)
    -- plot[domain=\ARbefore:\ACbefore,samples=60] (\x,{preM(\x)})
    -- plot[domain=\ACbefore:1,samples=140] (\x,{preI(\x)});
  \draw[line width=0.8pt] (0,\BafterZero) -- (\ARafter,\BafterZero)
    -- plot[domain=\ARafter:\Azero,samples=100] (\x,{max(0,postM(\x))})
    -- (\Azero,0);
  \node[align=center] at (0.27,0.30) {no entry\\[3pt]before or after AI};
  \node[align=center] at (0.77,0.85) {entry before\\[3pt]and after AI};
  \node[fill=white,inner sep=1pt] at (0.23,0.687) {exit};
  \node[align=center] at (0.81,0.16) {new entry};
  \fill (\Across,\Bcross) circle[radius=1.1pt];
  \draw[line width=0.35pt] (\Azero,0) -- (\Azero,-0.012);
  \node[anchor=north,inner sep=3pt] at (\Azero,-0.012) {\small $0.64$};
  \draw[line width=0.35pt] (-0.012,\BbeforeZero) -- (0,\BbeforeZero);
  \node[anchor=east,inner sep=3pt] at (-0.012,\BbeforeZero) {\small $0.65$};
  \draw[line width=0.35pt] (-0.012,\BafterZero) -- (0,\BafterZero);
  \node[anchor=east,inner sep=3pt] at (-0.012,\BafterZero) {\small $0.72$};
  \draw[line width=0.55pt] (0,0) -- (1,0);
  \draw[line width=0.55pt] (0,0) -- (0,1);

  \node[below] at (0.5,-0.05) {$a$};
  \node[left]  at (-0.05,0.5) {$b$};

  \node[anchor=north east,inner sep=3pt] at (0,0) {$0$};
  \node[anchor=north,inner sep=3pt] at (1,0) {$1$};
  \node[anchor=east,inner sep=3pt] at (0,1) {$1$};
  \draw[dashed,line width=0.65pt] (0.10,-0.18) -- (0.22,-0.18);
  \node[anchor=west] at (0.23,-0.18) {before AI};
  \draw[line width=0.8pt] (0.58,-0.18) -- (0.70,-0.18);
  \node[anchor=west] at (0.71,-0.18) {after AI};
\end{tikzpicture}
\endgroup
\caption{AI changes the selection of researchers when entry is costly.}
\label{fig:entry-reversal}
\vspace{5pt}
\begin{minipage}{0.95\textwidth}
\footnotesize
A Tullock-quadratic example with $q=4$, $e=2$, and entry cost $0.5$.
$(a,b)$ uniform on $[0,1]^2$, and AI raises execution ability to
$\phi(b)=0.8+0.2b$.
\end{minipage}
\end{figure}

Without AI, entry tends to favor researchers with high execution ability rather than those with high idea ability. A researcher with low idea ability can still earn a reasonable payoff from routine projects if her execution ability is sufficiently high. In contrast, a researcher with low execution ability may find it difficult to cover the entry cost even if she has excellent ideas, because innovative projects also require execution input. For instance, consider the MQ case with $q>e$, and let $\pi(a,b)$ denote the optimal research payoff before the entry cost. One can show that\footnote{The lower bound is the maximum payoff from routine projects alone, while the upper bound follows by ignoring idea costs and allocating execution input to the more rewarding project type.}
\[
\frac{bR(Q)^2}{2}\leq \pi(a,b)\leq \frac{bR(Q)^2}{2} \left(\frac{q}{e}\right)^2.
\]
Thus, for any fixed $q$, $e>0$, the payoff approaches zero as $b\to 0$, regardless of $a$. In contrast, a researcher with arbitrarily low $a$ can cover the entry cost as long as $bR(Q)^2/2$ exceeds that cost. Figure \ref{fig:entry-reversal} depicts an example with endogenous entry.

AI can help correct this selection bias by reducing the importance of execution ability. In particular, researchers with high idea ability but low original execution ability may now find it profitable to enter. Thus, AI may improve not only the productivity of existing researchers but also the composition of the research profession, bringing in talented innovators who would otherwise be excluded. Figure \ref{fig:entry-reversal} illustrates this selection effect, where AI not only selects more high-$a$ researchers into the market but also excludes more low-$a$ researchers (the latter is due to the congestion effect).

The example in Figure \ref{fig:entry-reversal} also illustrates the possibility that considering endogenous entry can reverse the impacts of AI. Table \ref{tab:entry-reversal} does the comparison between free entry and when entry cost is $0.5$. Under free entry, AI reduces both $N_H$ and $N_H/N$; while with costly entry, AI increases both of them. Notice, however, that the entry effect may be non-monotonic. Moderate improvements in AI may encourage entry by talented researchers and promote innovative research; when AI becomes sufficiently powerful, routine research may become relatively more attractive, reducing the importance of idea ability in the entry decision. The positive selection effect may therefore weaken or even disappear.

\begin{table}[h]
\centering
\begingroup
\small
\setlength{\tabcolsep}{9pt}
\renewcommand{\arraystretch}{1.12}
\begin{tabular}{lrrrr}
\toprule
 & \multicolumn{2}{c}{No entry cost: $k=0$}
 & \multicolumn{2}{c}{Entry cost: $k=0.5$}\\
\cmidrule(lr){2-3}\cmidrule(lr){4-5}
 & Before AI & After AI & Before AI & After AI\\
\midrule
Entry rate & $100.00\%$ & $100.00\%$ & $49.47\%$ & $57.78\%$\\
Average idea ability &	$0.500$ &	$0.500$ & 	$0.583$ &	$0.651$\\
Innovative output $N_H$ & $0.151$ & $0.142$ & $0.156$ & $0.195$\\
Innovative share $N_H/N$ & $33.72\%$ & $20.84\%$ & $45.97\%$ & $50.21\%$\\
\bottomrule
\end{tabular}
\endgroup

\par\smallskip
\caption{Costly entry reverses the effect of AI on innovation.}
\label{tab:entry-reversal}
\vspace{5pt}
\begin{minipage}{0.95\textwidth}
\footnotesize
A Tullock-quadratic example with $q=4$, $e=2$, and entry cost $0.5$.
$(a,b)$ uniform on $[0,1]^2$, and AI raises execution ability to
$\phi(b)=0.8+0.2b$.
\end{minipage}
\end{table}

\subsection{Endogenous evaluation noise}\label{sec: noise}
In this section, we return to the baseline model but introduce evaluation noise in the reward system. We assume that evaluation quality is affected by the volume of research output. As the number of projects increases, the burden on the evaluation system also rises (e.g., researchers may be asked to referee more papers), which can reduce the evaluation precision.\footnote{For example, arXiv reports that the recent surge in submissions has consumed a disproportionate amount of its moderators' time, substantially delaying the processing of high-quality papers.} %

With endogenous evaluation quality, we argue that multiple equilibria can arise. If AI makes research production easier but without making it equally easier for market to identify high-quality research, it may induce the market to get stuck in an equilibrium with high research output but noisy evaluation and a low share of innovative projects.

Suppose that the true quality of an innovative project remains $q>1$, but its quality perceived in research competition is $\hat q(N)\le q$, where $N$ is the total number of projects and $\hat q(\cdot)$ is a decreasing function. For convenience, we assume that $\hat q(0)=q$ and $\lim_{N\to \infty}\hat q(N)=1$. That is, the perceived quality approaches the true quality $q$ when research output is negligible and converges to $1$, the quality of routine projects, when research output is large.

Suppose that the reward functions are $R_L(Q)=r(1,Q)$ and $R_H(N,Q)=r(\hat q (N),Q)$, where $Q=\int [n_L+\hat q(N)n_H]dF$ is now the aggregate perceived research quality. We focus on the case where there exists $\bar N$ such that $ R_H-e R_L\le 0$ for $N>\bar N$. That is, when the evaluation becomes sufficiently noisy, no researchers will choose to undertake innovative projects.

The analysis of individual research portfolio choice remains largely unchanged as each researcher takes $\hat q$ (or $N$) and $Q$ as given, though the optimal choice $(n_L,n_H)$ now also depends on $\hat q$. (A difference from the baseline is that if researchers expect a sufficiently low $\hat q$, they produce routine projects only.) The market equilibrium is now defined as follows: for a given $\hat q$, define the equilibrium $Q(\hat q)$ as the solution to
\[
Q=\int [n_L(a,b;\hat q, Q)+\hat q n_H(a,b; \hat q, Q)]\, dF.
\]
The solution existence and uniqueness in this step is the same as in the baseline. Define
\begin{equation}\label{noise market Nq}
    \NN(\hat q)\equiv N_L(\hat q,Q(\hat q))+N_H(\hat q,Q(\hat q))
\end{equation}
as the total number of projects given $\hat q$. Then the market equilibrium $N$ is the fixed point of
\begin{equation}\label{noise market equ N}
    N=\NN(\hat q(N)).
\end{equation}
It is not hard to show equilibrium existence,\footnote{When $N=0$, $n_L$ and $n_H$ become the same as in the baseline, so the right-hand side of \eqref{noise market equ N} must be greater; when $N\to \infty$, no innovative projects will be produced, %
in which case $n_L=\hat m(b,Q)$, so under a mild condition the right-hand side should be finite.} but uniqueness is not guaranteed.

In the following, we examine three effects of endogenous evaluation noise: it can generate multiple equilibria; evaluation overload can eliminate innovative research altogether; and improvements in AI can expand the region in which an innovation-collapse equilibrium exists.

\smallskip

\emph{Multiple equilibria.} If $\NN'(\cdot)>0$, the right-hand side of \eqref{noise market equ N} must be decreasing given $\hat q'(N)<0$, so the equation has a unique solution. In contrast, if $\NN'(\cdot)<0$, multiple equilibria can arise. %
(In general the sign of $\NN'(\cdot)$ is unclear in our model; however, in the Tullock-quadratic case, we can show that $\NN'(\cdot)<0$ if $e>1$.) Although it is difficult to obtain a general condition for the existence of multiple equilibria, in Appendix~\ref{sec: multiple equ} we study a class of examples with a decreasing $\NN$ in which we provide a sufficient condition for multiple equilibria to arise.

Table \ref{tab: multiple equ} reports a Tullock-quadratic example with $\hat q(N)=q^{1/(1+N^2)}$. In this example, there are three equilibria, where the intermediate one is unstable so less relevant.  %
In the low-output equilibrium, the relatively small volume of research keeps evaluation sufficiently precise, so innovative projects are well rewarded, inducing researchers to devote more resources to innovation. Given innovative projects are more costly to produce, the total number of projects indeed remains low. In the high-output equilibrium, by contrast, the large volume of research makes evaluation noisy, inducing researchers to shift toward routine projects. Given routine projects are less costly to produce, this indeed sustains a relatively large number of projects.

\begin{table}[h]
\centering
\begin{tabular}{lccc}
\toprule
& Low-output & Intermediate & High-output \\
& equilibrium & equilibrium & equilibrium \\
\midrule

Total projects, $N$
    & 0.257 & 0.610 & 0.707 \\

Innovation share, $N_H/N$
    & 45.5\% & 4.6\% & 0\% \\

Perceived research quality, $Q$
   & 1.060 & 0.721 & 0.707 \\

\bottomrule
\end{tabular}

\caption{Multiple equilibria with endogenous evaluation noise}
\label{tab: multiple equ}
\begin{minipage}{0.95\textwidth}
\footnotesize
A Tullock-quadratic example with $q=9$, $e=4$, $(a,b)$ uniformly on $[0,1]^2$, and $\hat q(N)=q^{1/(1+N^2)}$.
\end{minipage}
\end{table}

\smallskip
\emph{Possibility of innovation collapse.} Let $Q_c$ solve $Q_c=\int \hat m(b,Q_c)\,dF$. It is the quality-adjusted aggregate research output in a hypothetical innovation-collapse equilibrium where no researchers undertake innovative projects so $Q_c=N_c$. This is indeed an equilibrium if
\begin{equation}\label{collapse equ cond}
    S_n(0,\bar a)\ge \hat{\Delta} (Q_c)\equiv r(\hat q(Q_c),Q_c)-e r(1,Q_c).
\end{equation}
That is, even the researchers with the highest idea ability do not want to work on innovative projects. In the baseline, this innovation-collapse equilibrium cannot arise if $S_n(0,\bar a)<r(q,Q_c)-e r(1,Q_c)$. Now with evaluation noise, the right-hand side becomes lower, so innovation collapse can arise. For example, in the MQ case, condition \eqref{collapse equ cond} simplifies to
\[
\frac{1}{\bar a} \ge [\hat q(Q_c)-e]R(Q_c),
\]
so a simple condition for an innovation-collapse equilibrium to arise is $\hat q(Q_c)<e$, where $Q_c$ solves $Q_c=\mathbb E[b] R(Q_c)$ given $\hat m(b,Q)=bR(Q)$. The high-output equilibrium in Table \ref{tab: multiple equ} is such an equilibrium.

\smallskip
\emph{AI and innovation collapse.} We finally show that AI can make the innovation-collapse equilibrium more likely to arise. %
Consider the MQ case. Notice that
\[
\hat{\Delta}'(Q_c)=\hat q'(Q_c)R(Q_c)+[\hat q(Q_c)-e]R'(Q_c),
\]
and recall our assumption $\hat q'(N)<0$. When $\hat q(Q_c)\ge e$, we have $\hat{\Delta}'(Q_c)<0$, so AI lowers $\hat\Delta(Q_c)$. On the other hand, if AI already increases $Q_c$ so much that $\hat q(Q_c)\le e$, then $\hat\Delta(Q_c)=[\hat q(Q_c)-e]R(Q_c)\le 0$, so condition \eqref{collapse equ cond} holds automatically. Therefore, in either case, AI makes condition \eqref{collapse equ cond} easier to hold. Intuitively, the larger research volume caused by AI strains the evaluation system, and the resulting decline in evaluation precision weakens the incentive to work on innovative projects.

\smallskip
Our analysis suggests that, as AI expands research output, maintaining the precision of research evaluation becomes increasingly important for sustaining innovation. This provides an additional rationale for the quota policy studied in Section~\ref{sec: policy}. By limiting the volume of research, a quota can both mitigate competition for research rewards and preserve the evaluation system’s ability to recognize innovative research. In particular, when multiple equilibria exist, a sufficiently restrictive quota may help eliminate the high-output, low-innovation equilibrium by breaking the vicious cycle between evaluation overload and the proliferation of routine research.

\section{Other Extensions and Applications}\label{sec: discussion}

\subsection{More general utility and cost structures}\label{sec: general reward and cost}

In the baseline model, the payoff is linear in research rewards and in research costs. This drives the result that, for a given $Q$, $n_H$ in the mixed region is independent of $b$ so the innovative share $n_H/n$ in that region decreases in $b$. Together with the congestion effect, this implies the individual composition effect in Proposition \ref{MQ composition}.%

More generally, we can consider two natural departures, making a researcher's routine and innovative activities interdependent. First, the marginal utility of rewards may diminish as a researcher accumulates more of them. Second, if idea search and execution are measured in time, the disutility of work may rise with total working time. To capture both, suppose a type-$(a,b)$ researcher who chooses $(n_L,n_H)$ receives payoff
\begin{equation}\label{eq: nonseparable payoff}
    \pi(n_L,n_H;a,b,Q)\equiv U\big(n_L R_L(Q)+n_H R_H(Q)\big)-C\big(S(n_H;a)+E(n_L+e n_H;b)\big).
\end{equation}
We assume that $U$ and $C$ are twice continuously differentiable, with $U(0)=0$, $U'>0$, $U''\le0$, $C(0)=0$, $C'>0$, and $C''\ge0$. The baseline corresponds to $U(w)=w$ and $C(z)=z$. In particular, the marginal cost of searching for an innovative idea is now $C'(\cdot)S_n$. When $C''>0$, this marginal cost decreases in $b$ for a given project portfolio, since $\frac{\partial}{\partial b}C'(\cdot)S_n=C''(\cdot)S_nE_b<0$. This captures the idea that, by improving execution ability, AI frees up researchers' time and makes searching for additional ideas less costly.%
\footnote{Alternatively, we could allow the idea cost to depend directly on execution ability $b$, as in $S(n_H;a,b)$. For example, execution tasks are not limited to project implementation. Searching for promising ideas also often involves activities such as reviewing the literature, conducting pilot analyses, and building prototypes, all of which AI can facilitate.}

We next examine how the interaction between AI and ideation in this manner affects our main insights. Write $m\equiv n_L+e n_H$ for total execution, $w\equiv mR_L(Q)+n_H\Delta(Q)$ for total rewards, and $z\equiv S(n_H;a)+E(m;b)$ for total effort. At a researcher's optimum, define
\begin{equation*}
    \nu\equiv\frac{C'(z)}{U'(w)}.
\end{equation*}
This is her marginal rate of substitution between effort and reward. In the baseline, $\nu=1$. For a fixed $Q$, a researcher's optimal choice under \eqref{eq: nonseparable payoff} coincides with her optimal choice in the baseline problem when the rewards $(R_L,R_H)$ are replaced by $(R_L/\nu,R_H/\nu)$. The three regions therefore continue to describe project choice, though the routine-only boundary $a_R$ is no longer vertical and in general it now also depends on $b$ via $\nu$. In the mixed region, the optimal choice satisfies
\begin{equation}\label{eq: non separable foc}
    E_m(m;b)=\frac{R_L(Q)}{\nu},\qquad S_n(n_H;a)=\frac{\Delta(Q)}{\nu}.
\end{equation}
Therefore, at a given $Q$, a marginal increase in $b$ reduces a mixed researcher's innovative output if and only if it raises $\nu$. It can be shown that $\nu$ increases in $b$ if and only if
\[
    \Omega\equiv
    U''(w)R_L(Q)^2(-E_{mb})
    + C''(z)E_m\big(E_mE_{mb}-E_{mm}E_b\big) < 0.
\]
In the baseline, $U''=C''=0$, so $\Omega=0$ and a mixed researcher's innovative output is independent of $b$. Given $E_{mb}<0$, we have the following result:%

\begin{proposition}\label{prop: non separable}
    For a given $Q$, if $C''>0$ and $E_mE_{mb}-E_{mm}E_b<0$, or if $C''=0$ and $U''<0$, a mixed researcher with higher execution ability undertakes strictly fewer innovative projects and strictly more routine projects.
\end{proposition}

Concave utility and convex effort costs together imply a negative direct effect of higher execution ability on innovative output among mixed researchers, through the two terms of $\Omega$. First, higher execution ability lowers the marginal cost of execution and induces the researcher to undertake more routine projects. The resulting increase in rewards $w$ lowers their marginal utility $U'(w)$ when $U''<0$, making the rewards from innovative projects less valuable.

Second, although higher execution ability saves time at the original level of execution, it also encourages the researcher to expand execution. In particular, the induced change in execution effort is given by
\[
    \frac{\partial E(m;b)}{\partial b}
    = E_b+m_b E_m
    = - \frac{E_mE_{mb}-E_{mm}E_b}{E_{mm}},
\]
where $m_b = -E_{mb}/E_{mm}$ follows from \eqref{eq: non separable foc}. When $E_mE_{mb}-E_{mm}E_b<0$, this derivative is positive, meaning that the additional execution takes more time than is saved through higher execution ability. With $C''>0$, this expansion in execution raises the marginal cost of idea search. When $E(m;b)=g(m)/b$, one can check that the required condition is equivalent to $g$ being log-concave. We also need $g$ to be convex to ensure that $E(m;b)$ is convex in $m$. Both conditions are satisfied, for example, by any power function $g(m)=m^k$ with $k>1$, including the quadratic specification.

An alternative, perhaps more transparent, way to interpret the condition $E_mE_{mb}-E_{mm}E_b<0$ is through an execution production function $m=f(t,b)$: when a researcher with execution ability $b$ spends $t$ units of time, she can complete $m$ units of execution tasks. Then $E(m; b)$ is the inverse of $f$ with respect to $t$, that is, $f\big(E(m;b), b\big) = m$. It is straightforward to show that $E_mE_{mb}-E_{mm}E_b=-f_{tb}/f_t^{3}$. Therefore, the required condition is equivalent to $f_{tb}\ge 0$, meaning time and execution ability are complements in completing execution tasks.

Diminishing marginal utility of rewards and increasing marginal disutility of total work are two natural extensions of our baseline model. Under these extensions, the direct effect of AI on innovative output among mixed researchers becomes negative rather than zero. This reinforces the congestion effect instead of offsetting it. At the aggregate level, AI still increases the equilibrium $Q^*$ if rewards are  multiplicative (though this result can fail for general reward functions), and in general sufficiently advanced AI still eliminates innovative research.

\subsection{Co-authorship and AI}\label{sec: coauthorship}
So far, we have not considered how AI might affect research collaboration. A formal analysis of this problem is beyond the scope of this paper. It is challenging to characterize stable matching in our setup with two-dimensional researcher heterogeneity and endogenous project choices.

We therefore focus on a more basic question of which researchers have incentives to collaborate with each other in our model. For simplicity, suppose that collaboration takes place between pairs of researchers and does not generate any exogenous synergies. Consider two researchers with abilities $(a_1,b_1)$ and $(a_2,b_2)$, respectively. Since a pair of researchers has negligible mass, we can treat $Q$ as given when examining their collaboration incentives.%

Recall that researcher $i$'s problem, when working independently, is
\[
\max_{m_i\ge e n_{H,i}}~\pi_i(m_i,n_{H,i})\equiv m_iR_L(Q)+n_{H,i}\Delta(Q)-S(n_{H,i};a_i)-E(m_i;b_i).
\]
Let $m_i^*$ denote her optimal execution effort and $\pi_i^*$ be her optimal payoff. Suppose that collaboration allows the two researchers to freely allocate idea-generation and execution tasks between them. Their joint production problem is then
\[
\max_{m_1+m_2\ge e(n_{H,1}+n_{H,2})} \pi_1(m_1,n_{H,1})+\pi_2(m_2,n_{H,2}).
\]
Let $\pi^*_{12}$ denote their maximum joint payoff. The potential benefit of collaboration arises from relaxing the individual constraints. While $m_i\ge e n_{H,i}$ for both $i=1,2$ implies $m_1+m_2\ge e(n_{H,1}+n_{H,2})$, the converse is not true. Collaboration thus allows researchers to reallocate execution tasks according to their relative strengths with the individual constraint. For example, a researcher with strong idea ability but weak execution ability can focus more on generating innovative ideas while relying on a collaborator with stronger execution ability to implement them. In particular, collaboration permits $m_i<e n_{H,i}$ for one researcher, provided the other researcher supplies sufficient execution effort to satisfy the joint constraint.

It is clear that $\pi_{12}^*\geq \pi_1^*+\pi_2^*$, as the researchers can always replicate their independent production choices. We are interested in the conditions under which collaboration generates a strict gain, i.e., $\pi_{12}^*>\pi_1^*+\pi_2^*$.

\begin{proposition}\label{prop: coauthorship}
Two researchers $1$ and $2$ have a strict incentive to collaborate if and only if $E_m(m_1^*;b_1)\ne E_m(m_2^*;b_2)$ when working independently. In particular, this requires at least one researcher to be from the innovative-only region.
\end{proposition}

To understand this result, suppose, for example, $E_m(m_1^*;b_1)> E_m(m_2^*;b_2)$. To improve the joint payoff, the team can simply retain their independent portfolio choices while reducing researcher $1$'s execution effort by a small $\varepsilon>0$ and increasing researcher $2$'s execution effort by the same amount. This reallocation leaves research rewards and idea-generation costs unchanged but strictly reduces total execution costs.

Suppose, in contrast, $E_m(m_1^*;b_1)= E_m(m_2^*;b_2)$. We need to consider two cases. First, suppose neither researcher is from the innovative-only region. Recall that when a researcher is in the routine-only or mixed region, the constraint $m_i\ge e n_H$ is slack and her optimal execution effort satisfies $E_m(m_i^*;b_i)=R_L(Q)$. Since $R_L(Q)$ is common to all researchers, their marginal execution costs must be equal. In this case, since their independent production choices already reach the unconstrained optimum, the joint production cannot do better, implying $\pi_{12}^*=\pi_1^*+\pi_2^*$. Therefore, for two researchers not in the innovative-only region, even if they have complementary abilities, they cannot gain from collaboration.

Second, suppose both researchers specialize in innovation and have $E_m(m_1^*;b_1)= E_m(m_2^*;b_2)$.\footnote{Notice that if researcher, say, $1$ is in the innovative-only region while researcher $2$ is not, their marginal execution costs cannot be equal. For researcher $1$, we have $E_m(m_1^{*};b_1)=[R_H(Q)-S_n(n_{H,1}^{*};a_1)]/e$, whereas for researcher $2$, we have $E_m(m_2^{*};b_2)=R_L(Q)$. The former must be strictly higher than the latter because $\Delta(Q)>S_n(n_{H,1}^{*};a_1)$ in the innovative-only region.} This case is less straightforward, and we deal with it in the Appendix \ref{coauthorship proof}. The intuition is that, when both researchers are innovative-only, equal marginal execution costs also imply equal marginal idea-generation costs. Consequently, their independent production choices already constitute an optimal allocation of both tasks for the team. The concavity of the joint optimization problem then ensures that no alternative allocation can improve their total payoff. Note that, unlike the first case, this is an edge case, as two researchers in the innovative-only region generally have different marginal execution costs when working independently.

When AI boosts researchers' execution abilities, fewer researchers specialize in innovative projects at least in the MQ case, as shown in Proposition \ref{MQ project choice}. According to Proposition \ref{prop: coauthorship}, this creates a force toward less collaboration and more independent research. %
However, AI may also change the gains from collaboration among other researchers. Characterizing its overall effects on research collaboration and matching patterns remains an interesting future research question.%

\subsection{Research and AI dynamics}

So far, we have treated AI technology as exogenous. In reality, however, advances in AI may themselves depend on scientific research output.\footnote{\cite{Yaoetal-24} explores a similar idea in a static model of content creation competition.} AI models have already been trained on a vast stock of existing knowledge, and further improvements may increasingly depend on the production of new knowledge, alongside advances in computing hardware and training algorithms. Since routine research largely consists of incremental extensions of existing knowledge, innovative research is particularly important for advancing AI capabilities, which further matter for future research. %
This creates a potentially interesting feedback mechanism: AI affects the production of innovative research, which in turn shapes the future development of AI.

To explore this possibility, consider a simple dynamic extension of our model. Let $A_t$ denote the stock of knowledge useful for training AI at the end of period $t$. Suppose this stock evolves according to
\begin{equation}\label{knowledge motion}
    A_t=(1-\delta)A_{t-1}+\alpha N_{H}(\tau_t),
\end{equation}
where $\delta\in(0,1)$ measures the rate at which existing knowledge becomes obsolete for AI training, $N_{H}(\tau_t)$ is the innovative output when AI capability is $\tau_t$, and $\alpha>0$ measures the contribution of innovative research to new AI-training-relevant knowledge. For simplicity, we have abstracted from the contribution of routine research to this knowledge stock.

On the other hand, AI capability evolves according to
\begin{equation}\label{AI motion}
    \tau_{t}=\tau_{t-1}+\beta A_{t-1},
\end{equation}
where $\beta>0$ measures the effectiveness of the knowledge stock in improving AI capabilities, and we assume that technological advances already incorporated into AI is permanent. At the beginning of each period $t$, researchers observe the inherited AI capability $\tau_t$ and make their project choices as in our static model, yielding $N_H(\tau_t)$ innovative research projects.

The dynamic system consists of \eqref{knowledge motion} and \eqref{AI motion}. Combining the two equations yields
$$
\tau_{t+1}-\tau_t
=(1-\delta)(\tau_t-\tau_{t-1})
+\alpha\beta N_H(\tau_t).
$$
Since $A_t\geq0$, AI capability weakly increases over time. However, its growth rate need not be monotonic as $N_H(\cdot)$ can be non-monotonic.

The system can generate two qualitatively different long-run outcomes, depending on how innovative research responds to AI improvement. First, suppose innovative research disappears for all $\tau\geq\bar\tau$ (which can arise as we show before). In this case, AI capability converges to a finite limit. Before $\tau$ reaches $\bar \tau$, $N_H>0$ so $\tau$ keeps increasing; once it reaches $\bar\tau$, innovative research ceases, and the existing stock of useful knowledge continues to support further AI improvements but gradually becomes exhausted, so AI development eventually stagnates. Therefore, the interaction between AI and research choice can endogenously impose a ceiling on AI capability. %
Second, suppose innovative research remains positive at every finite level of AI capability but approaches zero as AI improves, i.e., $N_H(\tau)>0$ for every finite $\tau$ and $N_H(\tau)\to0$ as $\tau\to\infty$. In this case, AI capability grows without bound, but its rate of improvement converges to zero. %

These observations highlight an important intertemporal implication of our analysis. AI can undermine the production of the new knowledge needed for its own development, making technological progress increasingly self-limiting. %
Moreover, innovative research generates an additional dynamic spillover through its contribution to future AI capabilities, which individual researchers do not internalize. This provides a further motivation for policies that encourage innovative research in an increasingly AI-driven research environment.

\section{Conclusion}\label{sec: conclusion}

The impact of AI on scientific research depends not only on how much more productive it makes researchers, but also on how it reshapes their incentives and the extent of research competition. This paper develops a framework to study this interaction. Researchers differ in both idea and execution ability and choose their research portfolios of routine and innovative projects. When AI disproportionately improves execution ability, it induces individual researchers to shift their portfolios toward routine research, a tendency reinforced by intensified competition. Yet its impact on aggregate innovative research is far from straightforward, as AI also facilitates the implementation of innovative ideas and redistributes research output across heterogeneous researchers. We show that  moderate advances in AI can stimulate innovative research, while sufficiently large improvements in execution ability alone often lead to an abundance of routine research with limited contributions and crowd out more valuable innovative research.

Our analysis also sheds light on which researchers are more likely to gain or lose from AI. The intensified competition caused by AI can leave researchers worse off, particularly those of intermediate idea ability. On the policy front, we show that a properly designed quota policy can reverse the adverse effect of advanced AI on innovative research, turning AI into a force that promotes innovation. Thus, the potentially adverse consequences of advanced AI are not inevitable but depend on the institutional environment. Our extensions identify additional forces through which AI can promote or discourage innovation, including changes in researchers' execution effort, AI usage, entry decisions, and the precision of research evaluation.%

Several other forces that we do not explore may also matter for how AI affects scientific research. For example, AI may change the informational content of research output as a signal of researchers' abilities. At some point, producing too many papers, especially mediocre ones, may be perceived as a signal of excessive reliance on AI and lead to a loss of professional respect. Such reputational concerns can discipline researchers' behavior. AI may also change how researchers communicate and disseminate their work. When execution becomes cheap, an idea, once shared, can be quickly developed into a finished project by others. Researchers may therefore become more reluctant to share preliminary ideas, slowing the diffusion of knowledge, reducing opportunities for collaboration, and leading to wasteful duplication of effort. Throughout the paper, we have treated AI as a technology that assists human researchers, abstracting from the possibility that autonomous AI systems become independent research suppliers and compete with human researchers. Understanding how research institutions and scientific norms should adapt to these changes is an important direction for future research.%

\clearpage
\appendix

\section{Omitted Proofs in Sections \ref{sec: equ}--\ref{sec: policy}}
\label{app:proofs}

\subsection{Proof of Lemma \ref{lemma: individual choice}}
Given $S_n(0;a)>0$ and $S_{nn}>0$, a researcher undertakes no innovative projects if and only if $\Delta(Q)\le S_n(0;a)$, i.e., if the marginal benefit of introducing an innovative project is no greater than its marginal cost at $n_H=0$. Given $S_{na}<0$, this condition is equivalent to $a\le a_R$. In this case, the researcher specializes in routine projects. The first-order condition for optimal $m=n_L$ is $R_L(Q)=E_m(m,b)$, yielding $n_L=\hat m(b,Q)$.

When $a>a_R$, the researcher begins to undertake innovative projects. Suppose first that the constraint $m\ge e n_H$ is slack. Then $(\hat m,\hat n_H)$ solves the first-order conditions and constitutes the optimal interior solution whenever $\hat m>e\hat n_H$, in which case the researcher takes on both types of projects. By the definitions of $\hat n_H$ and $a_I$, this condition holds if and only if $a<a_I$.

When $a\ge a_I$, we have $\hat m\le e\hat n_H$, so the constraint must bind at the optimum. We therefore re-solve the optimization problem subject to $m=e n_H$. Substituting this constraint into the objective function yields
\[
R_H(Q)n_H-S(n_H;a)-E(e n_H;b).
\]
This is strictly concave in $n_H$, and its first-order condition is
\eqref{eq:innovative_foc_general}. Since
\[
R_H(Q)-S_n(0;a)
>
\Delta(Q)-S_n(0;a)>0
\]
where the second inequality is from $a>a_R$, the solution to \eqref{eq:innovative_foc_general} is strictly positive. The coercivity condition also ensures that the solution is finite.\hspace*{\fill} \qedsymbol

\subsection{Proof of Proposition \ref{prop: equ existence}}

Define
\[
T(Q)\equiv\int\left[n_L(a,b;Q)+q n_H(a,b;Q)\right]dF(a,b).
\]
We first show that the integrand above, denoted by $y$, has a slope of less than $1-\varepsilon$ in $Q$. In the two specialized regions, Corollary \ref{coro:individual comp} immediately implies that $y_Q<0$. In the mixed region, although $n_L$ may move in either direction with $Q$, we can write $y=\hat m+(q-e)\hat n_H$, and then
\[
y_Q=\hat m_Q+(q-e)\hat n_{H,Q}=
\frac{R_L'(Q)}{E_{mm}(\hat m;b)}
+
(q-e)\frac{\Delta'(Q)}
{S_{nn}(\hat n_H;a)}.
\]
Given $R_L'(Q)<0$, the condition \eqref{equ cond} ensures that $y_Q<1-\varepsilon$.

Then for any $Q'>Q>0$, $y(a,b;Q')-y(a,b;Q) \leq (1-\varepsilon) (Q'-Q)$. Integration gives
\[
    [T(Q')-Q']-[T(Q)-Q] \leq -\varepsilon (Q'-Q)<0.
\]
Now consider the equation $T(Q)-Q=0$. The inequality above implies that the left-hand side must be negative for sufficiently large $Q$. On the other hand, $R_L(Q)>0$ and $E_m(0;b)=0$ ensure that aggregate project output remains bounded away from zero as $Q\to 0$, so the left-hand side must be positive for sufficiently small $Q$. Continuity therefore guarantees existence, while the strict monotonicity of $T(Q)-Q$ ensures uniqueness. \hspace*{\fill} \qedsymbol

\subsection{Proof of Proposition \ref{MQ project choice}}
Write $R_j\equiv R(Q_j)$, $\phi_0=b$, and $\phi_1=\phi(b;a)$, where $j\in\{0,1\}$ indexes the pre-AI and post-AI equilibria, respectively. Let $n_{L,j}$ and $n_{H,j}$ denote the
corresponding individual project choices, and let $\mathcal R$, $\mathcal M$, and $\mathcal I$ denote the routine-only, mixed, and innovative-only regions. By Proposition \ref{MQ Q}, $Q_1> Q_0$ and hence $R_1 < R_0$.

Recall that, at execution ability $\phi_j$ and reward $R_j$, individual project choices in the MQ case are
\[
    (n_{L,j},n_{H,j})=
    \begin{cases}
    (\phi_j R_j,0),
        & \mathcal R,\\[2pt]
    (\phi_j R_j-e\hat n_{H,j},\hat n_{H,j}),
        & \mathcal M,\\[2pt]
    (0,n_{I,j}),
        & \mathcal I,
    \end{cases}
\]
where
\[
    \hat n_{H,j}=a(q-e)R_j-1,
    \qquad
    n_{I,j}=\frac{qR_j-1/a}{1/a+e^2/\phi_j}.
\]

\medskip
\noindent
\emph{1. Individual project choices.}
The two boundaries are given by
\[
a_{R,j}=\frac{1}{(q-e)R_j},
\qquad
a_{I,j}=\frac{1/R_j+\phi_j/e}{q-e}.
\]
Since $R_1 < R_0$ and $\phi_1 > \phi_0$, both boundaries shift to the right under AI. Thus the routine-only region expands and the innovative-only region contracts.

For a researcher who remains routine-only,
\[
    \frac{n_{L,1}}{n_{L,0}}
    =\frac{\phi(b;a)R_1}{bR_0}
    =e^{\dphi-\dR},
\]
which is larger than $1$ if $\dphi>\dR$.

For a researcher who remains mixed,
\[
    n_{H,1}-n_{H,0}=a(q-e)(R_1-R_0)<0,
    \quad
    n_{L,1}-n_{L,0} =bR_0\bigl(e^{\dphi-\dR}-1\bigr)-e(n_{H,1}-n_{H,0}).
\]
Hence, she undertakes more routine projects if $\delta_{\phi}>\delta_R$. Moreover,
\[
n_1-n_0
=bR_0\bigl(e^{\dphi-\dR}-1\bigr)
+(1-e)(n_{H,1}-n_{H,0})>0,
\]
if, in addition, $e>1$.

For a researcher who remains innovative-only,
\[
\begin{aligned}
\left(\frac1a+\frac{e^2}{b}\right)(n_{I,1}-n_{I,0})
&=q(R_1-R_0)
+e^2 n_{I,1}\left(\frac1b-\frac1{\phi(b;a)}\right)\\
&\ge R_1\left[e\bigl(e^{\dphi}-1\bigr)
-q\bigl(e^{\dR}-1\bigr)\right],
\end{aligned}
\]
where the inequality uses $e n_{I,1}\ge\phi(b;a)R_1=\hat m_1$.
Since $0<e/q<1$, convexity of the exponential function implies
\[
e^{(e/q)\dphi}
\le 1+\frac{e}{q}\bigl(e^{\dphi}-1\bigr).
\]
Therefore, if $(e/q)\dphi>\dR$, the preceding lower bound is strictly positive, establishing part 1(c).

\medskip
\noindent
\emph{2. Aggregate project output $N_L$ and $N$.}
We first provide an upper bound on the equilibrium reward change with respect to AI:
\begin{lemma}
\begin{equation}\label{eq: epsilonRbound}
    \begin{aligned}
        \dR\le\frac{\bar\eta_R}{1+\bar\eta_R}\dpmax.
    \end{aligned}
\end{equation}
\end{lemma}
\begin{proof}
For a given level of reward $R$, let $y(a,\phi,R)\equiv n_L+qn_H$ denote the output quality for a type $(a,\phi)$ researcher. The individual choices imply
\[
\frac{y(a,\phi,R)}{\phi R}=
\begin{cases}
1,&\mathcal R,\\[4pt]
1+(q-e)\dfrac{a(q-e)-1/R}{\phi},&\mathcal M,\\[9pt]
q\dfrac{aq-1/R}{\phi+ae^2},&\mathcal I.
\end{cases}
\]
This ratio is weakly decreasing in $\phi$ and weakly increasing
in $R$ within each region. Since it is continuous at both
regional boundaries, these properties hold globally. Hence,
writing $y_j$ for individual quality output in equilibrium $j$, we have
\[
\frac{y_1}{\phi(b;a)R_1}\le\frac{y_0}{bR_0}
\implies
y_1\le e^{\dphi-\dR}y_0,
\]
where the first inequality follows from $\phi \geq b$ and $R_1=R(Q_1) \leq R(Q_0) =R_0$. Integration over researcher types yields
\[
Q_1\le e^{\dpmax-\dR}Q_0.
\]
Therefore,
\[
\dR =\int_{Q_0}^{Q_1}\eta_R(Q)\,\frac{dQ}{Q}
\le\bar\eta_R\log\frac{Q_1}{Q_0}
\le\bar\eta_R(\dpmax-\dR),
\]
which proves~\eqref{eq: epsilonRbound}.
\end{proof}

Condition \eqref{eq:MQ-balanced-AI} then implies $\dphi(a,b)\ge\dpmin>\dR$ for every type. Thus $n_{L,1} \geq n_{L,0}$ for all researchers remaining in the same region. To allow for changes across project-choice regions, observe that routine output has the global expression
\[
    n_{L,j}
    =\left[\phi_jR_j
    -e\bigl(a(q-e)R_j-1\bigr)_+\right]_+.
\]
The first term inside the outer brackets increases since $\delta_\phi > \delta_R$, whereas the subtracted term weakly decreases. Hence $n_{L,1}\ge n_{L,0}$ for every researcher, then $N_{L,1}\ge N_{L,0}$.

Finally, using $Q_j=qN_j-(q-1)N_{L,j}$, $Q_1 \geq Q_0$, $N_{L,1}\ge N_{L,0}$ and $q>1$, we have $N_1\geq N_0$.

\medskip
\noindent
\emph{3. Aggregate innovative output $N_H$.}
We first establish bounds on equilibrium aggregate quality. In the MQ case, individual optimal choices imply that
\[
    \phi(b;a)R(Q_1)
   \leq n_{L,1}+qn_{H,1}
    \leq \frac{q^2}{e^2}\phi(b;a)R(Q_1).
\]
Indeed, in the routine-only and mixed regions,
$n_{L,1}+en_{H,1} = \phi(b;a)R(Q_1)$, so both inequalities follow from $q>e$.
In the innovative-only region,
\[
    \phi(b;a)R(Q_1)
    \leq en_{H,1}
    \leq qn_{H,1} =q
    \frac{qR(Q_1)-1/a}{1/a+e^2/\phi(b;a)}
    \leq \frac{q^2}{e^2}\phi(b;a)R(Q_1).
\]
Integrating across researchers yields
\begin{equation}\label{eq:aggregate_quality_bounds}
    \int \phi(b;a)\,dF
    \leq \frac{Q_1}{R(Q_1)}
    \leq \frac{q^2}{e^2}\int \phi(b;a)\,dF.
\end{equation}

\emph{Part 3(a).}
Suppose that $\lim_{Q\to 0}\Delta(Q)>1/\underline a$. Choose $Q_L>0$ sufficiently small such that $1/\Delta(Q_L)<\underline a$. Define
\[
    \hat\phi_L\equiv
    \min\left\{
        \frac{e^2Q_L}{q^2R(Q_L)},
        \ e(q-e)\left(\underline a-\frac{1}{\Delta(Q_L)}\right)
    \right\}>0.
\]
If $\phi(b;a)<\hat\phi_L$ for all $(a,b)$, then
\eqref{eq:aggregate_quality_bounds} implies that
\[
    \frac{Q_1}{R(Q_1)}
    <\frac{q^2}{e^2}\hat\phi_L
    \leq\frac{Q_L}{R(Q_L)},
\]
so $Q_1<Q_L$. Consequently, for every researcher,
\[
    a_I(\phi(b;a),Q_1)
    =\frac{1}{\Delta(Q_1)}+\frac{\phi(b;a)}{e(q-e)}
    <\frac{1}{\Delta(Q_L)}+\frac{\hat\phi_L}{e(q-e)}
    \leq\underline a.
\]
Moreover, by part 1, $a_I(b,Q_0)<a_I(\phi(b;a),Q_1)<\underline a$. Hence, all researchers specialize in innovative research both before and after AI. It follows that
\[
    N_{H,1}=\frac{Q_1}{q}>\frac{Q_0}{q}=N_{H,0}.
\]

\medskip
\noindent
\emph{Part 3(b).}
Suppose that $\lim_{Q\to\infty}\Delta(Q)<1/\bar a$. Choose $Q_H>0$ sufficiently large such that $1/\Delta(Q_H)>\bar a$. Define
\[
    \hat\phi_H\equiv\frac{Q_H}{R(Q_H)}>0.
\]
If $\phi(b;a)>\hat\phi_H$ for all $(a,b)$, then
\eqref{eq:aggregate_quality_bounds} implies that
\[
    \frac{Q_1}{R(Q_1)}
    >\hat\phi_H
    =\frac{Q_H}{R(Q_H)},
\]
so $Q_1>Q_H$. Consequently,
\[
    a_R(Q_1)=\frac{1}{\Delta(Q_1)}
    >\frac{1}{\Delta(Q_H)}>\bar a.
\]
Hence, all researchers specialize in routine research
after AI, thus $N_{H,1}=0$.
\hfill$\square$

\subsection{Proof of Proposition \ref{MQ composition}}

For any execution ability $b$ and aggregate quality $Q$, define
\[
h(a,b,Q)\equiv \frac{n_H(a,b;Q)}{bR(Q)},
\qquad
\ell(a,b,Q)\equiv \frac{n_L(a,b;Q)}{bR(Q)}.
\]
Note that in the MQ case, the denominators $bR(Q)$ is the number of routine projects a researcher would undertake if restricted to routine research, and thus provides a natural benchmark for her production capacity. $h$ and $l$ are just normalized $n_H$ and $n_L$, so $s=h/(h+l)$.

By the choice formulas in the MQ case,
\begin{equation*}
 h(a,b,Q)=
 \begin{cases}
 0,
  & \mathcal{R}: a(q-e)\le 1/R(Q),\\[3pt]
 \dfrac{a(q-e)-1/R(Q)}{b},
  &\mathcal{M}: 1/R(Q)<a(q-e)<1/R(Q)+b/e,\\[8pt]
 \dfrac{aq-1/R(Q)}{b+ae^2},
  & \mathcal{I}: a(q-e)\ge 1/R(Q)+b/e,
 \end{cases}
\end{equation*}
with $\ell=1$ in the routine-only region, $\ell=1-e h$ in the mixed region, and $\ell=0$ in the innovative-only region. Hence $\ell = (1-e h)_+$.

Since $1/R(Q)$ increases in $Q$, the formula in the mixed region shows that $h$ increases in $a$ and decreases in $b$ and $Q$. Similarly, in the innovative-only region,
\[
 \frac{\partial h}{\partial a}
 =\frac{qb+e^2/R(Q)}{(b+ae^2)^2}>0,
\]
and $h$ decreases in $b$ and $Q$. Since $h$ is continuous at both regional boundaries, these monotonicity properties hold globally. Then $\ell$ is weakly decreasing in $a$ and weakly increasing in $b$ and $Q$.

Let $Q_0$ and $Q_1$ denote equilibrium aggregate quality before and after AI, respectively. By Proposition \ref{MQ Q}, $Q_1\ge Q_0$.

\medskip
\noindent
\emph{Part 1.}
The individual innovative-project share can be written as
\[
    s(a,b;Q)
    =\frac{h(a,b,Q)}{h(a,b,Q)+\ell(a,b,Q)}
    =\frac{h(a,b,Q)}{h(a,b,Q)+(1-e h(a,b,Q))_+}.
\]
The right-hand side is weakly increasing in $h$ in any region. Since $\phi(b;a)\ge b$ and $Q_1\ge Q_0$, the monotonicity of $h$ in $b$ and $Q$ gives
\[
h(a,\phi(b;a),Q_1)\le h(a,b,Q_0).
\]
Thus every researcher's innovative-project share weakly decreases.

\medskip
\noindent
\emph{Part 2.}
Suppose that baseline abilities are independent. Let $j=0,1$ index the pre- and post-AI equilibria, and write $b_0=b$ and
$b_1=\phi(b;a)$. Define the joint size-biased distribution
of original researcher types by
\[
    d\tilde{F}_j(a,b)
    =\frac{b_j}{\int b_j\,dF}\,dF(a,b).
\]
Using $n_{H,j}=b_jR(Q_j)h(a,b_j,Q_j)$ and
$n_{L,j}=b_jR(Q_j)\ell(a,b_j,Q_j)$, we obtain
\begin{equation}\label{appeq: size biased share}
    \frac{N_{H,j}}{N_j}
    =
    \frac{\int b_j h(a,b_j,Q_j) dF}{\int b_j \left[ h(a,b_j,Q_j) +\ell(a,b_j,Q_j)\right]dF}
    =
    \frac{\int h(a,b_j,Q_j)\,d\tilde{F}_j}
    {\int [h(a,b_j,Q_j)+\ell(a,b_j,Q_j)]\,d\tilde{F}_j}.
\end{equation}
Thus, it suffices to show that the size-biased average of $h$ weakly decreases and that of $\ell$ weakly increases after AI.

Write $K(a) \equiv \int \phi(b;a) dF_b(b)$ for the average post-AI execution ability conditional on $a$. Using the definition of $\tilde{F}_j$, $G_0$ and $G_1$, we obtain
\begin{align*}
\int h(a,b_1,Q_1)\,d\tilde{F}_1
&=
\frac{
    \displaystyle\iint
    \phi(b;a)h(a,\phi(b;a),Q_1)\,dF_b(b)\,dF_a(a)
}{
    \displaystyle\int K(a)\,dF_a(a)
}
\\
&=
\frac{
    \displaystyle\int K(a)
    \left[\int h(a,z,Q_1)\,dG_1(z\mid a)\right]\,dF_a(a)
}{
    \displaystyle\int K(a)\,dF_a(a)
}
\\
&\leq
\frac{
    \displaystyle\int K(a)
    \left[\int h(a,z,Q_0)\,dG_0(z)\right]\,dF_a(a)
}{
    \displaystyle\int K(a)\,dF_a(a)
}
\\
&\leq
\iint h(a,z,Q_0)\,dG_0(z)\,dF_a(a)
\\
&=
\int h(a,b_0,Q_0)\,d\tilde{F}_0.
\end{align*}
The first equality follows from the definition of $\tilde{F}_1$ and the independence of baseline abilities, and the second from the definition of $G_1$. The first inequality follows from condition \eqref{G cond} and the fact that $h$ is weakly decreasing in execution ability and in $Q$. The second inequality follows from condition \eqref{phi cond}. Since $K(a)$ is weakly decreasing in $a$ while $\int h(a,z,Q_0)\,dG_0(z)$ is weakly increasing in $a$, their covariance under $F_a$ is nonpositive.

Since $\ell=(1-e h)_+$, $\ell$ has the opposite monotonicity
properties. The same argument, with both inequalities reversed, gives
\[
\int \ell(a,b_1,Q_1)\,d\tilde{F}_1
\geq
\int \ell(a,b_0,Q_0)\,d\tilde{F}_0.
\]

Substituting these two inequalities into \eqref{appeq: size biased share} yields $N_{H,1}/N_1 \leq N_{H,0}/N_0$. Average project quality also weakly decreases, since $q>1$ and
\[
\frac{Q_j}{N_j}
=
1+(q-1)\frac{N_{H,j}}{N_j}.
\]
\hfill\qedsymbol

\subsection{Proof of Corollary \ref{coro: composition}}

Under either condition, \eqref{phi cond} holds immediately. Now we verify \eqref{G cond}. Consider the first condition that $\phi(b;a)/b$ is weakly increasing. By the definition of $G_0$,
\[
    dG_0(b)
    =
    \frac{b\,dF_b(b)}{\int b'\,dF_b(b')}.
\]
Substituting this identity into the definition of $G_1$ and canceling
the common denominator yield
\[
    G_1(z\mid a)
    =
    \frac{\int_{\phi(b;a)\leq z}
                 \frac{\phi}{b}\,dG_0(b)}
         {\int \frac{\phi}{b}\,dG_0(b)}
    \leq
    \frac{\int_{b\le z}                 \frac{\phi}{b}\,dG_0(b)}
         {\int \frac{\phi}{b}\,dG_0(b)}
    \leq G_0(z).
\]
The first inequality follows from $\phi(b;a)\geq b$, and the second
follows because $G_0(z)=\int_{b\le z}dG_0(b)$ and $\phi/b$ weakly increases in $b$.

Under the second condition, $\phi(b;a)\ge\bar b$ for every $(a,b)$.
Hence $G_1(z\mid a)=0$ for $z<\bar b$, whereas $G_0(z)=1$
for $z\ge\bar b$. Thus $G_1(z\mid a)\le G_0(z)$ for every $z$.
\hspace*{\fill} \qedsymbol

\subsection{Proof of Proposition \ref{prop:MQ-welfare-general}}

As in the proof of Proposition 3, write $R_j=R(Q_j)$, $\phi_0=b$, and $\phi_1=\phi(b;a)$, where $j=0,1$ indexes the pre-AI and post-AI equilibria, respectively. Let $\lambda= \sqrt{\phi_1/\phi_0}= e^{\dphi(a,b)/2}$.
Denote the optimal choices and payoff in equilibrium $j$ by $(m_j,n_{H,j})$ and $\pi_j$, and write $y_j=n_{L,j}+qn_{H,j}=m_j+(q-e)n_{H,j}$.
In the MQ case, by \eqref{quadratic cost} and \eqref{baseline: pi}, a researcher's optimized payoff is
\begin{equation}
    \pi_j(a,\phi_j)
    =R_j y_j - \frac{m_j^2}{2\phi_j}
    - \frac{n_{H,j}+n_{H,j}^2/2}{a}
    = \frac{m_j^2}{2\phi_j} + \frac{n_{H,j}^2}{2a},
    \label{MQ: pi}
\end{equation}
where the second equality follows by adding the complementary slackness conditions for routine and innovative projects,
\[
    n_{L,j}R_j
    = n_{L,j}\frac{m_j}{\phi_j},
    \qquad
    n_{H,j}qR_j
    = n_{H,j}\left(\frac{e m_j}{\phi_j}+\frac{1+n_{H,j}}{a}\right).
\]

With AI, the researcher can choose $(\lambda m_0,n_{H,0})$, preserving both execution and idea-search costs. Since $m_0\geq e n_{H,0}$ implies $m_0\geq(e/q)y_0$, this plan produces quality
\[
    \lambda m_0+(q-e)n_{H,0} = y_0+(\lambda-1)m_0
    \geq \left[1+\frac{e}{q}(\lambda-1)\right]y_0
    =e^{\Gamma(\dphi(a,b))}y_0.
\]
Thus $\pi_1\geq\pi_0$ whenever
\[
    R_1 e^{\Gamma(\dphi(a,b))}y_0 \geq R_0 y_0
    \iff
    \dR\leq\Gamma(\dphi(a,b)).
\]
Conversely, before AI the researcher can choose $(m_1/\lambda,n_{H,1}/\lambda)$, preserving execution costs and weakly lowering idea-search costs. This plan yields reward $R_0y_1/\lambda$, so $\pi_0\geq\pi_1$ whenever $\dR\geq\dphi(a,b)/2$. Since $\Gamma$ is increasing with $\Gamma(0)=0$, by continuity, these comparisons prove part 1 and parts 2(a) and 2(c).

\emph{Part 2(b).} Fix $b>0$ and suppose $\Gamma(\dphi(b))<\dR<\dphi(b)/2$. The proof takes three steps. First, we show that researchers with sufficiently low or high $a$ gain from AI. Second, we identify a pre-AI type $(\tilde a,b)$ who loses. Last, we show that the payoff gap $\pi_1-\pi_0$ first decreases and then increases with $a$, so the types who lose must lie in an intermediate interval containing $\tilde a$.

Step 1. Note that $\dR<\dphi(b)/2$ implies $\phi_1R_1^2>\phi_0R_0^2$. For sufficiently low $a$, the researcher is routine-only in both equilibria and $\pi_j=\phi_jR_j^2/2$ by \eqref{MQ: pi}. Hence $\pi_1>\pi_0$. For sufficiently high $a$, she is innovative-only in both equilibria. The MQ formula for $n_I$ then gives $\pi_j\to \phi_j(qR_j)^2/(2e^2)$ as $a\to\infty$. Hence $\pi_1>\pi_0$ for sufficiently large $a$.

Step 2. Set $\tilde R=R_0 e^{-\Gamma(\dphi(b))}$ and define
\[
    \tilde n_H=\frac{\lambda \phi_0\tilde R}{e},
    \qquad
    \tilde a=\frac{1+\tilde n_H}{(q-e)\tilde R}.
\]
Consider a researcher with pre-AI type $(\tilde a,b)$. In the pre-AI equilibrium, the researcher is innovative-only because
\[
    \tilde a-a_I(b,Q_0)
    =
    \frac{1}{q-e}
    \left(
        \frac{1}{\tilde R}-\frac{1}{R_0}
        +\frac{(\lambda-1)\phi_0}{e}
    \right)>0,
\]
where the inequality follows from $\tilde R<R_0$ and $\lambda>1$.
Her innovative output is $\tilde n_H$, as it satisfies the first-order condition:
\[
    S_n(\tilde n_H;\tilde a)
    +\frac{e^2\tilde n_H}{\phi_0}
    =(q-e+e \lambda)\tilde R=qR_0.
\]
Thus $(m_0,n_{H,0}) = (e\tilde n_H, \tilde n_H $).

After AI, she is not innovative-only and
\[
    m_1 = \phi_1R_1, \qquad
    n_{H,1} = [\tilde a(q-e)R_1-1]_+.
\]
To verify that this is optimal, it suffices to check that $e n_{H,1} \leq m_1$. Since $R_1<\tilde R$, we have
\[
    [\tilde a(q-e)R_1-1]_+
    =
    \left[(1+\tilde n_H)\frac{R_1}{\tilde R}-1\right]_+
    <
    \tilde n_H\frac{R_1}{\tilde R}
    =
    \frac{\lambda bR_1}{e}
    \leq
    \frac{\phi_1R_1}{e},
\]
In particular, we have $n_{H,1}<\tilde n_H$.

Evaluating \eqref{MQ: pi} at $a=\tilde a$ and using
$m_0=\lambda b\tilde R$, $m_1=\phi_1R_1$, and $\phi_1=\lambda^2\phi_0$, we obtain
\[
    \pi_1-\pi_0
    =
    \frac{\phi_1}{2}(R_1^2-\tilde R^2)
    +\frac{n_{H,1}^2-\tilde n_H^2}{2\tilde a}<0.
\]

Step 3. By the envelope theorem,
\[
    \frac{\partial(\pi_1-\pi_0)}{\partial a}
    =\frac{(n_{H,1}-n_{H,0})(2+n_{H,1}+n_{H,0})}{2a^2}.
\]
It suffices to show that there is a threshold $\hat a$ such that $n_{H,1}\leq n_{H,0}$ for $a\leq\hat a$ and $n_{H,1}>n_{H,0}$ for $a>\hat a$.

If the researcher is routine-only or mixed before AI, then
$n_{H,0}=[a(q-e)R_0-1]_+$. By Proposition \ref{MQ project choice}, she remains routine-only or mixed, with $n_{H,1}=[a(q-e)R_1-1]_+\leq n_{H,0}$ since $R_1\leq R_0$. If the researcher is innovative-only before AI, then
\[
    n_{H,0} = \frac{qR_0-1/a}{1/a+e^2/\phi_0}.
\]
The MQ equilibrium formula implies that the post-AI innovative output is given by
\[
    n_{H,1}
    =
    \left[
        \min\left\{
            a(q-e)R_1-1,\,
            \frac{aqR_1-1}{1+ae^2/\phi_1}
        \right\}
    \right]_+.
\]
One can check that $n_{H,1} \geq n_{H,0}$ if and only if
\[
    n_{H,0}\geq
    \max\left\{
        \frac{qR_0-(q-e)R_1}{e^2/\phi_0},\,
        \frac{q(R_0-R_1)}{e^2(1/\phi_0-1/\phi_1)}
    \right\}.
\]
The cutoff on right-hand side is independent of $a$, while $n_{H,0}$ is continuous and strictly increasing in the pre-AI innovative-only region.
By Step 2, $n_{H,1}<n_{H,0}$ at $a=\tilde a$. For sufficiently
large $a$, Step 1 implies $n_{H,1}>n_{H,0}$. Hence $n_{H,0}$ reaches
the cutoff at a unique $\hat a$, and $n_{H,1}>n_{H,0}$ for
$a>\hat a$.

The payoff gap $\pi_1-\pi_0$ therefore decreases up to $\hat a$ and increases thereafter. Together with the gains at both
tails and the loss at $\tilde a$, this implies that the types
who lose are exactly those whose idea ability lies in an
intermediate interval, intersected with the type support.
\hspace*{\fill}\qedsymbol

\subsection{Proof of Corollary \ref{coro: marginal}}

Let $y\equiv n_L+qn_H$, and recall the elasticities $\varepsilon_{\phi}(a,b)$ and $\varepsilon_R$ defined in \eqref{epsilon_phi} and \eqref{epsilon_R}, respectively. By the envelope theorem,
\[
    \frac{d\pi}{d\log\tau}
    = y\,\frac{dR}{d\log\tau}+\frac{m^2}{2\phi^2}\,\frac{ d\phi}{d\log\tau}
    = Ry\bigl[\chi(a,b)\varepsilon_\phi(a,b)-\varepsilon_R\bigr],
    \qquad
    \chi(a,b)=\frac{m^2/(2\phi)}{Ry},
\]
More explicitly, using the MQ choice formulas,  $m=\phi R(Q)$ in the mixed region and $m=e n_H$ in the innovative-only region, we derive
\[
    \chi(a,b)=
    \begin{cases}
        1/2, & \mathcal R ,\\[3pt]
        \dfrac{m}{2[m+(q-e)n_H]},
            & \mathcal M,\\[8pt]
        \dfrac{e^2n_H}{2q\phi R},
            & \mathcal I.
    \end{cases}
\]
A useful observation is
\begin{equation}%
\frac{e}{2q}\leq\chi(a,b)\leq\frac12,
\end{equation}
with the lower bound attained at the mixed/innovative-only boundary where $m=e n_H=\phi R(Q)$. In the mixed region, the lower bound follows from $m\geq e n_H$. In the innovative-only region, optimality requires $\phi R(Q)\le e n_H$, while the first-order condition implies
\[
qR(Q)=\frac{1+n_H}{a}+\frac{e^2n_H}{\phi}
>\frac{e^2 n_H}{\phi}.
\]
These two inequalities give the lower bound and the upper bound in that region. The envelope formula therefore gives the inequalities in parts 1, 2(a), and 2(c) of Proposition \ref{prop:MQ-welfare-general}, with $\dphi$, $\dR$, and $\Gamma(\dphi)$ replaced by $\varepsilon_\phi$, $\varepsilon_R$, and $(e/2q)\varepsilon_\phi$, respectively..

For the counterpart of 2(b) in Proposition \ref{prop:MQ-welfare-general}, note that $\varepsilon_\phi(b)$ is common across researchers with the same $b$ if $\phi(b;a,\tau)=\phi(b;\tau)$. Now we fix $b$, as $a$ rises, $\chi(a,b)$ is constant $1/2$ in the routine-only region, decreases with $a$ throughout the mixed region (because $m$ is independent of $a$ while $n_H$ increases in $a$), and then increases with $a$ throughout the innovative-only region (because $n_H$ increases in $a$), eventually converging to $1/2$ as $a\to\infty$ by the MQ formula for $n_I$. Hence, the researchers at the mixed and innovative-only boundary are most likely to be harmed by AI. Under the condition in 2(b) of Proposition \ref{prop:MQ-welfare-general}, researchers near the mixed and innovative-only boundary indeed suffer and those with sufficiently low or high idea abilities benefit.
\hspace*{\fill}\qedsymbol

\subsection{Proof of Proposition \ref{prop.quota}}

We first show that the competition equilibrium exists and is unique under any quota. For any fixed $\bar n>0$, when the quota binds, substituting $n_L=\bar n-n_H$ into the individual project choice problem gives
\begin{equation}\label{eq:quota-binding-choice}
    n_H=
    \min\left\{\bar n,\,
        \max\left\{0,\,
        \frac{(q-1)R(Q)-1/a-(e-1)\bar n/\phi(b;a,\tau)}
             {1/a+(e-1)^2/\phi(b;a,\tau)}
        \right\}\right\}.
\end{equation}
Hence, given $q>1$, individual quality output $n_L+qn_H=\bar{n}+(q-1)n_H$ is weakly decreasing in $Q$ and bounded above by $q\bar{n}$. The same properties hold for unconstrained researchers, as we know from the proof of Proposition \ref{prop: equ existence}. It follows that aggregate quality supply $\int (n_L+qn_H)dF$ is weakly decreasing in $Q$. The same argument as in the proof of Proposition \ref{prop: equ existence} then establishes the existence and uniqueness of equilibrium under quota regulation.

\smallskip
\noindent\emph{Existence and positive innovation.}
We first construct a quota that induces positive innovation. Choose $\tilde{a}<\bar a$ such that $\tilde{a}(q-1)\lim_{Q\to 0}R(Q)>1$, choose $\psi>0$ such that $p=\Pr(a>\tilde{a},\phi\ge \psi)>0$, and choose a quota $\tilde{n}>0$ sufficiently small that
\begin{equation}\label{appeq: quotaexist}
    R(q\tilde{n})>\frac{e\tilde{n}}{\psi},\qquad
    (q-1)R(q\tilde{n})>\frac{1+\tilde{n}}{\tilde{a}}+\frac{e(e-1)\tilde{n}}{\psi}.
\end{equation}
By concavity of the payoff, the researcher optimally chooses $(0,\tilde{n})$ if and only if
\[
    \frac{\partial\pi}{\partial n_H}\geq 0,
    \qquad
    \frac{\partial\pi}{\partial n_H}
    \geq\frac{\partial\pi}{\partial n_L},
\]
evaluated at $(0,\tilde{n})$. Since $Q\leq q\tilde{n}$, the two inequalities in~\eqref{appeq: quotaexist} imply that, for every researcher with $a>\tilde{a}$ and $\phi\geq \psi$,
\[
    \frac{\partial\pi}{\partial n_H}
    =qR(Q)-\frac{1+\tilde{n}}{a}-\frac{e^2\tilde{n}}{\phi}
    >R(Q)-\frac{e\tilde{n}}{\phi}
    =\frac{\partial\pi}{\partial n_L}>0.
\]
Hence these researchers choose $(0,\tilde{n})$, which implies $N_H(\tilde{n},\tau)\geq p\tilde{n}>0$.

Fix any $\tau \geq 0$, let $n_{\max}$ be the maximum number of individual projects without quota. It suffices to maximize $N_H(\bar n,\tau)$ over $[0,n_{\max}]$. Continuity of individual choices and uniqueness of equilibrium imply continuity of $N_H(\bar n,\tau)$ in $\bar n$. Hence an optimal quota exists and $N_H^*(\tau)\geq N_H(\tilde{n},\tau)>0$.

\smallskip
\noindent\emph{Part 1.} Suppose
\begin{equation}\label{bar n cond}
    \sup_{a,b}\phi(b;a,\tau)\ge e\bar a(q-e).
\end{equation}
If $N_H(\infty,\tau)=0$, the above quota $\tilde{n}$ already gives a strict gain. Now consider $N_H(\infty,\tau)>0$. Let $n_{\max}$ and $n_{H,\max}$ denote the suprema of unregulated $n$ and $n_H$ across all researchers. The individual optimality and $e\ge 1$ give $\phi R(Q) \leq m\leq en$ and $(1+n_H)/a=qR(Q)-em/\phi\leq R(Q)(q-e)$ whenever $n_H>0$. Hence
\[
    n_{H,\max}\le\bar a(q-e)R(Q)-1
    <\frac{R(Q)}{e}\sup_{a,b}\phi(b;a,\tau)\le n_{\max},
\]
where the strictly inequality used \eqref{bar n cond}. We can therefore choose a finite quota $\bar n$ such that
\begin{equation}\label{eq.quota}
    n_{H,\max}<\bar n<n_{\max}.
\end{equation}

We show that such a quota strictly increases aggregate innovation. First, hold $Q$ fixed at its unregulated equilibrium level and consider the direct effect of imposing the quota $\bar n$. Researchers initially producing no more than $\bar n$ projects, including all innovative-only researchers, leave their choices unchanged. For a mixed researcher facing a binding quota, \eqref{eq:quota-binding-choice} and $e\ge 1$ give
\[
    \frac{\partial n_H}{\partial\bar n}
    =-\frac{e-1}{\phi/a+(e-1)^2}\leq 0,
    \qquad
    \frac{\partial m}{\partial\bar n}
    =\frac{\phi/a}{\phi/a+(e-1)^2}>0.
\]
The first condition implies that mixed researchers weakly increase their innovative output under the quota, so aggregate innovation weakly increases. By the same logic, the second condition implies that aggregate execution effort strictly falls.

Second, consider the equilibrium adjustment in $Q$. If $Q$ falls, every researcher initially undertaking innovative projects strictly increases her innovative output due to smaller congestion.
If $Q$ weakly rises, individual execution effort weakly reduces. To see this, when the quota is slack, $m$ decreases in $Q$ by Corollary~\ref{coro:individual comp}. When the quota binds, $m$ is fixed at $\bar n$ and $e\bar n$ for routine-only and innovative-only researchers, while for mixed researchers, $m=\bar n+(e-1)n_H$ is weakly decreasing in $Q$ by \eqref{eq:quota-binding-choice}. Combined with the direct effect, aggregate execution effort is therefore strictly lower than in the unregulated equilibrium. Recalling that
\[
    Q=\int m\,dF+(q-e)N_H,
\]
we conclude that $N_H$ strictly increases in this case as well.

\smallskip
\noindent\emph{Part 2.}
Fix $\tau_2>\tau_1$ with
\begin{equation}\label{bar n cond 2}
    \inf_{a,b}\phi(b;a,\tau_1)\ge e\bar a(q-1).
\end{equation}
Let $\bar n$ be an optimal quota at $\tau_1$, with equilibrium quality $Q_1$. We first show that everyone fills this quota.

Whenever $n_H>0$, the marginal payoff from replacing a routine project with an innovative one, which is
\begin{equation}\label{appeq: mr substitute}
    \frac{\partial \pi}{\partial n_H}-\frac{\partial \pi}{\partial n_L} = (q-1)R(Q_1)-\frac{1+n_H}{a}-\frac{(e-1)m}{\phi}
\end{equation}
in the MQ case, must be nonnegative. Hence, $n_H \leq \bar a(q-1)R(Q_1)-1$. On the other hand, at $Q_1$, the number of projects each researcher would undertake without a quota satisfies
\[
    n^{ur}\geq\frac{\phi R(Q_1)}{e}
    \geq\bar a(q-1)R(Q_1),
\]
where the second inequality follows from
\eqref{bar n cond 2}.

Suppose $\bar n>\bar a(q-1)R(Q_1)-1$. We could then choose a tighter quota $\bar n'$ such that
\[
    n_H \leq \bar a(q-1)R(Q_1)-1<\bar n'
    <\min\{\bar n,\bar a(q-1)R(Q_1)\}.
\]
Since $n=\min\{\bar n,n^{ur}\}$, we have $n_H<\bar n'<n$ for every researcher. By the same argument as in part~1, aggregate innovation strictly increases, contradicting optimality. Hence,
\[
    1+\bar n\leq\bar a(q-1)R(Q_1) \leq n^{ur}.
\]
Therefore, everyone fills the quota and $Q_1=\bar n+(q-1)N_H^*(\tau_1)$.

Now consider an improvement in AI from $\tau_1$ to $\tau_2$. Evaluating \eqref{appeq: mr substitute} at the two AI levels, holding all else fixed, we obtain an increase in the marginal payoff of
\[
    (e-1)[\bar n+(e-1)n_H]
    \left[\frac1{\phi(b;a,\tau_1)}
          -\frac1{\phi(b;a,\tau_2)}\right]\ge0.
\]
Thus, holding $\bar{n}$ fixed, each researcher weakly increases her innovative output relative to her initial choice at $(\tau_1,Q_1)$, and aggregate quality supply weakly rises. Hence, the new equilibrium quality $Q_2$ under $\bar n$ satisfies $Q_2\geq Q_1$. Therefore,
\[
    N_H^*(\tau_2)\ge N_H(\bar n,\tau_2)
    \ge\frac{Q_2-\bar n}{q-1}
    \ge\frac{Q_1-\bar n}{q-1}=N_H^*(\tau_1),
\]
where the second inequality follows from $Q_2 = (q-1) N_H+N \leq (q-1) N_H+\bar{n}$. This gives weakly increasing $N^*_H(\tau)$.

Now suppose $e>1$. The increase in~\eqref{appeq: mr substitute} is bounded below by
\[
    (e-1)\bar n\min_{a,b}
    \left\{\frac{1}{\phi(b;a,\tau_1)}
              -\frac{1}{\phi(b;a,\tau_2)}\right\}>0.
\]
By continuity, this gain remains strictly positive for every
type if we also raise the quota to $\bar n+\varepsilon$ and
evaluate individual choices at $Q_1+\varepsilon$ for sufficiently
small $\varepsilon>0$. Thus every researcher who previously undertook innovative projects strictly increases $n_H$. Aggregate quality supply now is
\[
    N+(q-1)N_H = \bar{n}+\varepsilon+(q-1)N_H
    > \bar n+\varepsilon+(q-1)N_H^*(\tau_1)=Q_1+\varepsilon.
\]
The first equality follows since everyone still fills the quota. Hence the new equilibrium quality $Q'>Q_1+\varepsilon$, implying
\[
    N_H^*(\tau_2)\geq N_H(\bar n+\varepsilon,\tau_2)
    \geq
    \frac{Q'-\bar n-\varepsilon}{q-1}
    >
    \frac{Q_1-\bar n}{q-1}
    =N_H^*(\tau_1).
\]

Finally, consider the construction at beginning. Take $\psi=e\bar a(q-1)$. Then $p=1-F_a(\tilde{a})$ and $\tilde{n}$ can be chosen independently of $b$.
Before AI, optimality requires $e^2n_H\le em\le bqR(Q)$ whenever
$n_H>0$. Integrating and using $Q\ge qN_H$ gives
\[
    e^2N_H^*(0)\le q\mathbb E[b]R\bigl(qN_H^*(0)\bigr).
\]
Since $R$ is decreasing, $\mathbb E[b]<e^2p\tilde{n}/[qR(qp\tilde{n})]$ implies
$N_H^*(0)<p\tilde{n}\le N_H^*(\tau_1)$.\hfill\qedsymbol

\newpage

\section{Omitted Proofs and Details in Other Sections}

\subsection{Proof of Lemma \ref{lem:effort-MQ-choice}}
    Let $k\equiv en_H$ denote the execution input allocated to innovative projects. The individual problem can equivalently be written as
    \[
        \max_{m,n_H,k\ge0}
        R(Q)\left[m-k+n_H q\left(\frac{k}{n_H}\right)\right]
        -\frac{n_H+n_H^2/2}{a}
        -\frac{m^2}{2b},
        \qquad
        k\le m.
    \]
    Since $n_H q(k/n_H)$ is the perspective of the concave function $q$, the objective is concave, and the quadratic costs ensure uniqueness. If the constraint $k\le m$ is slack, the first-order conditions give
    \[
        m=bR(Q),\qquad
        q'(e)=1,\qquad
        R(Q)A(e)=\frac{1+n_H}{a}.
    \]
    Hence $e=e^*$ and $n_H=a\gamma R(Q)-1$. The solution is routine-only when $n_H\le0$, which is equivalent to $a\le a_R(Q)$, and is mixed when $n_H>0$ and $e^*n_H<bR(Q)$, which is equivalent to $a_R(Q)<a<a_I(b,Q)$.

    When $a\ge a_I(b,Q)$, the execution constraint binds and $n_L=0$. The first-order conditions reduce to \eqref{eq:effort-I-FOC}. Eliminating $n_H$ yields
    \[
        H(e;a,b,Q) \equiv aR(Q)A(e)-1-bR(Q)\frac{q'(e)}{e}=0.
    \]
    Strict concavity of $q$ implies that $A(e)$ increases in $e$ and $q'(e)/e$ decreases in $e$. Hence, $H$ is strictly increasing in $e$. Moreover, $H(e^*;a,b,Q)\ge0$ if and only if $a\ge a_I(b,Q)$, with equality at the boundary, so there is a unique solution $e\le e^*$. Finally, $H_a>0$ and $H_b<0$ imply $e_a<0$ and $e_b>0$. Using respectively
    \[
        n_H=bR(Q)\frac{q'(e)}{e}
        \quad\text{and}\quad
        n_H=aR(Q)A(e)-1
    \]
    then gives $n_{H,a}>0$ and $n_{H,b}>0$. Moreover, since $H_R=1/R$ at the optimum, $e_R=-1/(RH_e)<0$. Together with $R'(Q)<0$, this implies $e_Q>0$. Differentiating the first equation in \eqref{eq:effort-I-FOC} then gives
    \[
        n_{H,Q}
        =bR'(Q)\frac{q'(e)}{e}
        +bR(Q)\frac{e q''(e)-q'(e)}{e^2}e_Q<0.
    \]
    \hspace*{\fill}\qedsymbol

\subsection{Formal Results with Endogenous Research Effort}\label{appsec: endogenous effort}

Here, we provide a formal result that characterizes the impact of AI with endogenous research effort, as discussed in Section \ref{sec: endogenous effort}. Given the individual choices in Lemma \ref{lem:effort-MQ-choice}, existence and uniqueness of the equilibrium follows directly from the baseline MQ case. The following proposition summarizes the impact of AI with endogenous effort choice.

\begin{proposition}\label{prop:effort-MQ-AI}
Suppose AI raises the execution ability from $b$ to $\phi(b;a)$, the equilibrium aggregate quality $Q$ increases. Furthermore:

\begin{enumerate}
\item Individual project choice. More researchers specialize in routine projects, and fewer researchers specialize in innovative projects. For researchers who remain in the same region:
\begin{enumerate}
    \item[(a)] A routine-only researcher undertakes more projects if $\delta_\phi>\delta_R$.

    \item[(b)] Every mixed researcher undertakes fewer innovative projects, more routine projects if $\delta_\phi>\delta_R$, and more projects in total if, in addition, $e^*>1$.

    \item[(c)] An innovative-only researcher undertakes more projects if  $\delta_A>\delta_R$.
\end{enumerate}

\item Aggregate outcomes. $N_L$ increases if
\begin{equation*}
    \frac{\dpmin}{\dpmax} >
    \frac{\bar\eta_R}{1+\bar\eta_R},
\end{equation*}
The effect on $N_H$ and $N$ is generally ambiguous. In particular, if $\gamma\lim_{Q\to\infty}R(Q)<1/\bar a$, then there exists $\hat\phi$ such that $N_{H,1}=0$ whenever $\phi(b;a)>\hat\phi$ for every type $(a,b)$.

\item Composition. For every researcher, the innovative-project share weakly decreases. Suppose the conditions in Proposition \ref{MQ composition} holds, the aggregate innovative-project share $N_H/N$ also weakly decreases.

\end{enumerate}
\end{proposition}

\begin{proof}
    As in the baseline, write $R_j=R(Q_j)$, $\phi_0=b$, and
    $\phi_1=\phi(b;a)$ for $j=0,1$. For any execution ability $b$
    and aggregate quality $Q$, let $y=n_L+q(e)n_H$ and define
    \[
     h(a,b,Q)=\frac{n_H}{bR(Q)},\qquad
     \ell(a,b,Q)=\frac{n_L}{bR(Q)}=(1-e^*h(a,b,Q))_+.
    \]
    In $\mathcal R$ and $\mathcal M$, the formulas for $h$ are the same as in the baseline with $q-e$ replaced by $\gamma$. In $\mathcal I$, \eqref{eq:effort-I-FOC} gives $h=q'(e)/e$. Since $q'(e)/e$ decreases in $e$, Lemma \ref{lem:effort-MQ-choice} implies that $h$ is weakly increasing in $a$ and weakly decreasing in $b$ and $Q$. Continuity at the boundaries extends these monotonicities across regions.

    In $\mathcal R$ and $\mathcal M$, $y/[bR(Q)]=1+\gamma h$. In $\mathcal I$, it equals $q(e)q'(e)/e$, which decreases in $e$ by concavity and $q(0)=0$. Thus $y/[bR(Q)]$ is weakly decreasing in both $b$ and $Q$ across all three regions, so $y$ strictly decreases in $Q$. At a fixed $Q$, $y$ strictly increases in $b$. This follows directly from the formulas in $\mathcal R$ and $\mathcal M$, and from $e_b>0$ and $n_{H,b}>0$ in $\mathcal I$. AI improves $b$, thus $Q_1>Q_0$ and $R_1<R_0$.

    \emph{Individual project choice.}
    The boundaries $a_R(Q)$ and $a_I(b,Q)$ and the project choices in $\mathcal R$ and $\mathcal M$ coincide with their baseline counterparts after replacing $(e,q)$ by $(e^*,q(e^*))$. The specialization results and parts 1(a)--(b) thus follow as in Proposition \ref{MQ project choice}. For a researcher who remains in $\mathcal I$, the second equation in
    \eqref{eq:effort-I-FOC} gives
    \[
     \log\frac{1+n_{H,1}}{1+n_{H,0}}=\delta_A-\delta_R,
    \]
    which proves part 1(c).

    \emph{Aggregate outcomes.}
    The monotonicity of $y/[bR(Q)]$ established above implies $y_1\le e^{\delta_\phi-\delta_R}y_0$. Then the bound \eqref{delta_R bound} still applies. The stated condition implies $\delta_\phi>\delta_R$ for every type. As in the baseline, the formula
    \[
     n_{L,j}=\left[\phi_j R_j-e^*(a\gamma R_j-1)_+\right]_+
    \]
    then gives $n_{L,1}\ge n_{L,0}$. Thus $N_L$ increases.

    For the latter result, optimal effort satisfies $e_1\le e^*$ whenever $n_{H,1}>0$, implying $q'(e_1)\ge1$ and $q(e_1)\ge e_1$. The individual optimality conditions therefore imply
    $m_1\ge\phi(b;a)R(Q_1)$ in all three regions. Hence,
    \[
        y_1=m_1+[q(e_1)-e_1]n_{H,1}
        \ge m_1\ge\phi(b;a)R(Q_1),
    \]
    and integration gives
    \[
        \frac{Q_1}{R(Q_1)}
        \ge\int\phi(b;a)\,dF.
    \]
    By assumption, we can choose $\widehat Q>0$ such that $\bar a\gamma R(\widehat Q)<1$, and set $\hat\phi=\widehat Q/R(\widehat Q)$. If $\phi(b;a)>\hat\phi$ for every type, then
    \[
        \frac{Q_1}{R(Q_1)}
        >\frac{\widehat Q}{R(\widehat Q)}.
    \]
    Since $Q/R(Q)$ is strictly increasing, $Q_1>\widehat Q$. Consequently, $a\gamma R(Q_1)\le\bar a\gamma R(Q_1)<1$ for every researcher. Lemma \ref{lem:effort-MQ-choice} then implies that all researchers choose only routine projects, so $N_{H,1}=0$.

    \emph{Composition.}
    The individual share $h/[h+(1-e^*h)_+]$ is weakly increasing
    in $h$, which weakly falls as $b$ and $Q$ rise. For the
    aggregate share, the monotonicities of $h$ and $\ell$ in
    $(a,b,Q)$ are the same as in the baseline. The size-biased
    stochastic dominance and covariance arguments in the proof of
    Proposition \ref{MQ composition} therefore apply unchanged.
\end{proof}

\subsection{Proof of Proposition \ref{prop: endo AI use}}
Let $V(a,b,t;Q)$ denote optimized research payoff before taking into account the AI usage cost $c(t)$. By the envelope theorem,
\begin{equation*}\label{eq:token_envelope}
 V_t(a,b,t;Q)
 =-E_b\bigl(m(a,b,t;Q);\tech(b,t)\bigr)\tech_t(b,t).
\end{equation*}
Holding $b$, $t$, and $Q$ fixed, execution effort $m$ is independent of $a$ in the routine-only and mixed regions, and increases with $a$ in the innovative-only region. Since $E_{mb}<0$, the marginal benefit of AI usage is weakly increasing in $a$.

The assumption that \eqref{eq:token_problem} has a unique solution implies that the optimization problem $\max_t V(a,b,t;Q)-c(t)$ has a unique solution $t^*(a,b;Q)$. Given $V(a,b,t;Q)$ has increasing differences in $(a,t)$, monotone comparative statics implies the result. \hspace*{\fill} \qedsymbol

\subsection{An Example of Evaluation Noise and Multiple Equilibria}\label{sec: multiple equ}

Consider an evaluation noise structure often used in the contest literature:
\begin{equation*}
    \hat q(N) = q^{\theta(N)},
\end{equation*}
where $\theta (N)\in [0,1]$ captures the evaluation noise. Suppose further
\[
\theta_k(N)=\frac{1}{1+(N/K)^k},
\]
where $K$ is a constant capturing the capacity of the evaluation system and $k$ controls how sharply evaluation precision deteriorates with $N$.

Suppose $\NN$ defined in \eqref{noise market Nq} is continuous and decreasing. Let
\[
    N^G\equiv \NN(q),
    \qquad
    N^B\equiv \NN(1),
\]
denote equilibrium project output under perfect evaluation and under completely uninformative
evaluation, respectively. Suppose
\begin{equation}
    N^G<K<N^B.
    \label{eq:multiplicity_condition}
\end{equation}
As proved below, for sufficiently large $k$, the market has at least three equilibria: one arbitrarily close to $N^G$, one arbitrarily close to $K$, and one arbitrarily close to $N^B$. Moreover, if $\NN$ is continuously differentiable with a bounded derivative, the two outer equilibria are locally stable for sufficiently large $k$.\footnote{That is, under the adjustment $N_{t+1}=\mathcal{N}(\hat q(N_t))$, research output converges back to the equilibrium after a small perturbation.} (The numerical example in Table \ref{tab: multiple equ} illustrates that multiple equilibria can arise even when $k$ is not particularly large.)

Let
\[
    H_k(N)
    \equiv
    \NN\!\left(q^{\theta_k(N)}\right)-N.
\]
As $k\to\infty$,
\[
    q^{\theta_k(N)}
    \longrightarrow
    \begin{cases}
        q, & N<K,\\
        1, & N>K.
    \end{cases}
\]
Choose $\varepsilon>0$ sufficiently small that
\[
    N^G+\varepsilon<K-\varepsilon
    \quad\text{and}\quad
    K+\varepsilon<N^B-\varepsilon.
\]
For sufficiently large $k$, continuity of $\NN$ implies
\[
    H_k(N^G-\varepsilon)>0,
    \qquad
    H_k(N^G+\varepsilon)<0,
\]
so there is an equilibrium in $(N^G-\varepsilon,N^G+\varepsilon)$. Likewise,
\[
    H_k(K-\varepsilon)<0,
    \qquad
    H_k(K+\varepsilon)>0,
\]
which yields an equilibrium near $K$, while
\[
    H_k(N^B-\varepsilon)>0,
    \qquad
    H_k(N^B+\varepsilon)<0,
\]
yields an equilibrium near $N^B$.

At the two outer equilibria, $N$ remains bounded away from $K$. Hence $\theta_k'(N)\to 0$ and therefore $\hat q'(N)\to 0$ as $k\to\infty$. If $\NN'$ is bounded, $\NN'\times \hat q'\to 0$, implying local stability of the two outer equilibria.

\subsection{Proof of Proposition \ref{prop: non separable}}

Fix $Q$. We first treat $\nu$ as exogenous and denote the solution to \eqref{eq: non separable foc} by $\hat m(b;\nu)$ and $\hat n_H(\nu)$. Let $\hat w \equiv R_L \hat{m}+\Delta(Q) \hat{n}_H$ and $\hat z \equiv S(\hat{n}_H;a) + E(\hat{m};b)$ denote the corresponding reward and total effort. Define
\[
\hat\nu(b;\nu)\equiv \frac{C'(\hat z)}{U'(\hat w)}.
\]
Differentiating \eqref{eq: non separable foc} gives $\hat n_{H,b}=0$ and $\hat m_b =-E_{mb}/E_{mm}$. Hence
\[
    \frac{\partial\log\hat\nu}{\partial b}
    =
    \frac{C''}{C'} \hat{z}_b - \frac{U''}{U'} \hat{w}_b
    =
    \frac{C''}{C'}\left(E_b-E_m\frac{E_{mb}}{E_{mm}}\right)
    -\frac{U''}{U'}R_L\frac{-E_{mb}}{E_{mm}}.
\]
At the researcher's optimal choice in the mixed region, we have $U'(w)R_L=C'(z)E_m$. Then the expression above becomes $-\Omega/(C'(z)E_mE_{mm})$, where
\[
    \Omega\equiv
    U''(w)R_L(Q)^2(-E_{mb})
    + C''(z)E_m\big(E_mE_{mb}-E_{mm}E_b\big).
\]
Since both $\hat m$ and $\hat n_H$ are decreasing in $\nu$, both $\hat{z}$ and $\hat{w}$ are also decreasing in $\nu$. It then follows from the definition of $\hat{\nu}$, together with $C'' \geq 0$ and $U'' \leq 0$, that $\hat{\nu}_\nu \leq 0$.

Notice that $\nu$ is endogenously determined by the equation $\hat{\nu}(b;\nu) = \nu$. Implicit differentiation gives $\nu_b = \hat{\nu}_b/(1- \hat{\nu}_\nu)$, which has the same sign as $\hat{\nu}_b$, and hence as $-\Omega$. Under the stated conditions, $\Omega<0$, so $\nu_b >0$. It then follows from \eqref{eq: non separable foc} that $n_{H,b}<0$.

To prove $n_{L,b}>0$, it suffices to show $m_b>0$. Suppose instead that $m_b\le0$. Since $n_{H,b}<0$ and $E_b\le0$, both total rewards $w=mR_L+\Delta n_H$ and total effort $z=S+E$ decrease with $b$. This implies $\nu_b\le0$, a contradiction.
\hspace*{\fill} \qedsymbol

\subsection{Proof of Proposition \ref{prop: coauthorship}}\label{coauthorship proof}

For convenience, write $c_i\equiv E_m(m_i^*;b_i)$ and $s_i\equiv S_{n}(n_{H,i}^*;a_i)$ for $i=1,2$. Recall that $\Delta(Q)=R_H(Q)-e R_L(Q)$.

In the main text, we have proved that (a) collaboration is strictly beneficial if $c_1\ne c_2$, and (b) collaboration yields no gains if $c_1=c_2$ and it is because neither researcher is in the innovative-only region.

The remaining case is when $c_1=c_2$ and both researchers are in the innovative-only region. Consider a feasible project choices $\{(m_i,n_{H,i})\}_{i=1,2}$ in the joint problem. Then
\begin{align*}
    &\pi_i(m_i,n_{H,i})-\pi_i(m_i^*,n_{H,i}^*)\\
    &\quad \le [R_L(Q)-c_i](m_i-m_i^*)+[\Delta(Q)-s_i](n_{H,i}-n_{H,i}^*)\\
    &\quad =[R_L(Q)-c_i](m_i-m_i^*)-e[R_L(Q)-c_i](n_{H,i}-n_{H,i}^*)\\
    &\quad =[R_L(Q)-c_i](m_i-e n_{H,i}).
\end{align*}
The first inequality used
\[
S(n_{H,i};a_i)-S(n_{H,i}^*;a_i)\ge (n_{H,i}-n_{H,i}^*)s_i, \quad E(m_i;b_i)-E(m_i^*;b_i)\ge (m_i-m_i^*)c_i
\]
from the convexity of the cost functions. The first equality used
\begin{equation}\label{innovative foc}
R_H(Q)=s_i+e c_i \iff \Delta(Q)-s_i=e[c_i-R_L(Q)],
\end{equation}
the first-order condition in the innovative-only region. The second equality used $m_i^*=e n_{H,i}^*$ in the innovative-only region. Using $c_1=c_2=c$, we then have
\[
\sum_{i=1,2} [\pi_i(m_i,n_{H,i})-\pi_i(m_i^*,n_{H,i}^*)]\le  [R_L(Q)-c]\sum_{i=1,2}(m_i-e n_{H,i})\le 0,
\]
where the inequality used $R_L(Q)<c$ in the innovative-only region and $\sum_{i=1,2}(m_i-e n_{H,i})\ge 0$ from the constrain in the joint problem.\hspace*{\fill} \qedsymbol

\section{Beyond the Multiplicative-Quadratic Case}\label{sec: beyond MQ}

We first clarify how greater competition affects routine output in the mixed region. We have claimed that it is ambiguous in Corollary \ref{coro:individual comp}. An explicit condition can be found in general case as shown in the following.

\begin{lemma}\label{Appendix B lem: n_L dev Q in M}
    In the mixed region, $n_L$ increases in $Q$ if and only if
    \begin{equation}\label{eq: nL Q condition}
        \frac{R_H'(Q)}{R_L'(Q)} > e+
        \frac{S_{nn}(\hat n_H;a)}{e E_{mm}(\hat m;b)}.
    \end{equation}
\end{lemma}

\begin{proof}
    To see this, differentiating the interior first-order conditions, $E_m(\hat m;b)=R_L(Q)$ and $S_n(\hat n_H;a)=\Delta(Q)$, gives
    \[
        \hat m_Q=\frac{R_L'(Q)}{E_{mm}(\hat m;b)},
        \qquad
        \hat n_{H,Q}=\frac{\Delta'(Q)}{S_{nn}(\hat n_H;a)}.
    \]
    Since $n_L=\hat m-e\hat n_H$, it follows that
    \[
        \frac{\partial n_L}{\partial Q} = \frac{R_L'(Q)}{E_{mm}(\hat m;b)} -
        e\frac{\Delta'(Q)}{S_{nn}(\hat n_H;a)}.
    \]
    The first term captures the contraction in total execution input as research rewards fall. When $\Delta'(Q)<0$, innovative output also falls, releasing execution input for routine projects. Routine output increases exactly when this release exceeds the contraction in total execution input. Thus, $\Delta'(Q)<0$ is necessary but not sufficient for routine output to increase. Substituting $\Delta'=R_H'-e R_L'$ and using $R_L'<0$ yields the stated condition.
\end{proof}

Since $S_{nn}(\hat n_H;a)/[e E_{mm}(\hat m;b)]>0$, condition \eqref{eq: nL Q condition} implies $\Delta'(Q)<0$, which is equivalent to $R_H'(Q)/R_L'(Q)>e$. The positive additional term seems therefore suggest a strictly stronger requirement. However, this term depends on $Q$ and $e$. Under particular functional forms and for particular types, $\Delta'(Q)<0$ may itself ensure that this term is smaller than the gap $R_H'(Q)/R_L'(Q)-e$, making the two conditions equivalent within these cases.\footnote{ For example, in the MQ case, consider a researcher at the mixed/innovative-only boundary,
\[
a=a_I(b,Q)=\frac{1}{(q-e)R(Q)}+\frac{b}{e(q-e)}.
\]
At this boundary,
\[
\frac{S_{nn}}{e E_{mm}}
=\frac{b}{e a_I}
=\frac{b(q-e)}{b+e/R(Q)}
<q-e
=\frac{R_H'(Q)}{R_L'(Q)}-e
\]
whenever $q>e$, which is equivalent to $\Delta'(Q)<0$.
}
Condition \eqref{eq: nL Q condition} is therefore always at least as strong as $\Delta'(Q)<0$, but need not be strictly stronger.

Condition \eqref{eq: nL Q condition} and similar conditions are useful for obtaining sharper comparative statics. When $R_H'(Q)/R_L'(Q)$ is sufficiently large, we can determine the direction of change in several indexes of interest. Many of the following propositions therefore specify how large this ratio needs to be and the resulting directions of change. Recall that $Q_0$ and $Q_1>Q_0$ are denoted as the pre-AI and post-AI equilibrium aggregate research qualities, respectively. The next proposition extends the results on changes in the masses of researchers across project-choice regions in part 1 of Proposition \ref{MQ project choice}.

\begin{proposition}\label{prop: general project choice region}
   Suppose AI raises execution ability from $b$ to $\phi(b;a)$.
   \begin{enumerate}
       \item More researchers specialize in routine projects if $\Delta(Q_1)<\Delta(Q_0)$.
       \item Fewer researchers specialize in innovative projects if condition \eqref{eq: nL Q condition} holds along the boundary $(a_I(b,Q),b)$ for every $b$ and $Q\in [Q_0,Q_1]$.
   \end{enumerate}
\end{proposition}

The first part of the proposition is guaranteed by $\Delta'(Q)<0$, whereas the second requires a condition that is weakly stronger than $\Delta'(Q)<0$ at the relevant boundary. Thus, to obtain the same directions of change as in the main text, we need the congestion effect to reduce the reward from an innovative project sufficiently more than that from a routine project. In the multiplicative-quadratic case, this requirement simplifies to $q>e$ and therefore always holds under our maintained assumptions. Accordingly, no additional conditions are needed for the specialization results in Proposition \ref{MQ project choice}.

\begin{proof}
For part 1, a researcher specializes in routine projects if and only if $S_n(0;a)\geq\Delta(Q)$. Thus, $\Delta(Q_1)<\Delta(Q_0)$ makes innovation unattractive to more researchers, raising the cutoff $a_R$. Since AI leaves idea ability unchanged, the mass of routine-only researchers increases.

For part 2, fix $b$. Under the stated condition, Lemma \ref{Appendix B lem: n_L dev Q in M} implies that greater competition induces a researcher at the mixed/innovative-only boundary to undertake routine projects. Maintaining specialization in innovation therefore requires a higher idea ability, since routine output decreases in $a$ by Corollary \ref{coro:individual comp}. Formally, differentiating $n_L(a_I(b,Q),b;Q)=0$ using derivatives from the mixed region gives
\[
a_{I,Q}(b,Q) = -\left.\frac{n_{L,Q}}{n_{L,a}}\right|_{a=a_I(b,Q)} >0.
\]
By Proposition \ref{MQ Q}, $Q_1>Q_0$. Since the condition holds throughout $[Q_0,Q_1]$, we have $a_I(b,Q_1)>a_I(b,Q_0)$.

Better execution ability also raises $a_I$, reinforcing this shift. Hence, for every initial type $(a,b)$, $a_I(\phi(b;a),Q_1) \geq a_I(b,Q_1) > a_I(b,Q_0)$. The innovative-only region therefore contracts. This proves part 2.
\end{proof}

Let $m_0=n_{L,0}+e n_{H,0}$ as the pre-AI equilibrium execution input. Define
\begin{equation}\label{eq: log ratios general}
    \dphi^E (a,b)\equiv -\log \frac{E_m(m_0,\phi(b;a))}{E_m(m_0,b)}> 0, \qquad \delta_{R_L} \equiv -\log\frac{R_L(Q_1)}{R_L(Q_0)} >0.
\end{equation}
The former measures the proportional decrease of the execution marginal cost from AI---a proxy for the direct effect inducing by execution-ability gain, while the latter captures the congestion effect. In the MQ case, these measures coincide with $\delta_\phi$ and $\delta_R$, respectively. Meanwhile, define
\begin{equation}\label{eq: general kappa}
    \kappa_R \equiv \frac{R_H(Q_0)-R_H(Q_1)}{R_L(Q_0)-R_L(Q_1)} >0,
\end{equation}
as the relative decline in project rewards. It satisfies $\kappa_R=q$ in the MQ case. Similar to the part 1 of Proposition \ref{MQ project choice}, we can derive the following more general version.

\begin{proposition}\label{prop: general individual output}
Suppose AI raises execution ability from $b$ to $\phi(b;a)$. For researchers who remain in the same project-choice region before and after the AI improvement:
\begin{enumerate}
    \item A routine-only researcher undertakes more projects if and only if $\dphi^E>\delta_{R_L}$.

    \item A mixed researcher undertakes fewer innovative projects if and only if $\Delta(Q_1)<\Delta(Q_0)$. If this condition holds and $\dphi^E>\delta_{R_L}$, she undertakes more routine projects and, if in addition $e\geq1$, more projects in total.

    \item An innovative-only researcher undertakes more projects if $(e/\kappa_R)\delta_\phi^E>\delta_{R_L}$.
\end{enumerate}
\end{proposition}

\begin{proof}
Write $b_0=b$ and $b_1=\phi(b;a)$, and let $m_j=n_{L,j}+e n_{H,j}$ for $j=0,1$. For researchers remaining routine-only or mixed, the first-order conditions give $E_m(m_j;b_j)=R_L(Q_j)$. Since marginal execution cost increases in execution input,
\[
m_1>m_0
\quad\Longleftrightarrow\quad
E_m(m_0;b_1)<R_L(Q_1)
\quad\Longleftrightarrow\quad
\dphi^E>\delta_{R_L}.
\]
Thus, execution expands exactly when the cost reduction from AI outweighs the reward decline. Since $m_j=n_{L,j}$ in the routine-only region, this proves part 1.

For a mixed researcher, $S_n(n_{H,j};a)=\Delta(Q_j)$ and $S_{nn}>0$ imply that $n_{H,1}<n_{H,0}$ if and only if $\Delta(Q_1)<\Delta(Q_0)$. Under this condition and $\dphi^E>\delta_{R_L}$, execution expands while fewer innovative projects release execution input for routine projects. Specifically,
\[
\begin{aligned}
n_{L,1}-n_{L,0}
&=(m_1-m_0)+e(n_{H,0}-n_{H,1})>0,\\
n_1-n_0
&=(m_1-m_0)+(e-1)(n_{H,0}-n_{H,1})>0
\qquad\text{if }e\geq1.
\end{aligned}
\]
This proves part 2.

For part 3, suppose, to the contrary, that $n_{H,1}\leq n_{H,0}$. Let $c_j=E_m(m_j;b_j)$ denote marginal execution cost. Since $m_j=e n_{H,j}$, we have $c_0>c_1$ and $\dphi^E\leq\log(c_0/c_1)$. Moreover, the absence of routine production requires $c_j\geq R_L(Q_j)$: an additional routine project cannot cover its marginal execution cost. The innovative-project first-order conditions imply
\[
R_H(Q_0)-R_H(Q_1)
=
S_n(n_{H,0};a)-S_n(n_{H,1};a)+e(c_0-c_1)
\geq e(c_0-c_1).
\]
Consequently,
\[
\begin{aligned}
\dphi^E
&\leq \log\frac{c_0}{c_1}
=(c_0-c_1)\int_0^1
\frac{dt}{tc_0+(1-t)c_1}\\
&\leq (c_0-c_1)\int_0^1
\frac{dt}{tR_L(Q_0)+(1-t)R_L(Q_1)}\\
&=\frac{c_0-c_1}{R_L(Q_0)-R_L(Q_1)}\delta_{R_L}
\leq \frac{\kappa_R}{e}\delta_{R_L}.
\end{aligned}
\]
This contradicts $(e/\kappa_R)\dphi^E>\delta_{R_L}$, proving part 3.
\end{proof}

The results concerning aggregate output shown in the part 2 of Proposition \ref{MQ project choice} are more difficult to extend to the general case. Establishing an unambiguous direction of change requires finer control over aggregation. To this end, we introduce two relatively mild conditions.

\begin{assumption}\label{ass: general aggregate output}
Suppose the reward function and the execution cost function satisfies,
\begin{enumerate}
    \item Greater competition reduces the relative reward from innovation:
    \[
    \frac{d}{dQ}\left(\frac{R_H(Q)}{R_L(Q)}\right)\leq0.
    \]

    \item The elasticity of marginal execution cost with respect to execution input has a positive lower bound: there exists $\underline{\varepsilon}_E>0$ such that for all $m>0$ and $b$
    \[
    \frac{mE_{mm}(m;b)}{E_m(m;b)} \geq\underline{\varepsilon}_E.
    \]
\end{enumerate}
\end{assumption}

The first condition implies $\Delta'(Q)<0$ but is stronger. For our purpose, a weaker version $R_H(Q_0)/R_L(Q_0) \ge R_H(Q_1)/R_L(Q_1)$ concerning only the pre-AI and post-AI scenarios is enough. It limits how innovation rewards are influenced from competition, ensuring that their proportional decline is at least as large as that of routine rewards. The second condition requires marginal execution cost to rise sufficiently fast as execution expands. It ensures our sufficient condition to be valid. In the MQ case, the first condition holds with equality, and the second holds with $\underline{\varepsilon}_E=1$.

Similarly to the main text, define notations
\[
\dpmin^E \equiv\inf_{a,b}\dphi^E(a,b),
\qquad \dpmax^E \equiv\sup_{a,b}\dphi^E(a,b),
\qquad \bar\eta_{R_L} \equiv \sup_{Q\in[Q_0,Q_1]}
\left\{-\frac{QR_L'(Q)}{R_L(Q)}\right\}.
\]
Now we can state the corresponding general results for the part 2 of Proposition \ref{MQ project choice}.

\begin{proposition}\label{prop: general aggregate output}
Suppose Assumption \ref{ass: general aggregate output} holds, $q\geq e$, and AI improves execution ability from $b$ to $\phi(b;a)$. Both aggregate routine output $N_L$ and total project output $N$ increase if
\[
\frac{\dpmin^E}{\dpmax^E} > \frac{\bar\eta_{R_L}} {\underline{\varepsilon}_E+\bar\eta_{R_L}}.
\]
The effect on aggregate innovative output $N_H$ is generally ambiguous.
\end{proposition}

Without the first condition in Assumption \ref{ass: general aggregate output}, suppose $\Delta(Q_1)<\Delta(Q_0)$, $q\ge e$ and $\underline{\varepsilon}_E>0$, this sufficient condition can be written as
\[
\frac{\dpmin^E}{\dpmax^E} > \sup_{Q\in[Q_0,Q_1]} \frac{\eta_{R_L}(Q)} {\underline{\varepsilon}_E+\min\{\eta_{R_L}(Q),\eta_{R_H}(Q)\}}.
\]
However, without the second condition in Assumption \ref{ass: general aggregate output}, this sufficient condition never holds and thus makes no sense.

\begin{proof}
We first bound how much the expansion of research can reduce rewards. Write $b_0=b$, $b_1=\phi(b;a)$, and $r=R_L(Q_1)/R_L(Q_0)=e^{-\delta_{R_L}}<1$. The relative-reward restriction in Assumption \ref{ass: general aggregate output} (1) implies
\[
    R_H(Q_1)\leq rR_H(Q_0),
    \qquad
    \Delta(Q_1)\leq r\Delta(Q_0)<\Delta(Q_0).
\]

For a fixed researcher, let
\[
h_j=\arg\max_{h\geq0}\{h\Delta(Q_j)-S(h;a)\}
\]
denote desired innovative output without the execution constraint. Then $h_1\leq h_0$, and optimal innovative output conditional on execution input $m$ is $\min\{h_j,m/e\}$. After optimizing project composition, the marginal return to execution, net of idea-search costs, is
\[
G_j(m)=
\max\left\{R_L(Q_j),
\frac{R_H(Q_j)-S_n(m/e;a)}{e}\right\}.
\]
It weakly decreases in $m$, and optimal execution satisfies $E_m(m_j;b_j)=G_j(m_j)$. Moreover, $S_n>0$ and $0<r<1$ implies $G_1(m)\leq rG_0(m)$.

The cost-elasticity bound limits expansion even for researchers receiving the largest AI gains. Define
\[
\lambda=
\max\left\{1,
\exp\left(
\frac{\dpmax^E-\delta_{R_L}}{\underline{\varepsilon}_E}
\right)\right\}.
\]
By Assumption \ref{ass: general aggregate output} (2),
\[
\log\frac{E_m(\lambda m_0;b_1)}{E_m(m_0;b_1)}
= \int_{m_0}^{\lambda m_0}
   \frac{xE_{mm}(x;b_1)}{E_m(x;b_1)}\,\frac{dx}{x}
 \geq \underline{\varepsilon}_E\log\lambda .
\]
At the initial input $m_0$, by the definition of $\lambda$,
\[
\underline{\varepsilon}_E\log\lambda-\dphi^E(a,b)
\geq \underline{\varepsilon}_E\log\lambda-\dpmax^E
\geq -\delta_{R_L}.
\]
Notice that $E_m(m_0;b_1)=e^{-\delta_\phi^E(a,b)} E_m(m_0;b_0)$. Combining these inequalities with the initial optimality condition $E_m(m_0;b_0)=G_0(m_0)$ yields
\[
E_m(\lambda m_0;b_1)
\geq \lambda^{\underline{\varepsilon}_E}
     e^{-\dphi^E(a,b)}G_0(m_0)
\geq rG_0(m_0)
\geq G_1(m_0)
\geq G_1(\lambda m_0).
\]

At $\lambda m_0$, marginal execution cost therefore weakly exceeds marginal return. Since the former is strictly increasing in $m$ and the latter is weakly decreasing, the post-AI optimum satisfies $m_1\leq\lambda m_0$. Together with $h_1\leq h_0$ and $\lambda\geq1$, this yields
\[
n_{H,1}=\min\{h_1,m_1/e\}
\leq\lambda\min\{h_0,m_0/e\}
=\lambda n_{H,0}.
\]
As $q\geq e$, individual quality output therefore satisfies
\[
m_1+(q-e)n_{H,1}
\leq\lambda\bigl[m_0+(q-e)n_{H,0}\bigr].
\]
This comparison allows researchers to change project-choice regions.

Aggregating gives $Q_1\leq\lambda Q_0$. Since $Q_1>Q_0$, we must have $\lambda>1$. Consequently,
\[
\delta_{R_L} =\int_{Q_0}^{Q_1}\eta_{R_L}(Q)\,\frac{dQ}{Q}
\leq\bar\eta_{R_L}\log\frac{Q_1}{Q_0}
\leq
\frac{\bar\eta_{R_L}}{\underline{\varepsilon}_E}
\bigl(\dpmax^E-\delta_{R_L}\bigr),
\]
which implies
\[
\delta_{R_L}
\leq
\frac{\bar\eta_{R_L}}
{\underline{\varepsilon}_E+\bar\eta_{R_L}}\dpmax^E.
\]

The stated condition thus ensures $\dphi^E(a,b)>\delta_{R_L}$ for every researcher: the cost improvement exceeds the decline in routine rewards. For anyone initially producing routine projects, $E_m(m_0;b_0)=R_L(Q_0)$, so
\[
E_m(m_0;b_1)
=e^{-\dphi^E(a,b)}R_L(Q_0)<R_L(Q_1).
\]
Hence desired execution input $\hat m_1$, defined by $E_m(\hat m_1;b_1)=R_L(Q_1)$, exceeds $m_0$. Since desired innovative output falls and $h_0=n_{H,0}$,
\[
n_{L,1}=[\hat m_1-e h_1]_+
>m_0-e h_0=n_{L,0}.
\]
Those initially specializing in innovation cannot reduce routine output below its initial value of zero. Thus $N_L$ increases. Finally,
\[
N_j=\frac{Q_j+(q-1)N_{L,j}}{q},
\]
so the increases in $Q$ and $N_L$ imply that $N$ also increases. The ambiguity of $N_H$ already arises in the nested MQ case.
\end{proof}

We next extend the research-composition results in Proposition \ref{MQ composition}. As in the main text, we distinguish the individual composition effect from the reweighting effect. The first concerns whether AI reduces each researcher's innovative-project share. The second concerns whether changes in researchers' relative output weights reinforce or offset this decline.

For individual composition, consider the condition
\begin{equation}\label{eq: general composition mixed}
    \frac{R_H'(Q)}{R_L'(Q)}
    \geq
    e+
    \frac{\hat n_H}{\hat m}
    \frac{S_{nn}(\hat n_H;a)}{E_{mm}(\hat m;b)}.
\end{equation}
In the mixed region, this condition ensures that greater competition reduces innovative output at least proportionately as much as execution input, so the innovative-project share weakly falls. Since $\hat n_H/\hat m<1/e$ in this region, the required reward-slope ratio is lower than that in condition \eqref{eq: nL Q condition}. Thus, a declining innovative share does not require routine output itself to increase.

For aggregate composition, we impose additional structure on execution costs. We say that execution costs are \emph{scale separable} if
\[
    E(m;b)=B(b)C\left(\frac{m}{B(b)}\right),
\]
where $B(b)>0$, $B'(b)>0$, $C(0)=C'(0)=0$, and $C''>0$.
Let $\mu(r)$ solve $C'(\mu(r))=r$, and define
\[
    \varepsilon_\mu(r)\equiv\frac{r\mu'(r)}{\mu(r)}.
\]
Then
\[
    \hat m(b,Q)=B(b)\mu(R_L(Q)).
\]
This separability plays the same role as $\hat m=bR(Q)$ in the MQ case: it separates the researcher-specific execution scale from the common effect of competition.

Accordingly, when baseline abilities are independent, define
\begin{equation}\label{eq: general size biased distributions}
    G_0^B(z) \equiv
    \frac{\int_{b\leq z}B(b)\,dF_b(b)}{\int B(b)\,dF_b(b)},
    \qquad
    G_1^B(z\mid a) \equiv
    \frac{\int_{\phi(b;a)\leq z}B(\phi(b;a))\,dF_b(b)}{\int B(\phi(b;a))\,dF_b(b)}.
\end{equation}
These are the counterparts of the size-biased distributions in Proposition \ref{MQ composition}, with $B(b)$ replacing $b$ as the execution-scale weight.

The aggregate result also requires
\begin{equation}\label{eq: general composition innovative}
    \frac{R_H'(Q)}{R_L'(Q)} \geq
    \frac{\varepsilon_\mu(R_L(Q))\,n_H \left[S_{nn}(n_H;a)+e^2E_{mm}(e n_H;b)\right]}{R_L(Q)}
\end{equation}
in the innovative-only region. Although these researchers' individual innovative shares remain equal to one, their output weights can change. This condition ensures that greater competition weakly reduces their innovative output relative to the common execution scale $\hat m$.

\begin{proposition}\label{prop: general research composition}
Suppose that AI raises execution ability from $b$ to $\phi(b;a)$ while leaving idea ability unchanged. Impose the following regional conditions for every $Q\in[Q_0,Q_1]$ and all relevant execution abilities, including those between their pre-AI and post-AI values.
\begin{enumerate}
    \item If condition \eqref{eq: general composition mixed} holds throughout the mixed region, every researcher's innovative-project share $n_H/n$ weakly decreases.

    \item Suppose, in addition, that baseline abilities $a$ and $b$ are independent, execution costs are scale separable, and condition \eqref{eq: general composition innovative} holds throughout
    the innovative-only region. If
    \[
        G_1^B(z\mid a)\leq G_0^B(z)
        \quad\text{for every }z\text{ and }a,
    \]
    and
    \[
        \int B(\phi(b;a))\,dF_b(b)
        \quad\text{is weakly decreasing in }a,
    \]
    then the aggregate innovative-project share $N_H/N$ weakly decreases. Consequently, average project quality $Q/N$ weakly decreases, while $N$ and $N_L$ weakly increase.
\end{enumerate}
\end{proposition}

The two parts correspond respectively to the two parts of Proposition \ref{MQ composition}. The regional conditions ensure that congestion reinforces the individual composition effect and reduces normalized innovative output. The distributional conditions then control the reweighting effect: the first restricts how AI redistributes execution-scale weights across execution abilities, while the second prevents these weights from shifting toward researchers with stronger idea abilities.

In the MQ case, take $B(b)=b$ and $C(z)=z^2/2$. Then $\mu(r)=r$ and $\varepsilon_\mu(r)=1$. Using the respective first-order conditions, the right-hand sides of both \eqref{eq: general composition mixed} and \eqref{eq: general composition innovative} simplify to
\[
    q-\frac{1}{aR(Q)}
    <q=\frac{R_H'(Q)}{R_L'(Q)}.
\]
Thus both regional conditions hold automatically. Moreover, $G_0^B=G_0$ and $G_1^B=G_1$, so the remaining conditions are exactly those in Proposition \ref{MQ composition}.

As a simple sufficient condition for the two distributional restrictions,
\[
    \frac{B(\phi(b;a))}{B(b)}
\]
may be weakly increasing in $b$ and weakly decreasing in $a$. This is the general counterpart of Corollary \ref{coro: composition}(1): AI gives weakly larger proportional execution-scale gains to researchers with stronger execution abilities and weaker idea abilities.

\begin{proof}
Define normalized outputs
\[
    h(a,b,Q)\equiv\frac{n_H(a,b;Q)}{\hat m(b,Q)},
    \qquad
    \ell(a,b,Q)\equiv\frac{n_L(a,b;Q)}{\hat m(b,Q)}.
\]
Optimal project choice implies
\[
    \ell=(1-e h)_+,
    \qquad
    \frac{n_H}{n}
    =\frac{h}{h+(1-e h)_+}.
\]

For part 1, in the mixed region,
\[
    \frac{\partial\log h}{\partial Q}
    =
    \frac{\Delta'(Q)}
         {\hat n_H S_{nn}(\hat n_H;a)}
    -
    \frac{R_L'(Q)}
         {\hat m E_{mm}(\hat m;b)}.
\]
Since $R_L'<0$, this expression is nonpositive exactly when \eqref{eq: general composition mixed} holds. The innovative share is increasing in $h$ in this region and is constant in either specialized region. Continuity across the regional boundaries therefore implies that $n_H/n$ is weakly decreasing in $Q$. It is also weakly decreasing in $b$ by Corollary \ref{coro:individual comp}. Since AI raises both execution ability and equilibrium aggregate quality, part 1 follows, including for researchers who change regions.

For part 2, scale separability and the individual first-order conditions imply that $h$ is weakly increasing in $a$ and weakly decreasing in $b$. In particular, in the innovative-only region,
\[
    \frac{\partial\log h}{\partial b}
    =
    -\frac{B'(b)}{B(b)}
    \frac{S_{nn}}
         {S_{nn}+e^2E_{mm}}
    <0,
\]
and
\[
    \frac{\partial\log h}{\partial Q}
    =
    \frac{R_H'(Q)}
         {n_H\left[S_{nn}+e^2E_{mm}\right]}
    -
    \varepsilon_\mu(R_L(Q))
    \frac{R_L'(Q)}{R_L(Q)}.
\]
Condition \eqref{eq: general composition innovative} makes the latter expression nonpositive. Together with \eqref{eq: general composition mixed} and continuity across boundaries, this establishes that $h$ weakly increases in $a$ and weakly decreases in $b$ and $Q$ globally. The monotonicities of $\ell=(1-e h)_+$ are reversed.

The aggregation argument in the proof of Proposition \ref{MQ composition} now applies with $B(b)\mu(R_L(Q))$ replacing $bR(Q)$. The size-biased FOSD condition and the restriction on $\int B(\phi(b;a))\,dF_b(b)$ ensure that reweighting does not overturn the decline in normalized innovative output relative to normalized routine output. Hence $N_{H,1}/N_1\leq N_{H,0}/N_0$. Finally,
\[
    Q_j=N_j\left[1+(q-1)\frac{N_{H,j}}{N_j}\right],
    \qquad
    N_{L,j}=N_j\left(1-\frac{N_{H,j}}{N_j}\right).
\]
Since $Q_1>Q_0$ and $q>1$, the remaining conclusions follow.
\end{proof}

\end{document}